\pdfoutput=1
\documentclass[letterpaper,draftclsnofoot,onecolumn]{IEEEtran}
\usepackage{amsmath,amsfonts}
\usepackage{algorithmic}
\usepackage{array}
\usepackage[caption=false,font=normalsize,labelfont=sf,textfont=sf]{subfig}
\usepackage{tikz}
\usetikzlibrary{arrows.meta}
\usepackage{textcomp}
\usepackage{multirow}
\usepackage{xcolor}
\usepackage[normalem]{ulem}
\usepackage{stfloats}
\usepackage{float}
\usepackage{amssymb}
\usepackage[hidelinks]{hyperref}

\newtheorem{definition}{Definition} 

\newtheorem{theorem}{Theorem}
\newtheorem{lemma}{Lemma}
\newtheorem{proposition}{Proposition}
\newtheorem{remark}{Remark}
\newtheorem{corollary}{Corollary}
\usepackage{verbatim}
\usepackage{graphicx}
\def\BibTeX{{\rm B\kern-.05em{\sc i\kern-.025em b}\kern-.08em
		T\kern-.1667em\lower.7ex\hbox{E}\kern-.125emX}}
\usepackage{balance}
\begin{document}
	
	\title{Finite-Blocklength Analysis of Soft-Information GRAND with Abandonment}
	
	\author{\IEEEauthorblockN{Zhuang Li and Wenyi Zhang},
		~\IEEEmembership{Senior Member,~IEEE}
		\thanks{The authors are with Department of Electronic Engineering
			and Information Science, University of Science and Technology
			of China, Hefei, China (wenyizha@ustc.edu.cn).}
	}
	
	\maketitle
	
	\begin{abstract}
		Guessing Random Additive Noise Decoding (GRAND) with abandonment enables explicit control of decoding complexity by imposing a limit on the maximum number of queries. This paper develops a unified finite-blocklength analysis of soft-information GRAND with abandonment, focusing on Soft GRAND (SGRAND) and Ordered Reliability Bits GRAND (ORBGRAND) over binary-input memoryless channels. Under an independent and identically distributed (i.i.d.) uniform random-coding ensemble, we first establish an exact nonasymptotic expression for the block error probability in terms of the distribution of the true error pattern (EP) query position. We then establish uniform Gaussian approximations for the logarithm of the true EP query position of both algorithms, with a common third-order correction of $-(\ln n)/2$ and approximation errors of order $O(n^{-1/2})$. These results lead to a unified joint normal approximation for the block error probability, which reveals the interplay between coding rate and query complexity and identifies the transition boundary between the query-limited and rate-limited regimes. Based on this approximation, we establish an ensemble-tight characterization of the joint achievable regions of coding rate and query complexity exponent up to the third order. We further characterize the minimum query limit required to preserve the third-order expansion of the maximum coding rate without abandonment. Moreover, we show that the achievable rate loss of ORBGRAND relative to SGRAND is exactly equal to the corresponding increase in the asymptotic threshold for the query complexity exponent, and characterize this common gap in terms of relative entropy. Numerical results demonstrate the accuracy of the proposed approximations and their effectiveness in characterizing the joint achievable regions at finite blocklengths.
	\end{abstract}
	
	
	\section{Introduction}
	\label{sec:introduction}
	
	Guessing Random Additive Noise Decoding (GRAND) \cite{duffy2019capacity,riaz2022universal} has attracted considerable attention as a decoding paradigm in which error patterns (EPs), rather than codewords, are queried. Given a received block, GRAND sequentially applies EPs to the hard-decision vector and performs a codeword-membership check after each query. This decoding framework is applicable to different classes of block codes and is particularly well suited to short-blocklength, high-rate regimes \cite{yue2023efficient,wang2026guessing}. In practice, the EP query ordering is often truncated to limit the maximum number of queries \cite{duffy2019capacity,abbas2023hardware}. If no codeword is found within the prescribed query limit, a decoding failure is declared. Such an abandonment mechanism enables explicit control of the worst-case query complexity, but may incur a penalty in decoding performance.
	
	Several variants of GRAND have been developed to exploit different forms of channel information, such as noise correlations, symbol reliability information, and channel state information \cite{an2020keep,duffy2022srgrand,abbas2022fading}. Among GRAND variants for soft-output channels, soft GRAND (SGRAND) \cite{solomon2020soft} orders EPs according to the magnitudes of the channel-output log-likelihood ratios (LLRs) and, without a query limit, realizes maximum-likelihood (ML) decoding. However, its reliance on exact LLR values requires on-the-fly EP generation for each received block, incurring relatively high online computational complexity \cite{wan2026parallel,abbas2025step}. On the other hand, ordered reliability bits GRAND (ORBGRAND) \cite{duffy2022ordered} constructs the EP query ordering using only the ranks of the LLR magnitudes, which facilitates hardware implementation \cite{abbas2022high,condo2022fixed}. Further improvements in decoding performance have been obtained through refined EP generation and query orderings \cite{condo2021high,wan2024approaching,wan2025finetuning}, as well as list decoding \cite{abbas2023list}. The number of queries can also be reduced by exploiting parity-check constraints and segmented EP generation \cite{rowshan2022constrained,rowshan2025segmented}. Soft-output GRAND further extends the framework to iterative decoding of long codes \cite{yuan2025softoutput}. From an information-theoretic perspective, the achievable rate of ORBGRAND has been characterized for binary-input memoryless channels \cite{liu2022orbgrand,li2024orbgrand}, and rank companding has been shown to recover the mutual information under the uniform input distribution \cite{li2026orbgrand}.
	
	In the finite-blocklength regime, the fundamental relationship among coding rate, blocklength, and error probability is characterized by nonasymptotic coding bounds and second-order asymptotics \cite{hayashi2009information,polyanskiy2010channel}. Refined asymptotic analyses have further made the logarithmic third-order term explicit for various memoryless channels \cite{tomamichel2013tight,tan2015third,moulin2017log}. Related finite-blocklength analyses have also considered mismatched decoding, in which the decoding metric does not necessarily match the channel likelihood \cite{scarlett2014mismatched}. However, these results do not explicitly account for a limit on the number of queries in guessing-based decoding. For GRAND with abandonment, an error may arise from the identification of a competing codeword before the transmitted codeword or from the true EP not being queried within the prescribed limit. Consequently, a finite-blocklength analysis needs to account for the interplay between these two mechanisms.
	
	The information-theoretic study of guesswork has established fundamental relationships between the moments of the number of guesses and R\'enyi entropy \cite{arikan1996inequality}. Building on the large-deviation principle for guesswork established in \cite{christiansen2013guesswork}, the original information-theoretic analysis of GRAND \cite{duffy2019capacity} showed that GRAND with abandonment achieves channel capacity for a suitably chosen abandonment threshold. Nonasymptotic random-coding bounds applicable to arbitrary noise query orderings were subsequently developed in \cite{joudeh2024guessing}, and finite-length coding bounds within a guesswork-based framework were investigated in \cite{mariona2024finite}. Guessing-based decoders with abandonment over discrete memoryless channels were further studied in \cite{tan2025ensemble}, where ensemble-tight first- and second-order joint asymptotics were established under a constant-composition random-coding ensemble. The decoding rule is based on empirical conditional entropy. However, SGRAND and ORBGRAND determine their query orderings from the values and ranks of the channel-output reliabilities, respectively, with ORBGRAND additionally involving cross-symbol coupling through the global reliability ranking. Hence, the existing joint asymptotic results do not directly carry over to the two soft-information GRAND algorithms considered here.
	
	In our previous work \cite{li2026finite}, we developed a finite-blocklength analysis of ORBGRAND without abandonment and obtained a third-order achievable rate expansion by combining a uniform Gaussian approximation for the transmitted-codeword decoding metric with a uniform strong large-deviation expansion for the competing-codeword term. More recently, exact nonasymptotic expressions for the block error probability, stopping-time distribution, and average number of queries of ORB-type GRAND under a prescribed query limit were established in \cite{wan2026performance}, with an emphasis on performance evaluation and the optimization of EP query orderings. These results, however, do not explicitly characterize
	how the coding rate and the required query limit scale
	jointly with the blocklength at a prescribed block error
	probability.
	A refined joint finite-blocklength characterization is
	of interest not only for determining the query complexity
	required to sustain a given coding rate and decoding
	reliability, but also for quantifying the performance
	penalty incurred by replacing exact reliability values
	with their ranks. Such a characterization would provide theoretical
	guidelines for jointly selecting the coding rate and
	query limit, facilitating rapid exploration of
	rate-reliability-complexity tradeoffs without relying
	on extensive Monte Carlo simulations.
	
	In this paper, we address this problem for SGRAND and ORBGRAND over general binary-input memoryless channels with continuously distributed bit reliabilities under an independent and identically distributed (i.i.d.) uniform random-coding ensemble. We start by deriving an exact nonasymptotic expression for the ensemble-average block error probability, which reduces the algorithm-dependent analysis to the distribution of the true EP query position. For SGRAND, we relate the logarithm of this position to the negative log-posterior probability of the true EP and establish a uniform Gaussian approximation via a Berry--Esseen argument; for ORBGRAND, we exploit the rank-induced decoding metric and the uniform asymptotic results established in \cite{li2026finite} to obtain an approximation of the same form. Both approximations retain a logarithmic correction of $-(\ln n)/2$, with a uniform error of order $O(n^{-1/2})$. Combining these ingredients with the statistical characterization of the earliest competing-codeword query position yields the following joint normal approximation (NA):
	\begin{align}
		\epsilon_{\diamondsuit}(n,M,\Omega_n)
		=Q\left(\frac{\min\{I_{\diamondsuit}-R_n,\rho_n-H_{\diamondsuit}\}+\frac{\ln n}{2n}}{\sqrt{V_{\diamondsuit}/n}}\right)+O(n^{-1/2}),
		\label{eq:intro-joint-normal-approximation}
	\end{align}
	where $\diamondsuit\in\{\mathrm{SG},\mathrm{ORB}\}$ distinguishes the two algorithms, $R_n=(\ln M)/n$ is the coding rate, $\rho_n=(\ln\Omega_n)/n$ is the query complexity exponent, $I_{\diamondsuit}$ and $V_{\diamondsuit}$ are the corresponding achievable rate and dispersion parameter, and $H_{\diamondsuit}=\ln 2-I_{\diamondsuit}$. The remainder is uniform over all admissible codebook sizes $M$ and query limits $\Omega_n$. In particular, the minimum in the Gaussian argument identifies $R_n+\rho_n=\ln 2$ as the transition boundary between the query-limited and rate-limited regimes in the normal approximation.
	
	For a fixed target block error probability $\epsilon\in(0,1)$, the uniformity of this approximation further yields matching achievability and converse bounds on the joint achievable region. In particular, the coding rate and query complexity exponent boundaries admit the following third-order approximations:
	\begin{align}
		R_{\diamondsuit}^{\mathrm{NA}}(n,\epsilon)&=I_{\diamondsuit}-\sqrt{\frac{V_{\diamondsuit}}{n}}Q^{-1}(\epsilon)+\frac{\ln n}{2n},
		\label{eq:intro-rate-boundary}\\
		\rho_{\diamondsuit}^{\mathrm{NA}}(n,\epsilon)&=H_{\diamondsuit}+\sqrt{\frac{V_{\diamondsuit}}{n}}Q^{-1}(\epsilon)-\frac{\ln n}{2n},
		\label{eq:intro-query-boundary}
	\end{align}
	with an $O(n^{-1})$ gap between the corresponding achievability and converse boundaries. The two expansions are complementary across all three orders. For ORBGRAND, the resulting characterization complements the third-order achievability result in \cite{li2026finite} with a matching converse under the adopted random-coding ensemble. We also show that the third-order expansion of the maximum coding rate achievable without abandonment can be preserved with a query limit of order $2^n/M_n$ for an appropriately chosen sequence of codebook sizes $\{M_n\}$. Furthermore, the achievable rate loss of ORBGRAND relative to SGRAND is shown to coincide with the increase in its first-order query complexity threshold, and a relative entropy representation of this common gap is established. The same quantity governs the exponential growth rate of the ratio of their minimum query limits at their respective near-optimal coding rates. Numerical results for the binary phase-shift keying (BPSK)-modulated additive white Gaussian noise (AWGN) channel corroborate the analysis and illustrate the joint achievable regions over a range of blocklengths and target block error probabilities.
	
	The remaining part of this paper is organized as follows. Section~\ref{sec:systemModel} introduces the system model and the decoding rules. Section~\ref{sec:nonasymptotic-analysis} establishes the nonasymptotic error probability expression and characterizes the earliest competing-codeword query position. Section~\ref{sec:true-ep-query-position-analysis} develops uniform Gaussian approximations for the true EP query position. Section~\ref{sec:joint-finite-blocklength-analysis} combines these results to establish a joint normal approximation and the third-order joint achievable region, and examines the query complexity requirements of the two algorithms. Section~\ref{sec:numerical-results} presents numerical results, and Section~\ref{sec:conclusion} concludes the paper. Technical proofs are provided in the appendices.

	\section{System Model}\label{sec:systemModel}
	
	Unless otherwise specified, we use sans-serif letters for random variables and italic letters for their realizations. Vectors are distinguished from scalars by underlining. For example, $\underline{\mathsf{X}}$ denotes a random vector with realization $\underline{x}$, whose $i$-th components are denoted by $\mathsf{X}_i$ and $x_i$, respectively. Single-letter random variables or random pairs without coordinate indices denote generic copies of their corresponding coordinate counterparts. For example, $(\mathsf{X},\mathsf{Y})$ has the same joint distribution as $(\mathsf{X}_i,\mathsf{Y}_i)$ for every $i$.
	
	\subsection{Channel Model}\label{sec:channelModel}
	
	For a blocklength of $n$, we consider an i.i.d. random-coding ensemble with $P_{\underline{\mathsf{X}}}=\prod_{i=1}^{n}P_{\mathsf{X}_i}$ and $P_{\mathsf{X}_i}(0)=P_{\mathsf{X}_i}(1)=1/2$. The codebook consists of $M$ binary codewords $\{\underline{\mathsf{X}}(w)\}_{w=1}^{M}$ independently drawn from $P_{\underline{\mathsf{X}}}$, where $1\leq M\leq 2^n$. Under this ensemble, different messages may correspond to identical codewords.
	
	Let $\mathsf{W}$ denote the transmitted message, which is uniformly distributed over $\{1,\ldots,M\}$ and independent of the random codebook. The transmitted codeword is denoted by $\underline{\mathsf{X}}=\underline{\mathsf{X}}(\mathsf{W})$.
	We consider a general binary-input memoryless channel with input alphabet $\mathcal{X}=\{0,1\}$ and output alphabet $\mathcal{Y}$. Let $q_0(y)$ and $q_1(y)$ denote the conditional probability density functions (PDFs) of the channel output $\mathsf{Y}$ given $\mathsf{X}=0$ and $\mathsf{X}=1$, respectively. No symmetry assumption is imposed on the channel. Let $\underline{\mathsf{Y}}$ denote the channel output. Under the adopted random-coding ensemble and the memoryless channel model, the pairs $(\mathsf{X}_i,\mathsf{Y}_i)$ are i.i.d.
	
	For each $i=1,\ldots,n$, define the LLR as
	\begin{align}
		\mathsf{L}_i\triangleq\ln\frac{q_0(\mathsf{Y}_i)}{q_1(\mathsf{Y}_i)},
		\label{eq:llr}
	\end{align}
	and the corresponding bit reliability as $\Lambda_i=|\mathsf{L}_i|$. Let $\underline{\mathsf{B}}$ denote the hard-decision vector, whose components are given by
	\begin{align}
		\mathsf{B}_i=\mathbf{1}(\mathsf{L}_i<0),\qquad i=1,\ldots,n,
		\label{eq:hard-decision}
	\end{align}
	where $\mathbf{1}(\cdot)$ denotes the indicator function.
	
	The true EP is defined as
	\begin{align}
		\underline{\mathsf{E}}\triangleq\underline{\mathsf{X}}\oplus\underline{\mathsf{B}},
		\label{eq:true-ep}
	\end{align}
	where $\oplus$ denotes componentwise modulo-two addition. Since $(\mathsf{X}_i,\mathsf{Y}_i)$ are i.i.d.,
	it follows that $(\Lambda_i,\mathsf{E}_i)$ are also i.i.d. Let $\Psi(t)=\Pr[\Lambda\leq t]$ denote the cumulative distribution function (CDF) of $\Lambda$.
	
	Throughout this paper, we assume that $\Lambda$ is real-valued and has a continuous distribution. For each $i=1,\ldots,n$, let $\mathsf{R}_i$ denote the rank of $\Lambda_i$ among $\{\Lambda_1,\ldots,\Lambda_n\}$, ranging from $1$ (the smallest) to $n$ (the largest). Under the continuity assumption, the bit reliabilities are almost surely distinct, and hence
	\begin{align}
		\mathsf{R}_i=\sum_{j=1}^{n}\mathbf{1}(\Lambda_j\leq\Lambda_i).
		\label{eq:reliability-rank}
	\end{align}
	
	\subsection{GRAND}
	\label{subsec:soft-information-grand}
	
	Given a channel output $\underline{y}$ and the corresponding hard-decision vector $\underline{b}$, GRAND performs decoding by sequentially querying EPs according to a prescribed ordering. Denote the realization of the random codebook by $\mathcal{C}=\{\underline{x}(w):w=1,\ldots,M\}$ and the maximum number of queries by $\Omega_n$, where $1\leq \Omega_n\leq 2^n$. For each queried EP $\underline{e}\in\{0,1\}^n$, the decoder checks whether
	\begin{align}
		\underline{b}\oplus\underline{e}\in\mathcal{C}.
		\label{eq:codeword-membership}
	\end{align}
	If the condition in \eqref{eq:codeword-membership} is satisfied, the decoder terminates and returns the corresponding message; otherwise, it proceeds to the next EP in the ordering until the query limit $\Omega_n$ is reached. If no codeword is identified within $\Omega_n$ queries, the decoder abandons decoding and declares a decoding failure \cite{duffy2019capacity}. If multiple messages correspond to the same codeword, a predetermined tie-breaking rule is employed to determine the decoder output.
	
	Different GRAND variants share a common decoding framework but differ in how the EP query ordering is determined. As shown in \cite[Sec.~II]{liu2022orbgrand}, with $\Omega_n=2^n$, the decoding rules of these GRAND variants can be expressed in a unified form as
	\begin{align}
		\hat{w}&\in\arg\min_{w\in\{1,\ldots,M\}}D(\underline{x}(w),\underline{y}),
		\label{eq:unified-decoding-rule}\\
		D(\underline{x},\underline{y})&=\frac{1}{n}\sum_{i=1}^{n}\gamma_i(\underline{y})\mathbf{1}(x_i\ne b_i),
		\label{eq:unified-decoding-metric}
	\end{align}
	where $D(\underline{x},\underline{y})$ denotes the decoding metric, and $\gamma_i(\underline{y})$ is a nonnegative weight associated with the $i$-th bit. Different choices of these weights lead to different EP query orderings.

	In this paper, we focus on two soft-information GRAND variants, namely, SGRAND \cite{solomon2020soft} and ORBGRAND \cite{duffy2022ordered}. SGRAND utilizes the bit reliability values by setting $\gamma_i(\underline{y})=\lambda_i$, whereas ORBGRAND relies on their ranks by setting $\gamma_i(\underline{y})=r_i/n$. The corresponding decoding metrics are given by
	\begin{align}
		D_{\mathrm{SG}}(\underline{x},\underline{y})&=\frac{1}{n}\sum_{i=1}^{n}\lambda_i\mathbf{1}(x_i\ne b_i),
		\label{eq:sg-decoding-metric}\\
		D_{\mathrm{ORB}}(\underline{x},\underline{y})&=\frac{1}{n^2}\sum_{i=1}^{n}r_i\mathbf{1}(x_i\ne b_i).
		\label{eq:orb-decoding-metric}
	\end{align}
	With $\Omega_n=2^n$, SGRAND is equivalent to ML decoding, whereas ORBGRAND generally constitutes a mismatched decoder.

	To facilitate a unified analysis, we use $\diamondsuit\in\{\mathrm{SG},\mathrm{ORB}\}$ to distinguish between SGRAND and ORBGRAND. The EP query metrics corresponding to \eqref{eq:sg-decoding-metric} and \eqref{eq:orb-decoding-metric} are defined as
	\begin{align}
		\omega_{\mathrm{SG}}(\underline{e},\underline{y})&\triangleq\sum_{i=1}^{n}\lambda_i e_i,
		\label{eq:sg-query-metric}\\
		\omega_{\mathrm{ORB}}(\underline{e},\underline{y})&\triangleq\sum_{i=1}^{n}r_i e_i.
		\label{eq:orb-query-metric}
	\end{align}
	For both algorithms, EPs are queried in non-decreasing order of $\omega_{\diamondsuit}(\underline{e},\underline{y})$, with ties resolved according to a predetermined rule.

	For a given channel output $\underline{y}$, let $g^{\diamondsuit}(\underline{e},\underline{y})$ denote the position of EP $\underline{e}$ in the complete ordering of all $2^n$ EPs induced by the query metric $\omega_{\diamondsuit}(\underline{e},\underline{y})$. By construction, the mapping
	\begin{align}
		g^{\diamondsuit}(\cdot,\underline{y}):\{0,1\}^n\rightarrow\{1,\ldots,2^n\}
		\label{eq:ep-query-ordering}
	\end{align}
	is bijective and independent of the codebook. Accordingly, the query position of the true EP under algorithm $\diamondsuit$ is 
	\begin{align}
		\mathsf{G}_n^{\diamondsuit}\triangleq g^{\diamondsuit}(\underline{\mathsf{E}},\underline{\mathsf{Y}}).
		\label{eq:true-ep-query-position}
	\end{align}
	Note that $\mathsf{G}_n^{\diamondsuit}$ is determined by the complete EP query ordering, irrespective of the query limit $\Omega_n$ or whether decoding terminates before the true EP is queried.
	
	For a codebook of size $M$ and a query limit $\Omega_n$, the coding rate and the query complexity exponent are given, respectively, by
	\begin{align}
		R_n&=\frac{1}{n}\ln M,
		\label{eq:coding-rate}\\
		\rho_n&=\frac{1}{n}\ln \Omega_n.
		\label{eq:query-complexity-exponent}
	\end{align}
	Since $1\leq M,\Omega_n\leq 2^n$, we have $R_n,\rho_n\in[0,\ln 2]$.
	
	Let $\hat{\mathsf{W}}^{\diamondsuit}$ denote the decoder output, with $\hat{\mathsf{W}}^{\diamondsuit}=0$ indicating a decoding failure due to abandonment. The ensemble-average block error probability is
	\begin{align}
		\epsilon_{\diamondsuit}(n,M,\Omega_n)=\Pr[\hat{\mathsf{W}}^{\diamondsuit}\ne\mathsf{W}].
		\label{eq:block-error-probability}
	\end{align}

	\section{Nonasymptotic Error Probability Analysis}
	\label{sec:nonasymptotic-analysis}
	
	In this section, we establish an exact expression for the ensemble-average block error probability of soft-information GRAND with abandonment. We further characterize the statistical properties of the earliest competing-codeword query position, laying the foundation for the subsequent joint finite-blocklength analysis of coding rate and query complexity.
	
	\subsection{Exact Ensemble-Average Error Probability}
	\label{subsec:exact-error-probability}
	
	Inspired by the guesswork-based analysis in \cite{duffy2019capacity}, we characterize the decoding performance of soft-information GRAND through the competition between the query positions of the transmitted codeword and the competing codewords. Given the transmitted message $\mathsf{W}$, we refer to the codewords $\underline{\mathsf{X}}(w')$ with $w'\in\{1,\ldots,M\}\setminus\{\mathsf{W}\}$ as competing codewords. The EP associated with each competing codeword is given by
	\begin{align}
		\underline{\mathsf{E}}(w')=\underline{\mathsf{X}}(w')\oplus\underline{\mathsf{B}},\qquad w'\ne\mathsf{W}.
		\label{eq:competing-ep}
	\end{align}
	Accordingly, the query position of the competing codeword $\underline{\mathsf{X}}(w')$ under algorithm $\diamondsuit$ is given by
	\begin{align}
		\mathsf{J}^{\diamondsuit}(w')\triangleq g^{\diamondsuit}(\underline{\mathsf{E}}(w'),\underline{\mathsf{Y}}),\qquad w'\ne\mathsf{W}.
		\label{eq:competing-query-position}
	\end{align}
	The earliest competing-codeword query position is defined as
	\begin{align}
		\mathsf{J}_n^{\diamondsuit}\triangleq\min_{w'\ne\mathsf{W}}\mathsf{J}^{\diamondsuit}(w').
		\label{eq:earliest-competing-query-position}
	\end{align}
	For $M=1$, there are no competing codewords, and we set $\mathsf{J}_n^{\diamondsuit}=2^n+1$ by convention.

	With abandonment, the decoding outcome is jointly determined by the true EP query position $\mathsf{G}_n^{\diamondsuit}$, the earliest competing-codeword query position $\mathsf{J}_n^{\diamondsuit}$, and the query limit $\Omega_n$. Correct decoding is guaranteed if $\mathsf{G}_n^{\diamondsuit}\leq \Omega_n$ and $\mathsf{G}_n^{\diamondsuit}<\mathsf{J}_n^{\diamondsuit}$, whereas a block error necessarily occurs if $\mathsf{G}_n^{\diamondsuit}>\Omega_n$ or $\mathsf{G}_n^{\diamondsuit}>\mathsf{J}_n^{\diamondsuit}$.
	
	Under the adopted random-coding ensemble, different messages may correspond to identical codewords, and hence the event $\mathsf{G}_n^{\diamondsuit}=\mathsf{J}_n^{\diamondsuit}$ may occur. When $\mathsf{G}_n^{\diamondsuit}=\mathsf{J}_n^{\diamondsuit}\leq \Omega_n$, the decoding outcome depends on the tie-breaking rule. Since the messages are equiprobable, those corresponding to the same codeword have identical posterior probabilities given the codebook and the channel output. Consequently, the choice of the tie-breaking rule does not affect the ensemble-average block error probability.
	
	An exact expression for the block error probability of ORB-type GRAND with abandonment was established in \cite[Theorem~1]{wan2026performance} for a random-coding ensemble with distinct codewords. For the i.i.d. random-coding ensemble considered in this paper, we establish the following result.
	
	\begin{theorem}
		\label{thm:exact-error-probability}
		For the i.i.d. random-coding ensemble and either $\diamondsuit\in\{\mathrm{SG},\mathrm{ORB}\}$, the ensemble-average block error probability satisfies
		\begin{align}
			\epsilon_{\diamondsuit}(n,M,\Omega_n)
			=1-\mathbb{E}\left[
			\mathbf{1}(\mathsf{G}_n^{\diamondsuit}\leq \Omega_n)
			a_{n,M}(\mathsf{G}_n^{\diamondsuit})
			\right],
			\label{eq:exact-error-probability}
		\end{align}
		where, for $g\in\{1,\ldots,2^n\}$,
		\begin{align}
			a_{n,M}(g)\triangleq
			\frac{2^n}{M}
			\left[
			\left(1-\frac{g-1}{2^n}\right)^M
			-\left(1-\frac{g}{2^n}\right)^M
			\right].
			\label{eq:conditional-success-probability}
		\end{align}
	\end{theorem}
	
	\begin{IEEEproof}
		For analytical convenience, we assume that the decoder selects the smallest among the messages corresponding to the same codeword.
		
		Condition on $\mathsf{W}=w$, $\underline{\mathsf{X}}=\underline{x}$, and $\underline{\mathsf{Y}}=\underline{y}$, and let $g$ be the corresponding realization of $\mathsf{G}_n^{\diamondsuit}$. Under this conditioning, the competing codewords $\underline{\mathsf{X}}(w')$, $w'\ne w$, are independently and uniformly distributed over $\{0,1\}^n$. Since the hard-decision vector $\underline{b}$ is determined by $\underline{y}$, it follows from \eqref{eq:competing-ep} that the corresponding EPs $\underline{\mathsf{E}}(w')$ are also independently and uniformly distributed over $\{0,1\}^n$. By the bijectivity of the query position mapping in \eqref{eq:ep-query-ordering}, the query positions $\mathsf{J}^{\diamondsuit}(w')$ are independently and uniformly distributed over $\{1,\ldots,2^n\}$.
		
		Under the adopted tie-breaking rule and the above conditioning, the correct decoding event can be expressed as
		\begin{align}
			\{\hat{\mathsf{W}}^{\diamondsuit}=w\}
			=\{g\leq \Omega_n\}
			\cap\bigcap_{w'<w}\{\mathsf{J}^{\diamondsuit}(w')>g\}
			\cap\bigcap_{w'>w}\{\mathsf{J}^{\diamondsuit}(w')\geq g\}.
			\label{eq:correct-decoding-event}
		\end{align}
		By the conditional independence and uniform distribution of the competing-codeword query positions, we have
		\begin{align}
			&\Pr[\hat{\mathsf{W}}^{\diamondsuit}=w\mid
			\mathsf{W}=w,\underline{\mathsf{X}}=\underline{x},\underline{\mathsf{Y}}=\underline{y}]
			\nonumber\\
			&=\mathbf{1}(g\leq \Omega_n)
			\left(1-\frac{g}{2^n}\right)^{w-1}
			\left(1-\frac{g-1}{2^n}\right)^{M-w},
			\label{eq:conditional-correct-decoding}
		\end{align}
		where a factor with a zero exponent is understood to be one.
		
		Since $\mathsf{W}$ is uniformly distributed over $\{1,\ldots,M\}$ and independent of $(\underline{\mathsf{X}},\underline{\mathsf{Y}})$ under the adopted random-coding ensemble, averaging \eqref{eq:conditional-correct-decoding} over $\mathsf{W}$ yields
		\begin{align}
			&\Pr[\hat{\mathsf{W}}^{\diamondsuit}=\mathsf{W}\mid
			\underline{\mathsf{X}}=\underline{x},\underline{\mathsf{Y}}=\underline{y}]
			\nonumber\\
			&=\frac{\mathbf{1}(g\leq \Omega_n)}{M}
			\sum_{w=1}^{M}
			\left(1-\frac{g}{2^n}\right)^{w-1}
			\left(1-\frac{g-1}{2^n}\right)^{M-w}
			\nonumber\\
			&=\mathbf{1}(g\leq \Omega_n)\frac{2^n}{M}
			\left[
			\left(1-\frac{g-1}{2^n}\right)^M
			-\left(1-\frac{g}{2^n}\right)^M
			\right]
			\nonumber\\
			&=\mathbf{1}(g\leq \Omega_n)a_{n,M}(g),
			\label{eq:conditional-correct-decoding-averaged}
		\end{align}
		where the second equality follows from the finite geometric series formula, and the last equality follows from \eqref{eq:conditional-success-probability}.
		
		Finally, averaging \eqref{eq:conditional-correct-decoding-averaged} over $(\underline{\mathsf{X}},\underline{\mathsf{Y}})$, we obtain
		\begin{align}
			\epsilon_{\diamondsuit}(n,M,\Omega_n)
			&=1-\Pr[\hat{\mathsf{W}}^{\diamondsuit}=\mathsf{W}]
			\nonumber\\
			&=1-\mathbb{E}\left[
			\mathbf{1}(\mathsf{G}_n^{\diamondsuit}\leq \Omega_n)
			a_{n,M}(\mathsf{G}_n^{\diamondsuit})
			\right],
		\end{align}
		which completes the proof.
	\end{IEEEproof}
	
	Theorem~\ref{thm:exact-error-probability} provides an exact characterization of the block error probability of SGRAND and ORBGRAND with abandonment. The function $a_{n,M}(g)$ represents the conditional probability of correct decoding given that the true EP query position is $g$ when $\Omega_n=2^n$, whereas the indicator function $\mathbf{1}(\mathsf{G}_n^{\diamondsuit}\leq \Omega_n)$ accounts for the effect of abandonment.
	
	In particular, for $\Omega_n=2^n$, \eqref{eq:exact-error-probability} reduces to
	\begin{align}
		\epsilon_{\diamondsuit}(n,M,2^n)
		=1-\mathbb{E}[a_{n,M}(\mathsf{G}_n^{\diamondsuit})].
		\label{eq:error-probability-without-abandonment}
	\end{align}
	For $M=1$, we have $a_{n,1}(g)=1$ by \eqref{eq:conditional-success-probability}, and hence
	\begin{align}
		\epsilon_{\diamondsuit}(n,1,\Omega_n)
		=\Pr[\mathsf{G}_n^{\diamondsuit}>\Omega_n].
		\label{eq:error-probability-single-codeword}
	\end{align}
	These two special cases illustrate the respective effects of competing codewords and abandonment on the block error probability.
	
	Furthermore, according to the decoding procedure, the block error probability can be decomposed as
	\begin{align}
		\epsilon_{\diamondsuit}(n,M,\Omega_n)
		=\Pr[\mathsf{G}_n^{\diamondsuit}>\min\{\Omega_n,\mathsf{J}_n^{\diamondsuit}\}]
		+\Pr[\hat{\mathsf{W}}^{\diamondsuit}\ne\mathsf{W},
		\mathsf{G}_n^{\diamondsuit}=\mathsf{J}_n^{\diamondsuit}\leq \Omega_n].
		\label{eq:error-probability-decomposition}
	\end{align}
	The first term accounts for the block errors caused by the true EP query position exceeding either the query limit or the earliest competing-codeword query position, while the second term accounts for the block errors arising from multiple messages corresponding to the same codeword. This decomposition forms the basis for the subsequent joint finite-blocklength analysis of coding rate and query complexity.

	\subsection{Earliest Competing-Codeword Query Position}
	\label{subsec:competing-codeword-query-position}
	
	The distribution and asymptotic properties of the earliest competing-codeword query position for the original GRAND were investigated in \cite{duffy2019capacity}. For the finite-blocklength analysis of SGRAND and ORBGRAND, we further require a nonasymptotic characterization of its logarithm. The following lemma establishes the exact distribution and independence properties of the earliest competing-codeword query position, together with a uniform bound on the expected absolute deviation of its logarithm from $n(\ln 2-R_n)$.
	
	\begin{lemma}
		\label{lem:competing-query-position}
		Under the adopted random-coding ensemble, the earliest competing-codeword query position $\mathsf{J}_n^{\diamondsuit}$, $\diamondsuit\in\{\mathrm{SG},\mathrm{ORB}\}$, satisfies the following properties.
		\begin{enumerate}
			\item For any $k\in\{0,\ldots,2^n\}$,
			\begin{align}
				\Pr[\mathsf{J}_n^{\diamondsuit}>k]
				=\left(1-\frac{k}{2^n}\right)^{M-1},
				\label{eq:competing-query-position-distribution}
			\end{align}
			where the right-hand side is understood to be one for $M=1$.
			
			\item $\mathsf{J}_n^{\diamondsuit}$ is independent of $(\mathsf{W},\underline{\mathsf{X}},\underline{\mathsf{Y}})$, and hence is independent of $\mathsf{G}_n^{\diamondsuit}$.
			
			\item For any $1\leq M\leq 2^n$,
			\begin{align}
				\mathbb{E}\left[
				\left|\ln\mathsf{J}_n^{\diamondsuit}-n(\ln 2-R_n)\right|
				\right]\leq 3.
				\label{eq:competing-query-position-deviation}
			\end{align}
		\end{enumerate}
	\end{lemma}

	\begin{IEEEproof}
		See Appendix~\ref{app:proof-competing-query-position}.
	\end{IEEEproof}
	
	Lemma~\ref{lem:competing-query-position} shows that the distribution of the earliest competing-codeword query position depends only on $n$ and $M$, irrespective of the channel and the EP query ordering. Therefore, according to Theorem~\ref{thm:exact-error-probability}, the difference in the block error probabilities of SGRAND and ORBGRAND for given $n$, $M$, and $\Omega_n$ is determined by the distributions of their respective true EP query positions.
	
	\section{Asymptotic Analysis of the True EP Query Position}
	\label{sec:true-ep-query-position-analysis}
	
	Unlike the earliest competing-codeword query position, the distribution of the true EP query position depends on both the channel statistics and the EP query ordering. In this section, we establish uniform Gaussian approximations for the logarithms of the true EP query positions of SGRAND and ORBGRAND.
	
	\subsection{True EP Query Position of SGRAND}
	\label{subsec:sg-true-ep-query-position}
	
	Recall that SGRAND queries EPs in non-decreasing order of $\omega_{\mathrm{SG}}(\underline{e},\underline{y})$. Under the system model in Section~\ref{sec:channelModel}, the posterior probability of an EP $\underline{e}\in\{0,1\}^n$ given the channel output $\underline{y}$ is
	\begin{align}
		P_{\underline{\mathsf{E}}\mid\underline{\mathsf{Y}}}(\underline{e}\mid\underline{y})
		=\prod_{i=1}^{n}\frac{\exp(-\lambda_i e_i)}{1+\exp(-\lambda_i)}
		=\frac{\exp(-\omega_{\mathrm{SG}}(\underline{e},\underline{y}))}
		{\prod_{i=1}^{n}(1+\exp(-\lambda_i))}.
		\label{eq:ep-posterior-probability}
	\end{align}
	Since the denominator in \eqref{eq:ep-posterior-probability} is independent of $\underline{e}$, querying EPs in non-decreasing order of $\omega_{\mathrm{SG}}(\underline{e},\underline{y})$ is equivalent to querying EPs in non-increasing order of their posterior probabilities.
	
	To characterize the statistical behavior of $\mathsf{G}_n^{\mathrm{SG}}$, we define the negative log-posterior probability of the true EP as
	\begin{align}
		\mathsf{S}_n\triangleq-\ln P_{\underline{\mathsf{E}}\mid\underline{\mathsf{Y}}}(\underline{\mathsf{E}}\mid\underline{\mathsf{Y}}).
		\label{eq:negative-log-posterior}
	\end{align}
	By \eqref{eq:ep-posterior-probability}, $\mathsf{S}_n$ can be expressed as
	\begin{align}
		\mathsf{S}_n=\sum_{i=1}^{n}\left[\Lambda_i\mathsf{E}_i+\ln(1+\exp(-\Lambda_i))\right].
		\label{eq:negative-log-posterior-sum}
	\end{align}
	
	The following lemma establishes a uniform distributional approximation relating the logarithm of the true EP query position of SGRAND to $\mathsf{S}_n$.
	
	\begin{lemma}
		\label{lem:sg-query-position-approximation}
		Under the system model in Section~\ref{sec:channelModel}, there exists a constant $C>0$ independent of $n$ such that, for all $n\geq1$,
		\begin{align}
			\sup_{t\in\mathbb{R}}
			\left|
			\Pr\left[\ln\mathsf{G}_n^{\mathrm{SG}}+\frac{1}{2}\ln n\leq t\right]
			-\Pr[\mathsf{S}_n\leq t]
			\right|
			\leq\frac{C}{\sqrt{n}}.
			\label{eq:sg-query-position-approximation}
		\end{align}
	\end{lemma}
	
	\begin{IEEEproof}
		See Appendix~\ref{app:proof-sg-query-position-approximation}.
	\end{IEEEproof}
	
	Lemma~\ref{lem:sg-query-position-approximation} reduces the asymptotic analysis of $\ln\mathsf{G}_n^{\mathrm{SG}}$ to that of $\mathsf{S}_n$, with a logarithmic correction term of $-\frac{1}{2}\ln n$ and a uniform approximation error of order $O(n^{-1/2})$.
	
	Motivated by \eqref{eq:negative-log-posterior-sum}, we introduce the following two quantities:
	\begin{align}
		H_{\mathrm{SG}}&\triangleq\mathbb{E}[\Lambda\mathsf{E}+\ln(1+\exp(-\Lambda))],
		\label{eq:sg-entropy}\\
		V_{\mathrm{SG}}&\triangleq\operatorname{Var}[\Lambda\mathsf{E}+\ln(1+\exp(-\Lambda))].
		\label{eq:sg-dispersion}
	\end{align}
	Under the uniform input distribution, the information density can be expressed as
	\begin{align}
		\imath(\mathsf{X};\mathsf{Y})
		&=\ln\frac{P_{\mathsf{X}\mid\mathsf{Y}}(\mathsf{X}\mid\mathsf{Y})}{P_{\mathsf{X}}(\mathsf{X})}
		\nonumber\\
		&=\ln 2-\Lambda\mathsf{E}-\ln(1+\exp(-\Lambda)).
		\label{eq:sg-information-density}
	\end{align}
	Since SGRAND is equivalent to ML decoding when there is no query limit (i.e., $\Omega_n=2^n$) \cite{li2026orbgrand}, its achievable rate under the uniform input distribution is
	\begin{align}
		I_{\mathrm{SG}}
		=I(\mathsf{X};\mathsf{Y})
		=\ln 2-H_{\mathrm{SG}}.
		\label{eq:sg-achievable-rate}
	\end{align}
	Moreover, it follows from \eqref{eq:sg-information-density} that
	\begin{align}
		H_{\mathrm{SG}}
		&=-\mathbb{E}[\ln P_{\mathsf{X}\mid\mathsf{Y}}(\mathsf{X}\mid\mathsf{Y})]
		=H(\mathsf{X}\mid\mathsf{Y}),
		\label{eq:sg-conditional-entropy}\\
		V_{\mathrm{SG}}
		&=\operatorname{Var}[\ln 2-\imath(\mathsf{X};\mathsf{Y})]
		=\operatorname{Var}[\imath(\mathsf{X};\mathsf{Y})].
		\label{eq:sg-information-density-variance}
	\end{align}
	Thus, $H_{\mathrm{SG}}$ and $V_{\mathrm{SG}}$ are the conditional entropy and the information density variance under the uniform input distribution, respectively.

	The following theorem establishes a uniform Gaussian approximation for the logarithm of the true EP query position of SGRAND.
	
	\begin{theorem}
		\label{thm:sg-query-position-gaussian-approximation}
		Under the system model in Section~\ref{sec:channelModel}, we have $0<V_{\mathrm{SG}}<\infty$, and there exists a constant $C>0$ independent of $n$ such that, for all $n\geq1$,
		\begin{align}
			\sup_{t\in\mathbb{R}}
			\left|
			\Pr\left[
			\frac{\ln\mathsf{G}_n^{\mathrm{SG}}-nH_{\mathrm{SG}}+\frac{1}{2}\ln n}
			{\sqrt{nV_{\mathrm{SG}}}}>t
			\right]
			-Q(t)
			\right|
			\leq\frac{C}{\sqrt{n}},
			\label{eq:sg-query-position-gaussian-approximation}
		\end{align}
		where $Q(\cdot)$ denotes the standard Gaussian tail probability function.
	\end{theorem}
	
	\begin{IEEEproof}
		See Appendix~\ref{app:proof-sg-query-position-gaussian-approximation}.
	\end{IEEEproof}
	
	Theorem~\ref{thm:sg-query-position-gaussian-approximation} characterizes the logarithm of the true EP query position of SGRAND up to the third order, with the first-order term $nH_{\mathrm{SG}}$, the second-order fluctuation scale $\sqrt{nV_{\mathrm{SG}}}$, and the third-order correction term $-\frac{1}{2}\ln n$.
	
	\subsection{True EP Query Position of ORBGRAND}
	\label{subsec:orb-true-ep-query-position}
	
	Unlike SGRAND, ORBGRAND queries EPs in non-decreasing order of their logistic weights, which are constructed from the ranks of the bit reliabilities. The logistic weight of the true EP is given by
	\begin{align}
		\omega_{\mathrm{ORB}}(\underline{\mathsf{E}},\underline{\mathsf{Y}})
		=\sum_{i=1}^{n}\mathsf{R}_i\mathsf{E}_i
		=n^2D_{\mathrm{ORB}}(\underline{\mathsf{X}},\underline{\mathsf{Y}}).
		\label{eq:orb-true-ep-logistic-weight}
	\end{align}
	
	To characterize the relationship between the true EP query position and the decoding metric, let $\mathsf{U}_1,\ldots,\mathsf{U}_n$ be i.i.d. Bernoulli random variables with parameter $1/2$, independent of the random variables in the system model. Define
	\begin{align}
		\zeta_n\triangleq\sum_{i=1}^{n}i\mathsf{U}_i,
		\label{eq:orb-auxiliary-random-variable}
	\end{align}
	and denote its CDF by $F_{\zeta_n}(\cdot)$. Since $\Lambda$ has a continuous distribution, the ranks $\mathsf{R}_1,\ldots,\mathsf{R}_n$ almost surely form a permutation of $\{1,\ldots,n\}$. Consequently, for a given channel output $\underline{y}$ with distinct bit reliabilities, we have
	\begin{align}
		\left|\left\{
		\underline{e}\in\{0,1\}^n:
		\omega_{\mathrm{ORB}}(\underline{e},\underline{y})\leq k
		\right\}\right|
		=2^nF_{\zeta_n}(k).
		\label{eq:orb-ep-counting-identity}
	\end{align}
	
	The following lemma establishes the relationship between the true EP query position of ORBGRAND and the decoding metric of the transmitted codeword.
	
	\begin{lemma}
		\label{lem:orb-query-position-bounds}
		Under the system model in Section~\ref{sec:channelModel}, the true EP query position of ORBGRAND almost surely satisfies
		\begin{align}
			\mathsf{G}_n^{\mathrm{ORB}}
			&\geq2^nF_{\zeta_n}(n^2D_{\mathrm{ORB}}(\underline{\mathsf{X}},\underline{\mathsf{Y}})-1)+1,
			\label{eq:orb-query-position-lower-bound}\\
			\mathsf{G}_n^{\mathrm{ORB}}
			&\leq2^nF_{\zeta_n}(n^2D_{\mathrm{ORB}}(\underline{\mathsf{X}},\underline{\mathsf{Y}})).
			\label{eq:orb-query-position-upper-bound}
		\end{align}
	\end{lemma}
	
	\begin{IEEEproof}
		See Appendix~\ref{app:proof-orb-query-position-bounds}.
	\end{IEEEproof}
	
	Lemma~\ref{lem:orb-query-position-bounds} shows that the statistical characterization of $\mathsf{G}_n^{\mathrm{ORB}}$ relies on the distribution of $D_{\mathrm{ORB}}(\underline{\mathsf{X}},\underline{\mathsf{Y}})$ and the CDF of $\zeta_n$. In our previous work \cite{li2026finite}, we established a uniform Gaussian approximation for $D_{\mathrm{ORB}}(\underline{\mathsf{X}},\underline{\mathsf{Y}})$ and a uniform strong large-deviation expansion for the left-tail probabilities of $\zeta_n$. These results provide the basis for the following analysis.
	
	Following the notation in \cite{li2026finite}, the asymptotic mean of the decoding metric of the transmitted codeword $D_{\mathrm{ORB}}(\underline{\mathsf{X}},\underline{\mathsf{Y}})$ is given by
	\begin{align}
		\mu=\mathbb{E}[\Psi(\Lambda)\mathsf{E}].
		\label{eq:orb-asymptotic-mean}
	\end{align}
	Let $(\Lambda',\mathsf{E}')$ be an independent copy of $(\Lambda,\mathsf{E})$, and let
	\begin{align}
		a(t)\triangleq\Pr[\mathsf{E}'=1,\Lambda'\geq t].
		\label{eq:orb-auxiliary-function}
	\end{align}
	The corresponding asymptotic variance established in \cite{li2026finite} is given by
	\begin{align}
		\sigma_{\mathrm{ORB}}^2
		=\operatorname{Var}[\mathsf{E}\Psi(\Lambda)+a(\Lambda)].
		\label{eq:orb-asymptotic-variance}
	\end{align}
	As shown in \cite{li2026finite}, we have $0<\mu<1/4$ and $0<\sigma_{\mathrm{ORB}}^2<\infty$.
	
	We further recall from \cite{li2026finite} the limiting normalized cumulant generating function
	\begin{align}
		K(\theta)=\int_0^1\ln\frac{1+\exp(\theta t)}{2}\,\mathrm{d}t,
		\label{eq:orb-cumulant-generating-function}
	\end{align}
	and the associated rate function
	\begin{align}
		I(d)=\sup_{\theta\in\mathbb{R}}\{\theta d-K(\theta)\}.
		\label{eq:orb-rate-function}
	\end{align}
	Let $\theta_\mu<0$ be the unique solution to $K'(\theta_\mu)=\mu$. As established in \cite{li2026finite}, the achievable rate and dispersion parameter of ORBGRAND when there is no query limit (i.e., $\Omega_n=2^n$) are given by
	\begin{align}
		I_{\mathrm{ORB}}&=I(\mu)=\theta_\mu\mu-K(\theta_\mu),
		\label{eq:orb-achievable-rate}\\
		V_{\mathrm{ORB}}&=\theta_\mu^2\sigma_{\mathrm{ORB}}^2,
		\label{eq:orb-dispersion}
	\end{align}
	respectively.
	
	To characterize the asymptotic growth rate of the true EP query position of ORBGRAND, we further define
	\begin{align}
		H_{\mathrm{ORB}}\triangleq\ln 2-I_{\mathrm{ORB}}.
		\label{eq:orb-entropy}
	\end{align}
	
	Combining Lemma~\ref{lem:orb-query-position-bounds} with the statistical results established in our previous work \cite{li2026finite}, we obtain the following uniform Gaussian approximation for the logarithm of the true EP query position of ORBGRAND.
	
	\begin{theorem}
		\label{thm:orb-query-position-gaussian-approximation}
		Under the system model in Section~\ref{sec:channelModel}, there exists a constant $C>0$ independent of $n$ such that, for all $n\geq1$,
		\begin{align}
			\sup_{t\in\mathbb{R}}
			\left|
			\Pr\left[
			\frac{\ln\mathsf{G}_n^{\mathrm{ORB}}-nH_{\mathrm{ORB}}+\frac{1}{2}\ln n}
			{\sqrt{nV_{\mathrm{ORB}}}}>t
			\right]
			-Q(t)
			\right|
			\leq\frac{C}{\sqrt{n}}.
			\label{eq:orb-query-position-gaussian-approximation}
		\end{align}
	\end{theorem}
	
	\begin{IEEEproof}
		See Appendix~\ref{app:proof-orb-query-position-gaussian-approximation}.
	\end{IEEEproof}
	
	Theorem~\ref{thm:orb-query-position-gaussian-approximation}, together with Theorem~\ref{thm:sg-query-position-gaussian-approximation}, reveals that although SGRAND and ORBGRAND employ different EP query metrics, the logarithms of their true EP query positions admit uniform Gaussian approximations of the same form, with a common third-order correction term $-\frac{1}{2}\ln n$.
	
	\subsection{Unified Characterization of the True EP Query Position}
	\label{subsec:unified-query-position-characterization}
	
	Theorems~\ref{thm:sg-query-position-gaussian-approximation} and \ref{thm:orb-query-position-gaussian-approximation} provide a unified statistical characterization of the true EP query positions of SGRAND and ORBGRAND. Specifically, for any $\diamondsuit\in\{\mathrm{SG},\mathrm{ORB}\}$, there exists a constant $C>0$ independent of $n$ such that, for all $n\geq1$,
	\begin{align}
		\sup_{t\in\mathbb{R}}
		\left|
		\Pr\left[
		\frac{\ln\mathsf{G}_n^{\diamondsuit}-nH_{\diamondsuit}+\frac{1}{2}\ln n}
		{\sqrt{nV_{\diamondsuit}}}>t
		\right]
		-Q(t)
		\right|
		\leq\frac{C}{\sqrt{n}},
		\label{eq:unified-query-position-gaussian-approximation}
	\end{align}
	where $H_{\diamondsuit}=\ln 2-I_{\diamondsuit}$, and $I_{\diamondsuit}$ and $V_{\diamondsuit}$ denote the achievable rate and dispersion parameter of the corresponding algorithm, respectively.
	
	It follows from \eqref{eq:unified-query-position-gaussian-approximation} that
	\begin{align}
		\frac{\ln\mathsf{G}_n^{\diamondsuit}}{n}
		\xrightarrow[n\to\infty]{\mathrm{p}}
		H_{\diamondsuit}.
		\label{eq:query-position-convergence-in-probability}
	\end{align}
	Thus, $H_{\diamondsuit}$ characterizes the asymptotic exponential growth rate of the true EP query position, $V_{\diamondsuit}$ governs the second-order fluctuations of its logarithm, and the third-order correction term $-\frac{1}{2}\ln n$ is common to both algorithms.
	
	Based on the unified Gaussian approximation in \eqref{eq:unified-query-position-gaussian-approximation}, we further characterize the probability that the true EP query position exceeds the query limit $\Omega_n$.
	
	\begin{corollary}
		\label{cor:query-limit-violation-probability}
		Under the system model in Section~\ref{sec:channelModel}, for any $\diamondsuit\in\{\mathrm{SG},\mathrm{ORB}\}$, there exists a constant $C>0$ independent of $n$ and $\Omega_n$ such that, for all $n\geq1$ and $1\leq \Omega_n\leq2^n$,
		\begin{align}
			\left|
			\Pr[\mathsf{G}_n^{\diamondsuit}>\Omega_n]
			-Q\left(
			\frac{\rho_n-H_{\diamondsuit}+\frac{\ln n}{2n}}
			{\sqrt{V_{\diamondsuit}/n}}
			\right)
			\right|
			\leq\frac{C}{\sqrt{n}}.
			\label{eq:query-limit-violation-probability}
		\end{align}
	\end{corollary}
	
	\begin{IEEEproof}
		Since the natural logarithm is strictly increasing and $V_{\diamondsuit}>0$, we have
		\begin{align}
			\Pr[\mathsf{G}_n^{\diamondsuit}>\Omega_n]
			&=\Pr[\ln\mathsf{G}_n^{\diamondsuit}>\ln \Omega_n]
			\nonumber\\
			&=\Pr\left[
			\frac{\ln\mathsf{G}_n^{\diamondsuit}-nH_{\diamondsuit}+\frac{1}{2}\ln n}
			{\sqrt{nV_{\diamondsuit}}}
			>
			\frac{\rho_n-H_{\diamondsuit}+\frac{\ln n}{2n}}
			{\sqrt{V_{\diamondsuit}/n}}
			\right],
			\label{eq:query-limit-violation-standardization}
		\end{align}
		where the second equality follows from $\rho_n=(\ln \Omega_n)/n$. Substituting
		\begin{align}
			t=\frac{\rho_n-H_{\diamondsuit}+\frac{\ln n}{2n}}
			{\sqrt{V_{\diamondsuit}/n}}
		\end{align}
		into \eqref{eq:unified-query-position-gaussian-approximation} yields \eqref{eq:query-limit-violation-probability}. Since the approximation error in \eqref{eq:unified-query-position-gaussian-approximation} is uniform over $t\in\mathbb{R}$, the result holds uniformly over all $1\leq \Omega_n\leq2^n$. This completes the proof.
	\end{IEEEproof}
	
	Corollary~\ref{cor:query-limit-violation-probability} provides a finite-blocklength characterization of the probability that the true EP query position exceeds the query limit. In particular, if $\rho_n\to\rho$ as $n\to\infty$, then
	\begin{align}
		\lim_{n\to\infty}\Pr[\mathsf{G}_n^{\diamondsuit}>\Omega_n]
		=
		\begin{cases}
			0, & \rho>H_{\diamondsuit},\\
			1, & \rho<H_{\diamondsuit}.
		\end{cases}
		\label{eq:query-limit-violation-asymptotic}
	\end{align}
	Thus, $H_{\diamondsuit}$ serves as the asymptotic threshold for the query complexity exponent. While a similar threshold behavior was established for the original GRAND in \cite{duffy2019capacity}, where the threshold is determined by the Shannon entropy rate of the noise, the threshold considered here is determined by the achievable rate of the corresponding soft-information GRAND algorithm through $H_{\diamondsuit}=\ln 2-I_{\diamondsuit}$. More importantly, beyond the first-order asymptotic characterization, Corollary~\ref{cor:query-limit-violation-probability} characterizes the finite-blocklength transition around this threshold, accounting for both the second-order fluctuation scale $\sqrt{V_{\diamondsuit}/n}$ and the third-order correction term $-(\ln n)/(2n)$.
	
	Although Corollary~\ref{cor:query-limit-violation-probability} characterizes the probability that the true EP query position exceeds the query limit, the block error probability also depends on the relative order of the true EP query position and the earliest competing-codeword query position. In the next section, we combine the statistical characterizations of these two query positions to establish a joint finite-blocklength characterization of the coding rate and query complexity.
	
	\section{Joint Finite-Blocklength Analysis of Coding Rate and Query Complexity}
	\label{sec:joint-finite-blocklength-analysis}
	
	In this section, we investigate the joint impact of the coding rate and query complexity on the finite-blocklength performance of SGRAND and ORBGRAND with abandonment. For guessing-based decoding with abandonment over discrete memoryless channels, ensemble-tight first- and second-order asymptotics of the coding rate and abandonment rate were established in \cite{tan2025ensemble} under a constant-composition random-coding ensemble. For the soft-information GRAND algorithms and the i.i.d. random-coding ensemble considered in this paper, we establish a joint normal approximation for the ensemble-average block error probability and further characterize the joint region of the coding rate and query complexity exponent up to the third order.
	
	\subsection{Joint Normal Approximation}
	\label{subsec:joint-normal-approximation}

	According to the error probability decomposition in \eqref{eq:error-probability-decomposition}, the block error probability of soft-information GRAND with abandonment can be characterized in terms of the true EP query position $\mathsf{G}_n^{\diamondsuit}$, the earliest competing-codeword query position $\mathsf{J}_n^{\diamondsuit}$, and the query limit $\Omega_n$. Combining the statistical properties of $\mathsf{J}_n^{\diamondsuit}$ established in Lemma~\ref{lem:competing-query-position} with the unified Gaussian approximation for $\ln\mathsf{G}_n^{\diamondsuit}$ in \eqref{eq:unified-query-position-gaussian-approximation}, we obtain the following joint normal approximation.
	
	\begin{theorem}
		\label{thm:joint-normal-approximation}
		Under the system model in Section~\ref{sec:channelModel}, for any $\diamondsuit\in\{\mathrm{SG},\mathrm{ORB}\}$, there exists a constant $C>0$ independent of $n$, $M$, and $\Omega_n$ such that, for all $n\geq1$, $1\leq M\leq2^n$, and $1\leq \Omega_n\leq2^n$,
		\begin{align}
			\left|
			\epsilon_{\diamondsuit}(n,M,\Omega_n)
			-Q\left(
			\frac{\min\{I_{\diamondsuit}-R_n,\rho_n-H_{\diamondsuit}\}+\frac{\ln n}{2n}}
			{\sqrt{V_{\diamondsuit}/n}}
			\right)
			\right|
			\leq\frac{C}{\sqrt{n}}.
			\label{eq:joint-normal-approximation}
		\end{align}
	\end{theorem}
	
	\begin{IEEEproof}
		See Appendix~\ref{app:proof-joint-normal-approximation}.
	\end{IEEEproof}
	
	Theorem~\ref{thm:joint-normal-approximation} shows that the joint normal approximation is governed by the smaller of the coding rate gap $I_{\diamondsuit}-R_n$ and the query complexity gap $\rho_n-H_{\diamondsuit}$. Since $I_{\diamondsuit}+H_{\diamondsuit}=\ln 2$, these two gaps are equal if and only if
	\begin{align}
		R_n+\rho_n=\ln 2,
		\label{eq:joint-transition-condition}
	\end{align}
	or equivalently,
	\begin{align}
		M\Omega_n=2^n.
		\label{eq:joint-transition-condition-cardinality}
	\end{align}
	Accordingly, we distinguish between the following two regimes.
	
	\begin{itemize}
		\item \textit{Query-limited regime ($R_n+\rho_n<\ln 2$):} The query complexity gap is smaller than the coding rate gap, and the joint normal approximation reduces to
		\begin{align}
			\epsilon_{\diamondsuit}(n,M,\Omega_n)
			=Q\left(
			\frac{\rho_n-H_{\diamondsuit}+\frac{\ln n}{2n}}
			{\sqrt{V_{\diamondsuit}/n}}
			\right)+O(n^{-1/2}).
			\label{eq:query-limited-normal-approximation}
		\end{align}
		This approximation coincides with the Gaussian approximation for $\Pr[\mathsf{G}_n^{\diamondsuit}>\Omega_n]$ in Corollary~\ref{cor:query-limit-violation-probability}.
		
		\item \textit{Rate-limited regime ($R_n+\rho_n>\ln 2$):} The coding rate gap is smaller than the query complexity gap, and the joint normal approximation reduces to
		\begin{align}
			\epsilon_{\diamondsuit}(n,M,\Omega_n)
			=Q\left(
			\frac{I_{\diamondsuit}-R_n+\frac{\ln n}{2n}}
			{\sqrt{V_{\diamondsuit}/n}}
			\right)+O(n^{-1/2}).
			\label{eq:rate-limited-normal-approximation}
		\end{align}
		In this regime, the Gaussian argument depends on the coding rate $R_n$ but is independent of the query complexity exponent $\rho_n$.
	\end{itemize}
	
	The remainder terms in \eqref{eq:query-limited-normal-approximation} and \eqref{eq:rate-limited-normal-approximation} are uniform over all admissible $M$ and $\Omega_n$ in their respective regimes. At $R_n+\rho_n=\ln 2$, the two gaps coincide, and both approximations remain valid. Thus, \eqref{eq:joint-transition-condition} identifies a common transition boundary between the query-limited and rate-limited regimes in the joint normal approximation for both algorithms.
	
	The joint normal approximation in Theorem~\ref{thm:joint-normal-approximation} not only characterizes the block error probability for a given coding rate and query complexity exponent but also enables us to determine their joint achievable region under a prescribed block error probability constraint. We investigate this region in the following subsection.
	
	\subsection{Joint Achievable Region}
	\label{subsec:joint-achievable-region}
	
	In this subsection, we characterize the joint achievable region of the coding rate and query complexity exponent under a prescribed block error probability constraint. We first establish the first-order joint achievable region and then provide an ensemble-tight characterization of the finite-blocklength joint achievable region up to the third order.
	
	We first introduce the notion of first-order joint achievability.
	
	\begin{definition}
		\label{def:first-order-joint-achievable-region}
		For any $\diamondsuit\in\{\mathrm{SG},\mathrm{ORB}\}$ and fixed $\epsilon\in[0,1)$, a first-order rate pair $(R,\rho)\in[0,\ln 2]^2$ is said to be $\epsilon$-achievable if there exist sequences of codebook sizes $\{M_n\}$ and query limits $\{\Omega_n\}$ satisfying $1\leq M_n,\Omega_n\leq2^n$ such that
		\begin{align}
			\liminf_{n\to\infty}R_n&\geq R,
			\label{eq:first-order-achievable-rate}\\
			\limsup_{n\to\infty}\rho_n&\leq\rho,
			\label{eq:first-order-achievable-query-exponent}\\
			\limsup_{n\to\infty}\epsilon_{\diamondsuit}(n,M_n,\Omega_n)&\leq\epsilon,
			\label{eq:first-order-achievable-error-probability}
		\end{align}
		where $R_n=(\ln M_n)/n$ and $\rho_n=(\ln \Omega_n)/n$.
		
		The closure of the set of all $\epsilon$-achievable first-order rate pairs is denoted by $\mathcal{R}_{\diamondsuit}^{(1)}(\epsilon)$ and is referred to as the first-order joint achievable region.
	\end{definition}
	
	The following corollary provides an exact characterization of the first-order joint achievable region.
	
	\begin{corollary}
		\label{cor:first-order-joint-achievable-region}
		Under the system model in Section~\ref{sec:channelModel}, for any $\diamondsuit\in\{\mathrm{SG},\mathrm{ORB}\}$ and fixed $\epsilon\in[0,1)$, the first-order joint achievable region is given by
		\begin{align}
			\mathcal{R}_{\diamondsuit}^{(1)}(\epsilon)
			=
			\left\{
			(R,\rho):
			0\leq R\leq I_{\diamondsuit},\
			H_{\diamondsuit}\leq\rho\leq\ln 2
			\right\}.
			\label{eq:first-order-joint-achievable-region}
		\end{align}
	\end{corollary}
	
	\begin{IEEEproof}
		See Appendix~\ref{app:proof-first-order-joint-achievable-region}.
	\end{IEEEproof}
	
	Corollary~\ref{cor:first-order-joint-achievable-region} shows that the first-order joint achievable region is rectangular and independent of the target block error probability $\epsilon\in[0,1)$. Its boundaries are determined by the achievable rate $I_{\diamondsuit}$ and the asymptotic query complexity threshold $H_{\diamondsuit}$ of the corresponding algorithm. In particular, the corner point $(I_{\diamondsuit},H_{\diamondsuit})$ corresponds to the simultaneous achievability of the largest coding rate and the smallest query complexity exponent at the first-order scale.
	
	While Corollary~\ref{cor:first-order-joint-achievable-region} establishes the asymptotic boundaries of joint achievability, it does not characterize how these boundaries vary with the blocklength $n$ and the target block error probability $\epsilon$. To characterize joint achievability at finite blocklengths, we introduce the following definition.
	
	\begin{definition}
		\label{def:finite-blocklength-joint-achievable-region}
		For any $\diamondsuit\in\{\mathrm{SG},\mathrm{ORB}\}$, blocklength $n\geq1$, and target block error probability $\epsilon\in(0,1)$, the finite-blocklength joint achievable region is defined as
		\begin{align}
			\mathcal{R}_{\diamondsuit}(n,\epsilon)
			\triangleq
			\left\{
			(R_n,\rho_n):
			M,\Omega_n\in\{1,\ldots,2^n\},\
			\epsilon_{\diamondsuit}(n,M,\Omega_n)\leq\epsilon
			\right\}.
			\label{eq:finite-blocklength-joint-achievable-region}
		\end{align}
	\end{definition}
	
	The following corollary establishes matching achievability and converse bounds for the coding rate and query complexity exponent up to the third order.
	
	\begin{corollary}
		\label{cor:finite-blocklength-joint-region-bounds}
		Under the system model in Section~\ref{sec:channelModel}, for any $\diamondsuit\in\{\mathrm{SG},\mathrm{ORB}\}$ and fixed $\epsilon\in(0,1)$, there exists a constant $C>0$ independent of $n$, $M$, and $\Omega_n$ such that, for all sufficiently large $n$ and any rate pair $(R_n,\rho_n)$ corresponding to $1\leq M,\Omega_n\leq2^n$, the following statements hold.
		\begin{enumerate}
			\item \textit{Achievability:} If
			\begin{align}
				R_n&\leq I_{\diamondsuit}
				-\sqrt{\frac{V_{\diamondsuit}}{n}}Q^{-1}(\epsilon)
				+\frac{\ln n}{2n}-\frac{C}{n},
				\label{eq:third-order-achievable-rate-sufficient}\\
				\rho_n&\geq H_{\diamondsuit}
				+\sqrt{\frac{V_{\diamondsuit}}{n}}Q^{-1}(\epsilon)
				-\frac{\ln n}{2n}+\frac{C}{n},
				\label{eq:third-order-achievable-query-sufficient}
			\end{align}
			then $(R_n,\rho_n)\in\mathcal{R}_{\diamondsuit}(n,\epsilon)$.
			
			\item \textit{Converse:} If $(R_n,\rho_n)\in\mathcal{R}_{\diamondsuit}(n,\epsilon)$, then
			\begin{align}
				R_n&\leq I_{\diamondsuit}
				-\sqrt{\frac{V_{\diamondsuit}}{n}}Q^{-1}(\epsilon)
				+\frac{\ln n}{2n}+\frac{C}{n},
				\label{eq:third-order-achievable-rate-necessary}\\
				\rho_n&\geq H_{\diamondsuit}
				+\sqrt{\frac{V_{\diamondsuit}}{n}}Q^{-1}(\epsilon)
				-\frac{\ln n}{2n}-\frac{C}{n}.
				\label{eq:third-order-achievable-query-necessary}
			\end{align}
		\end{enumerate}
	\end{corollary}
	
	\begin{IEEEproof}
		See Appendix~\ref{app:proof-finite-blocklength-joint-region-bounds}.
	\end{IEEEproof}
	
	Corollary~\ref{cor:finite-blocklength-joint-region-bounds} provides an ensemble-tight characterization of the finite-blocklength joint achievable region up to the third order. Specifically, the achievability and converse bounds agree in their first-order, second-order, and third-order terms, with a gap of $2C/n=o((\ln n)/n)$ between the corresponding boundaries.
	
	A notable feature of Corollary~\ref{cor:finite-blocklength-joint-region-bounds} is the complementary relationship between the coding rate and query complexity exponent across all three orders. For each algorithm, the first-order terms are given by its achievable rate $I_{\diamondsuit}$ and the corresponding query complexity threshold $H_{\diamondsuit}=\ln 2-I_{\diamondsuit}$, respectively. At the second order, the same dispersion parameter $V_{\diamondsuit}$ governs both the coding rate and query complexity exponent, with correction terms of equal magnitude but opposite signs. A similar relationship holds at the third order, where the logarithmic correction terms are $(\ln n)/(2n)$ and $-(\ln n)/(2n)$, respectively. Notably, although the first- and second-order terms depend on the specific algorithm and channel statistics, the third-order logarithmic correction terms are common to both algorithms.
	
	For ORBGRAND, Corollary~\ref{cor:finite-blocklength-joint-region-bounds} extends our previous finite-blocklength analysis in \cite{li2026finite} in two respects. First, it explicitly incorporates a query limit and establishes a joint characterization of coding rate and query complexity up to the third order. Second, it complements the third-order achievability result in \cite{li2026finite} with a matching converse under the i.i.d. random-coding ensemble, thereby establishing the tightness of the third-order rate expansion within this ensemble.
	
\begin{figure}[htbp]
		\centering
		\scalebox{0.85}{%
			\begin{tikzpicture}[
				x=1.2cm,
				y=1.2cm,
				font=\footnotesize,
				>=Stealth,
				achievability/.style={draw=blue!65!black,line width=0.9pt},
				converse/.style={draw=black!75,dashed,line width=0.8pt},
				normalapprox/.style={draw=red!70!black,dash pattern=on 4pt off 2pt on 1pt off 2pt,line width=0.8pt},
				transition/.style={draw=black!55,densely dotted,line width=0.7pt},
				projection/.style={draw=black!45,dashed,line width=0.4pt}
				]
				
				\definecolor{regionAch}{RGB}{207,224,246}
				\definecolor{regionUnd}{RGB}{235,235,235}
				\definecolor{regionRate}{RGB}{252,224,194}
				\definecolor{regionQuery}{RGB}{219,235,201}
				\definecolor{regionBoth}{RGB}{248,205,213}
				
				\definecolor{textAch}{RGB}{35,75,135}
				\definecolor{textUnd}{RGB}{90,90,90}
				\definecolor{textRate}{RGB}{150,85,25}
				\definecolor{textQuery}{RGB}{65,110,35}
				\definecolor{textBoth}{RGB}{160,45,65}
				
				\def\plotmax{7.0}
				\def\ratecenter{3.4}
				\def\boundgap{0.7}
				
				\pgfmathsetmacro{\querycenter}{\plotmax-\ratecenter}
				\pgfmathsetmacro{\rminus}{\ratecenter-\boundgap}
				\pgfmathsetmacro{\rplus}{\ratecenter+\boundgap}
				\pgfmathsetmacro{\rhominus}{\querycenter-\boundgap}
				\pgfmathsetmacro{\rhoplus}{\querycenter+\boundgap}
				
				\fill[regionUnd]
				(0,0) rectangle (\plotmax,\plotmax);
				
				\fill[regionAch]
				(0,\rhoplus) rectangle (\rminus,\plotmax);
				
				\fill[regionRate]
				(\rplus,\rhominus) rectangle (\plotmax,\plotmax);
				
				\fill[regionQuery]
				(0,0) rectangle (\rplus,\rhominus);
				
				\fill[regionBoth]
				(\rplus,0) rectangle (\plotmax,\rhominus);
				
				\draw[black!35,line width=0.4pt]
				(0,\plotmax)--(\plotmax,\plotmax)--(\plotmax,0);
				
				\draw[transition]
				(0,\plotmax)--(\plotmax,0);
				
				\draw[achievability]
				(0,\rhoplus)--(\rminus,\rhoplus)--(\rminus,\plotmax);
				
				\draw[converse]
				(0,\rhominus)--(\rplus,\rhominus)--(\rplus,\plotmax);
				
				\draw[normalapprox]
				(0,\querycenter)--(\ratecenter,\querycenter)--(\ratecenter,\plotmax);
				
				\draw[projection]
				(\rminus,\rhoplus)--(\rminus,0);
				
				\draw[projection]
				(\ratecenter,\querycenter)--(\ratecenter,0);
				
				\draw[projection]
				(\rplus,\rhominus)--(\rplus,0);
				
				\fill[red!70!black]
				(\ratecenter,\querycenter) circle (1.7pt);
				
				\draw[->,line width=0.8pt]
				(0,0)--({\plotmax+0.35},0) node[right] {$R_n$};
				
				\draw[->,line width=0.8pt]
				(0,0)--(0,{\plotmax+0.35}) node[above] {$\rho_n$};
				
				\node[below left] at (0,0) {$0$};
				\node[below] at (\rminus,0) {$R^{-}$};
				\node[below] at (\ratecenter,0) {$R_{\diamondsuit}^{\mathrm{NA}}$};
				\node[below] at (\rplus,0) {$R^{+}$};
				\node[below] at (\plotmax,0) {$\ln 2$};
				
				\node[left] at (0,\rhominus) {$\rho^{-}$};
				\node[left] at (0,\querycenter) {$\rho_{\diamondsuit}^{\mathrm{NA}}$};
				\node[left] at (0,\rhoplus) {$\rho^{+}$};
				\node[left] at (0,\plotmax) {$\ln 2$};
				
				\node[
				align=center,
				text=textAch
				] at ({0.5*\rminus},{0.5*(\rhoplus+\plotmax)})
				{Guaranteed\\achievability\\[3pt]
					$\epsilon_{\diamondsuit}\leq\epsilon$};
				
				\node[
				align=center,
				text=textUnd
				] at ({0.5*\rminus},{0.5*(\rhoplus+\querycenter)})
				{Undetermined};
				
				\node[
				align=center,
				text=textRate
				] at ({0.5*(\rplus+\plotmax)},{0.5*(\rhoplus+\plotmax)})
				{Excessive coding rate\\[3pt]
					$R_n>R^{+}$};
				
				\node[
				align=center,
				text=textQuery
				] at ({0.5*\rminus},{0.55*\rhominus})
				{Insufficient query limit\\[3pt]
					$\rho_n<\rho^{-}$};
				
				\node[
				align=center,
				text=textBoth
				] at ({0.5*(\rplus+\plotmax)},{0.55*\rhominus})
				{Both constraints\\violated};
				
				\draw[<->,line width=0.6pt]
				(\rminus,0.65)--(\rplus,0.65)
				node[midway,above] {$2C/n$};
				
				\draw[projection]
				(\rminus,\rhoplus)--({\rplus+0.55},\rhoplus);
				
				\draw[projection]
				(\rplus,\rhominus)--({\rplus+0.55},\rhominus);
				
				\draw[<->,line width=0.6pt]
				({\rplus+0.55},\rhominus)--({\rplus+0.55},\rhoplus)
				node[midway,right] {$2C/n$};
				
				\draw[achievability]
				(0.15,{\plotmax+1.05})--(0.65,{\plotmax+1.05});
				
				\node[anchor=west]
				at (0.75,{\plotmax+1.05})
				{Achievability bound};
				
				\draw[converse]
				(0.15,{\plotmax+0.65})--(0.65,{\plotmax+0.65});
				
				\node[anchor=west]
				at (0.75,{\plotmax+0.65})
				{Converse bound};
				
				\draw[normalapprox]
				(3.85,{\plotmax+1.05})--(4.35,{\plotmax+1.05});
				
				\node[anchor=west]
				at (4.45,{\plotmax+1.05})
				{NA boundary};
				
				\draw[transition]
				(3.85,{\plotmax+0.65})--(4.35,{\plotmax+0.65});
				
				\node[anchor=west]
				at (4.45,{\plotmax+0.65})
				{$R_n+\rho_n=\ln 2$};
				
			\end{tikzpicture}%
		}
		\caption{Schematic illustration of the finite-blocklength joint achievable region for a prescribed target block error probability.}
		\label{fig:finite-blocklength-joint-region}
	\end{figure}
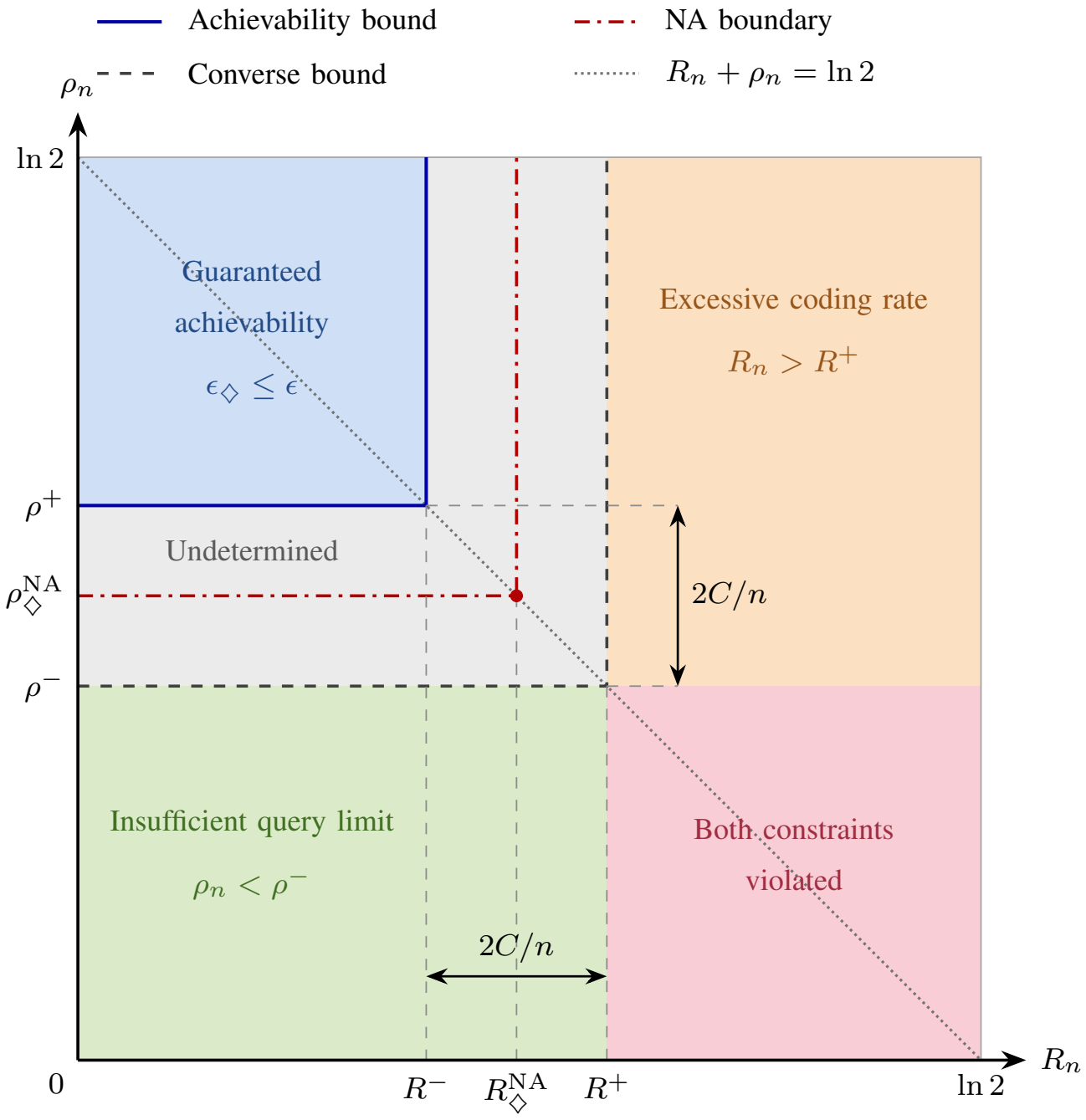

	To facilitate a geometric interpretation of Corollary~\ref{cor:finite-blocklength-joint-region-bounds}, we define the normal approximation boundaries for the coding rate and query complexity exponent as
	\begin{align}
		R_{\diamondsuit}^{\mathrm{NA}}(n,\epsilon)
		&\triangleq I_{\diamondsuit}
		-\sqrt{\frac{V_{\diamondsuit}}{n}}Q^{-1}(\epsilon)
		+\frac{\ln n}{2n},
		\label{eq:third-order-rate-approximation}\\
		\rho_{\diamondsuit}^{\mathrm{NA}}(n,\epsilon)
		&\triangleq H_{\diamondsuit}
		+\sqrt{\frac{V_{\diamondsuit}}{n}}Q^{-1}(\epsilon)
		-\frac{\ln n}{2n}.
		\label{eq:third-order-query-exponent-approximation}
	\end{align}
	For notational simplicity, we let
	\begin{align}
		R^{\pm}&=R_{\diamondsuit}^{\mathrm{NA}}(n,\epsilon)\pm\frac{C}{n},
		\label{eq:joint-region-rate-boundaries}\\
		\rho^{\pm}&=\rho_{\diamondsuit}^{\mathrm{NA}}(n,\epsilon)\pm\frac{C}{n}.
		\label{eq:joint-region-query-boundaries}
	\end{align}
	Fig.~\ref{fig:finite-blocklength-joint-region} illustrates the achievability, converse, and normal approximation boundaries, all of which are L-shaped. For $R_n\leq R^{-}$ and $\rho_n\geq\rho^{+}$, the block error probability is guaranteed not to exceed $\epsilon$. Conversely, if $R_n>R^{+}$ or $\rho_n<\rho^{-}$, the block error probability necessarily exceeds $\epsilon$. In the intermediate region between the achievability and converse boundaries, Corollary~\ref{cor:finite-blocklength-joint-region-bounds} alone is insufficient to determine whether the target block error probability constraint is satisfied.
	
	Furthermore, using $I_{\diamondsuit}+H_{\diamondsuit}=\ln 2$ and the definitions of the corresponding boundaries, we obtain
	\begin{align}
		R^{-}+\rho^{+}
		=R^{+}+\rho^{-}
		=R_{\diamondsuit}^{\mathrm{NA}}(n,\epsilon)
		+\rho_{\diamondsuit}^{\mathrm{NA}}(n,\epsilon)
		=\ln 2.
		\label{eq:joint-region-corner-relation}
	\end{align}
	Thus, the corner points of all three boundaries lie on the transition boundary between the query-limited and rate-limited regimes characterized by \eqref{eq:joint-transition-condition}. Although the locations of these corner points depend on the blocklength, target block error probability, channel statistics, and specific decoding algorithm, this geometric relationship remains unchanged.
	
	\begin{remark}
		\label{rem:comparison-with-existing-asymptotics}
		We note that the joint achievability of coding rate and query complexity has also been investigated in \cite{tan2025ensemble}, where first- and second-order joint achievable regions were established for discrete memoryless channels under a constant-composition random-coding ensemble using a universal guessing decoder based on empirical conditional entropy. The setting considered in this work differs from that in \cite{tan2025ensemble} in terms of the channel model, random-coding ensemble, and decoding rule. Specifically, we consider binary-input memoryless channels with continuously distributed bit reliabilities under an i.i.d. random-coding ensemble and establish algorithm-dependent characterizations for SGRAND and ORBGRAND. Furthermore, the uniform error bound in Theorem~\ref{thm:joint-normal-approximation} enables an ensemble-tight characterization of the finite-blocklength joint achievable region up to the third order, with explicit logarithmic correction terms and an $O(n^{-1})$ gap between the corresponding achievability and converse boundaries.
	\end{remark}
	
	\subsection{Query Complexity at Near-Optimal Coding Rates}
	\label{subsec:near-optimal-query-complexity}
	
	The finite-blocklength joint achievable region established in the preceding subsection allows us to investigate the minimum query limit required to achieve a given coding rate. In this subsection, we focus on preserving the third-order expansion of the maximum coding rate achievable without a query limit.
	
	For any $\diamondsuit\in\{\mathrm{SG},\mathrm{ORB}\}$ and target block error probability $\epsilon\in(0,1)$, define the maximum coding rate without a query limit (i.e., $\Omega_n=2^n$) under the i.i.d. random-coding ensemble as
	\begin{align}
		R_{\diamondsuit}^{\star}(n,\epsilon)
		\triangleq
		\max_{\substack{1\leq M\leq 2^n:\\
				\epsilon_{\diamondsuit}(n,M,2^n)\leq\epsilon}}
		\frac{\ln M}{n}.
		\label{eq:maximum-coding-rate-without-query-limit}
	\end{align}
	Setting $\Omega_n=2^n$ (i.e., $\rho_n=\ln 2$) in Corollary~\ref{cor:finite-blocklength-joint-region-bounds} yields matching achievability and converse bounds on the maximum coding rate, from which we obtain
	\begin{align}
		R_{\diamondsuit}^{\star}(n,\epsilon)
		=
		I_{\diamondsuit}
		-\sqrt{\frac{V_{\diamondsuit}}{n}}Q^{-1}(\epsilon)
		+\frac{\ln n}{2n}
		+O(n^{-1}).
		\label{eq:maximum-coding-rate-third-order-expansion}
	\end{align}
	
	For a given codebook size $M$ and target block error probability $\epsilon$, provided that $\epsilon_{\diamondsuit}(n,M,2^n)\leq\epsilon$, define the minimum query limit as
	\begin{align}
		\Omega_{\diamondsuit}^{\star}(n,M,\epsilon)
		\triangleq
		\min_{\substack{1\leq \Omega_n\leq 2^n:\\
				\epsilon_{\diamondsuit}(n,M,\Omega_n)\leq\epsilon}}
		\Omega_n.
		\label{eq:minimum-query-limit}
	\end{align}
	The following corollary characterizes the minimum query limit required to preserve the third-order expansion in \eqref{eq:maximum-coding-rate-third-order-expansion}.
	
	\begin{corollary}
		\label{cor:third-order-query-limit}
		Under the system model in Section~\ref{sec:channelModel}, for any $\diamondsuit\in\{\mathrm{SG},\mathrm{ORB}\}$ and fixed $\epsilon\in(0,1)$, there exists a sequence of codebook sizes $\{M_n\}$ satisfying
		\begin{align}
			\frac{\ln M_n}{n}
			=
			R_{\diamondsuit}^{\star}(n,\epsilon)
			+O(n^{-1}),
			\label{eq:third-order-rate-preservation}
		\end{align}
		such that $\Omega_{\diamondsuit}^{\star}(n,M_n,\epsilon)$ exists for all sufficiently large $n$ and satisfies
		\begin{align}
			\ln \Omega_{\diamondsuit}^{\star}(n,M_n,\epsilon)
			=
			nH_{\diamondsuit}
			+\sqrt{nV_{\diamondsuit}}Q^{-1}(\epsilon)
			-\frac{\ln n}{2}
			+O(1).
			\label{eq:minimum-query-limit-third-order-expansion}
		\end{align}
	\end{corollary}
	\begin{IEEEproof}
		See Appendix~\ref{app:proof-third-order-query-limit}.
	\end{IEEEproof}
	
	Corollary~\ref{cor:third-order-query-limit} shows that the third-order expansion of the maximum coding rate achievable without a query limit can be preserved with a query limit that is exponentially smaller than $2^n$. This observation is consistent with the capacity-achieving property of GRAND with abandonment established in \cite[Proposition~3]{duffy2019capacity}, where a query limit with an exponent arbitrarily close to the Shannon entropy rate of the noise suffices to achieve capacity. The present result provides a finer finite-blocklength characterization for SGRAND and ORBGRAND under a prescribed block error probability constraint. Specifically, the first-order growth exponent of the minimum query limit is given by $H_{\diamondsuit}$, while its second- and third-order corrections in the logarithmic domain are given by $\sqrt{nV_{\diamondsuit}}Q^{-1}(\epsilon)$ and $-(\ln n)/2$, respectively.
	
	Combining \eqref{eq:maximum-coding-rate-third-order-expansion}, \eqref{eq:third-order-rate-preservation}, and \eqref{eq:minimum-query-limit-third-order-expansion}, and recalling that $I_{\diamondsuit}+H_{\diamondsuit}=\ln 2$, we obtain
	\begin{align}
		\ln M_n+\ln \Omega_{\diamondsuit}^{\star}(n,M_n,\epsilon)
		=n\ln 2+O(1).
		\label{eq:third-order-rate-query-relation}
	\end{align}
	Equivalently,
	\begin{align}
		\Omega_{\diamondsuit}^{\star}(n,M_n,\epsilon)
		=\Theta\left(\frac{2^n}{M_n}\right).
		\label{eq:minimum-query-limit-scaling}
	\end{align}
	Thus, for an appropriately chosen sequence of codebook sizes, the third-order expansion of the maximum coding rate can be preserved with a query limit on the order of the ratio between the total number of possible EPs and the codebook size. This scaling is consistent with the transition condition $M\Omega_n=2^n$ established in \eqref{eq:joint-transition-condition-cardinality}.
	
	\subsection{Achievable Rate and Query Complexity Gaps Between SGRAND and ORBGRAND}
	\label{subsec:comparison-sg-orb}
	
	In our previous work \cite{li2024orbgrand}, we investigated the gap between the achievable rate of ORBGRAND and that of SGRAND, with the latter coinciding with the mutual information under the uniform input distribution. The joint characterization established in the preceding subsections allows us to revisit this gap from the perspective of both coding rate and query complexity. In particular, we show that the achievable rate gap admits an exact relative entropy representation, which also characterizes the gap between the first-order query complexity thresholds of the two algorithms.
	
	Recall that $\Lambda$ denotes the bit reliability and $\mathsf{E}$ denotes the corresponding hard-decision error indicator. Define
	\begin{align}
		p_{\mathrm{SG}}(\lambda)
		&\triangleq\Pr[\mathsf{E}=1\mid\Lambda=\lambda]
		=\frac{1}{1+\exp(\lambda)},
		\label{eq:sg-conditional-error-probability}\\
		p_{\mathrm{ORB}}(\lambda)
		&\triangleq\frac{1}{1+\exp(-\theta_{\mu}\Psi(\lambda))},
		\label{eq:orb-auxiliary-error-probability}
	\end{align}
	where $p_{\mathrm{ORB}}(\lambda)$ is an auxiliary conditional probability induced by the asymptotic decoding metric of ORBGRAND and $\theta_{\mu}$ is the unique solution to $K'(\theta_{\mu})=\mu$.
	
	The following proposition provides a unified characterization of the achievable rate gap and the first-order query complexity gap between SGRAND and ORBGRAND.
	
	\begin{proposition}
		\label{prop:rate-query-complexity-gap}
		Under the system model in Section~\ref{sec:channelModel}, we have
		\begin{align}
			&I_{\mathrm{SG}}-I_{\mathrm{ORB}}
			=H_{\mathrm{ORB}}-H_{\mathrm{SG}}
			\nonumber\\
			&=\mathbb{E}\left[
			D_{\mathrm{KL}}\left(
			\operatorname{Bern}(p_{\mathrm{SG}}(\Lambda))
			\middle\|
			\operatorname{Bern}(p_{\mathrm{ORB}}(\Lambda))
			\right)
			\right]\geq 0,
			\label{eq:rate-query-complexity-gap-relative-entropy}
		\end{align}
		where $D_{\mathrm{KL}}(\cdot\|\cdot)$ denotes the relative entropy (Kullback--Leibler divergence) and $\operatorname{Bern}(p)$ denotes the Bernoulli distribution with parameter $p$. Equality holds if and only if
		\begin{align}
			\Lambda=-\theta_\mu\Psi(\Lambda)\quad\text{a.s.}
			\label{eq:rate-query-complexity-gap-equality-condition}
		\end{align}
	\end{proposition}
	\begin{IEEEproof}
		See Appendix~\ref{app:proof-rate-query-complexity-gap}.
	\end{IEEEproof}
	
	Proposition~\ref{prop:rate-query-complexity-gap} reveals that the achievable rate loss of ORBGRAND relative to SGRAND is exactly equal to the increase in its first-order query complexity threshold. Both quantities are characterized by the expected relative entropy between the true conditional error distribution and the auxiliary distribution induced by the asymptotic decoding metric of ORBGRAND. Thus, the mismatch introduced by reliability ordering manifests itself in both a rate loss and an increase in query complexity.
	
	The equality condition in \eqref{eq:rate-query-complexity-gap-equality-condition} also provides a rigorous interpretation of the relationship between the achievable rate of ORBGRAND and the shape of the reliability CDF discussed in \cite{li2024orbgrand}. Specifically, ORBGRAND achieves the same rate and first-order query complexity threshold as SGRAND if and only if the reliability $\Lambda$ is proportional to its CDF value $\Psi(\Lambda)$ almost surely.
	
	Since $\Psi(\Lambda)$ is uniformly distributed on $[0,1]$, the equality condition in \eqref{eq:rate-query-complexity-gap-equality-condition} is equivalent to
	\begin{align}
		\Lambda\sim\operatorname{Unif}[0,-\theta_\mu].
		\label{eq:sg-orb-equal-performance-distribution}
	\end{align}
	Thus, the achievable rate loss and the first-order query complexity penalty of ORBGRAND both vanish if and only if the bit reliability is uniformly distributed over an interval starting at zero.
	
	We further examine the implications of Proposition~\ref{prop:rate-query-complexity-gap} for the minimum query limits established in Corollary~\ref{cor:third-order-query-limit}. For each $\diamondsuit\in\{\mathrm{SG},\mathrm{ORB}\}$, let $\{M_n^{\diamondsuit}\}$ be a codebook size sequence satisfying \eqref{eq:third-order-rate-preservation} and \eqref{eq:minimum-query-limit-third-order-expansion}. Subtracting the corresponding third-order expansions of the logarithmic minimum query limits, we obtain
	\begin{align}
		\ln\frac{\Omega_{\mathrm{ORB}}^{\star}(n,M_n^{\mathrm{ORB}},\epsilon)}
		{\Omega_{\mathrm{SG}}^{\star}(n,M_n^{\mathrm{SG}},\epsilon)}
		=n(I_{\mathrm{SG}}-I_{\mathrm{ORB}})
		+\sqrt{n}\left(\sqrt{V_{\mathrm{ORB}}}-\sqrt{V_{\mathrm{SG}}}\right)Q^{-1}(\epsilon)
		+O(1).
		\label{eq:sg-orb-query-limit-ratio-expansion}
	\end{align}
	Consequently,
	\begin{align}
		\lim_{n\to\infty}\frac{1}{n}
		\ln\frac{\Omega_{\mathrm{ORB}}^{\star}(n,M_n^{\mathrm{ORB}},\epsilon)}
		{\Omega_{\mathrm{SG}}^{\star}(n,M_n^{\mathrm{SG}},\epsilon)}
		=I_{\mathrm{SG}}-I_{\mathrm{ORB}}.
		\label{eq:sg-orb-query-limit-ratio-exponent}
	\end{align}
	Together with \eqref{eq:rate-query-complexity-gap-relative-entropy}, this result shows that the expected relative entropy not only quantifies the achievable rate loss of ORBGRAND but also determines the exponential growth rate of the ratio of the minimum query limits when the two algorithms operate at their respective near-optimal coding rates.
	
	\section{Numerical Results}
	\label{sec:numerical-results}
	
	In this section, we present numerical results to evaluate the accuracy of the Gaussian approximations for the true EP query position and the joint normal approximation for the block error probability of SGRAND and ORBGRAND with abandonment. We further investigate the finite-blocklength joint achievable regions of coding rate and query complexity.
	
	Throughout this section, we consider the BPSK-modulated AWGN channel, for which the channel output is given by
	\begin{align}
		\mathsf{Y}
		=\sqrt{P}(1-2\mathsf{X})+\mathsf{Z},
		\label{eq:awgn-channel-model}
	\end{align}
	where $\mathsf{Z}$ is a standard Gaussian random variable independent of $\mathsf{X}$, and $P$ denotes the signal-to-noise ratio (SNR). The corresponding LLR is given by $\mathsf{L}=2\sqrt{P}\mathsf{Y}$.
	
	For the numerical evaluation of SGRAND, we employ a
	two-sided quantization of the bit reliabilities to obtain
	lower and upper bounds on the true EP query position
	without explicitly enumerating all $2^n$ EPs.
	Specifically, for a given channel output, let $\lambda_i$
	denote the reliability of the $i$-th bit.
	With a quantization step size of $\Delta=0.002$, we define
	\begin{align}
		\tau_i^-
		&=\left\lfloor\frac{\lambda_i}{\Delta}\right\rfloor,
		\qquad
		\tau_i^+
		=\left\lceil\frac{\lambda_i}{\Delta}\right\rceil,
		\qquad i=1,\ldots,n.
		\label{eq:num-sg-reliability-quantization}
	\end{align}
	To exploit the cancellation of common terms in the
	soft-weight difference between an EP and the true EP,
	we further define
	\begin{align*}
		\beta_i^-
		&=(1-\mathsf{E}_i)\tau_i^+
		+\mathsf{E}_i\tau_i^-,
		\\
		\beta_i^+
		&=(1-\mathsf{E}_i)\tau_i^-
		+\mathsf{E}_i\tau_i^+.
	\end{align*}
	Using these integer weights, we define the lower and
	upper bounds on the true EP query position as
	\begin{align}
		\mathsf{G}_{n,\mathrm{lower}}^{\mathrm{SG}}
		&\triangleq
		\left|
		\left\{
		\underline{e}\in\{0,1\}^n:
		\sum_{i=1}^n\beta_i^-e_i
		\leq
		\sum_{i=1}^n\beta_i^-\mathsf{E}_i
		\right\}
		\right|,
		\\
		\mathsf{G}_{n,\mathrm{upper}}^{\mathrm{SG}}
		&\triangleq
		\left|
		\left\{
		\underline{e}\in\{0,1\}^n:
		\sum_{i=1}^n\beta_i^+e_i
		\leq
		\sum_{i=1}^n\beta_i^+\mathsf{E}_i
		\right\}
		\right|.
	\end{align}
	By construction, for any $\underline{e}\in\{0,1\}^n$,
	\begin{align*}
		\Delta\sum_{i=1}^n\beta_i^+(e_i-\mathsf{E}_i)
		\leq
		\sum_{i=1}^n\lambda_i(e_i-\mathsf{E}_i)
		\leq
		\Delta\sum_{i=1}^n\beta_i^-(e_i-\mathsf{E}_i).
	\end{align*}
	Since the bit reliabilities are independent and
	continuously distributed, distinct EPs have distinct
	soft weights almost surely.
	Consequently, the resulting bounds satisfy
	\begin{align}
		\mathsf{G}_{n,\mathrm{lower}}^{\mathrm{SG}}
		\leq
		\mathsf{G}_n^{\mathrm{SG}}
		\leq
		\mathsf{G}_{n,\mathrm{upper}}^{\mathrm{SG}}
		\quad\text{a.s.}
		\label{eq:num-sg-query-position-bracketing}
	\end{align}
	Both bounds can be computed via dynamic programming
	for integer-weight subset-sum counting.
	For the all-zero and all-one true EPs, both bounds
	are directly set to the exact query positions
	$1$ and $2^n$, respectively.
	The quantization is used solely for numerical evaluation
	and does not modify the original SGRAND query ordering.
	
	The bounds in \eqref{eq:num-sg-query-position-bracketing}
	directly yield
	\begin{align}
		\Pr\left[
		\mathsf{G}_{n,\mathrm{lower}}^{\mathrm{SG}}>\Omega_n
		\right]
		\leq
		\Pr\left[
		\mathsf{G}_n^{\mathrm{SG}}>\Omega_n
		\right]
		\leq
		\Pr\left[
		\mathsf{G}_{n,\mathrm{upper}}^{\mathrm{SG}}>\Omega_n
		\right].
		\label{eq:num-sg-query-overflow-bounds}
	\end{align}
	Furthermore, since $a_{n,M}(g)$ is nonincreasing in $g$,
	the conditional error probability
	$1-\mathbf{1}(g\leq\Omega_n)a_{n,M}(g)$
	is nondecreasing in $g$.
	Substituting the lower and upper bounds on the true EP
	query position into the exact expression in
	Theorem~\ref{thm:exact-error-probability}, we define
	\begin{align}
		\underline{\epsilon}_{\mathrm{SG}}
		&\triangleq
		1-
		\mathbb{E}\left[
		\mathbf{1}\left(
		\mathsf{G}_{n,\mathrm{lower}}^{\mathrm{SG}}
		\leq\Omega_n
		\right)
		a_{n,M}\left(
		\mathsf{G}_{n,\mathrm{lower}}^{\mathrm{SG}}
		\right)
		\right],
		\label{eq:num-sg-bler-lower-bound}
		\\
		\overline{\epsilon}_{\mathrm{SG}}
		&\triangleq
		1-
		\mathbb{E}\left[
		\mathbf{1}\left(
		\mathsf{G}_{n,\mathrm{upper}}^{\mathrm{SG}}
		\leq\Omega_n
		\right)
		a_{n,M}\left(
		\mathsf{G}_{n,\mathrm{upper}}^{\mathrm{SG}}
		\right)
		\right],
		\label{eq:num-sg-bler-upper-bound}
	\end{align}
	which satisfy
	\begin{align}
		\underline{\epsilon}_{\mathrm{SG}}
		\leq
		\epsilon_{\mathrm{SG}}(n,M,\Omega_n)
		\leq
		\overline{\epsilon}_{\mathrm{SG}}.
		\label{eq:num-sg-bler-bounds}
	\end{align}
	Accordingly, the lower and upper bounds on the
	ensemble-average block error probability yield outer
	and inner bounds, respectively, on the finite-blocklength
	joint achievable region.
	
	For ORBGRAND, the true EP query position is computed exactly through combinatorial counting, without quantization, with EPs of equal logistic weight ordered lexicographically in the reliability-ordered coordinates.
	
	\subsection{Gaussian Approximation of the True EP Query Position}
	\label{subsec:numerical-query-position}
	
	We first evaluate the accuracy of the Gaussian approximations for the logarithm of the true EP query position established in Theorems~\ref{thm:sg-query-position-gaussian-approximation} and~\ref{thm:orb-query-position-gaussian-approximation}. Specifically, we compare the probability $\Pr[\mathsf{G}_n^{\diamondsuit}>\Omega_n]$ obtained via Monte Carlo simulations with its normal approximation given in \eqref{eq:query-limit-violation-probability}, namely,
	\begin{align}
		Q\left(
		\frac{\rho_n-H_{\diamondsuit}+\frac{\ln n}{2n}}
		{\sqrt{V_{\diamondsuit}/n}}
		\right),
	\end{align}
	for different blocklengths and query complexity exponents.
	
	We consider four blocklengths, namely, $n=64$, $128$, $256$, and $512$.
	
	\begin{figure}[htbp]
		\centering
		\includegraphics[width=0.95\linewidth]{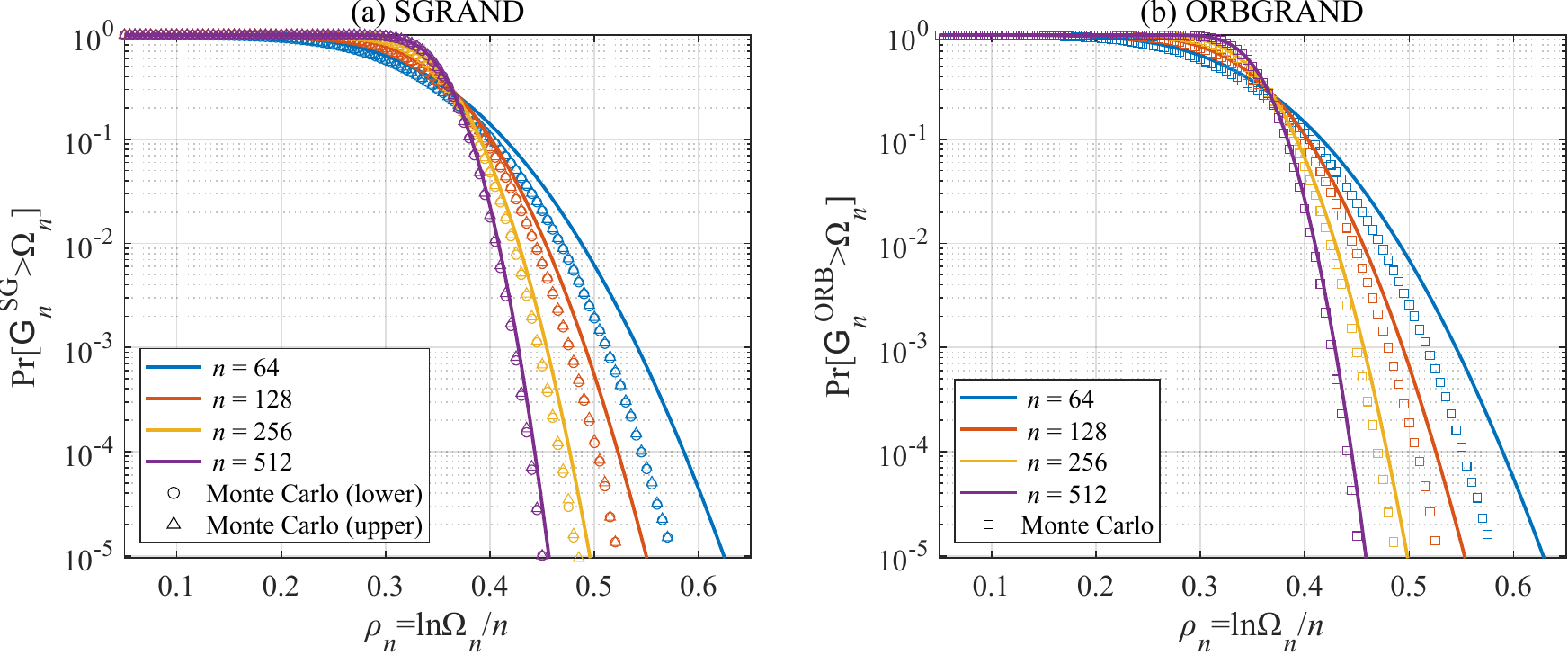}
		\caption{Probability that the true EP query position exceeds the query limit versus $\rho_n$ for different blocklengths at an SNR of $0$~dB.}
		\label{fig:query-position}
	\end{figure}
	
	Fig.~\ref{fig:query-position} shows the probability that the true EP query position exceeds the query limit as a function of $\rho_n$ for SGRAND and ORBGRAND at an SNR of $0$~dB. The solid lines represent the normal approximations, while the markers represent the corresponding Monte Carlo results. For SGRAND, the circles and triangles represent the lower and upper bound estimates, respectively, whereas for ORBGRAND, the squares represent the Monte Carlo estimates. For SGRAND, the lower and upper bound estimates are very close to each other, indicating that the two-sided quantization yields a tight bracket on the true EP query position for the considered settings. For both algorithms, the probability that the true EP query position exceeds the query limit decreases as $\rho_n$ increases, and the corresponding curves become steeper as the blocklength increases.
	
	The normal approximations exhibit good overall agreement with the Monte Carlo results for the considered blocklengths, although some relative deviations remain in the low-probability regime. This observation is consistent with Theorems~\ref{thm:sg-query-position-gaussian-approximation} and~\ref{thm:orb-query-position-gaussian-approximation}, which establish uniform Gaussian approximations in terms of absolute rather than relative errors. Consequently, the discrepancies observed on the logarithmic scale do not necessarily indicate large absolute approximation errors.
	
	\subsection{Block Error Probability Under Query Limits}
	\label{subsec:numerical-block-error-probability}
	
	We next investigate the block error probability of SGRAND and ORBGRAND under query limits for different coding rates and blocklengths. Specifically, we compare the Monte Carlo results obtained from the exact block error probability expression in Theorem~\ref{thm:exact-error-probability} with the joint normal approximation in \eqref{eq:joint-normal-approximation}, namely,
	\begin{align}
		Q\left(
		\frac{
			\min\{I_{\diamondsuit}-R_n,\rho_n-H_{\diamondsuit}\}
			+\frac{\ln n}{2n}
		}{
			\sqrt{V_{\diamondsuit}/n}
		}
		\right).
	\end{align}
	
	For SGRAND, the lower and upper bounds on the true EP query position are substituted into the exact expression in Theorem~\ref{thm:exact-error-probability} to obtain the corresponding lower and upper bounds on the ensemble-average block error probability. For ORBGRAND, the block error probability is estimated directly using the exact true EP query positions. In addition, the transition between the query-limited and rate-limited regimes in the joint normal approximation is indicated by vertical dashed lines according to \eqref{eq:joint-transition-condition}.
	
\begin{figure}[htbp]
		\centering
		\includegraphics[width=0.95\linewidth]{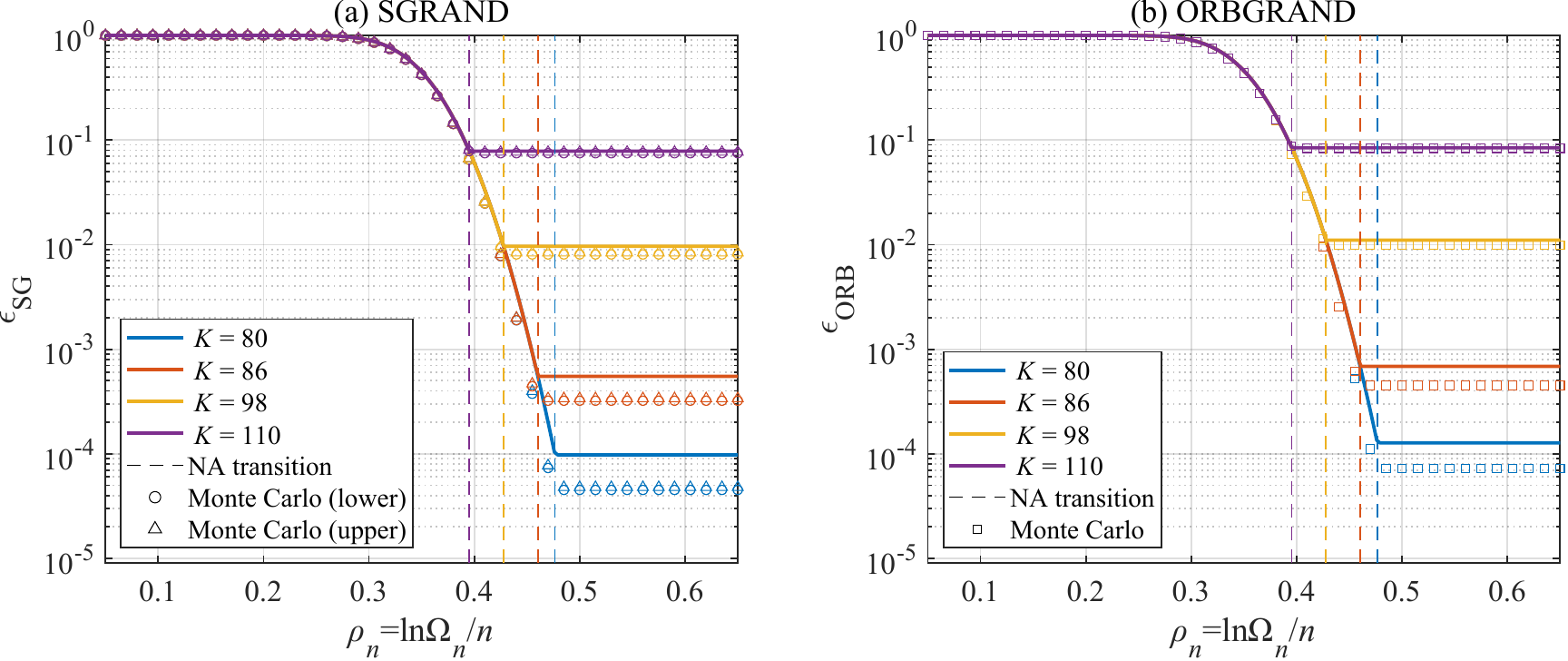}
		\caption{Block error probability versus $\rho_n$ for different coding rates at $n=256$ and an SNR of $0$~dB.}
		\label{fig:bler-different-rates}
	\end{figure}

	Fig.~\ref{fig:bler-different-rates} shows the block error probability of SGRAND and ORBGRAND as a function of $\rho_n$ for a fixed blocklength of $n=256$ and an SNR of $0$~dB. The codebook size is set to $M=2^K$, where $K=80$, $86$, $98$, and $110$, corresponding to coding rates of $K/n$ bits per channel use. For both algorithms, the curves corresponding to different coding rates nearly coincide when $\rho_n$ is small, indicating that decoding performance is primarily limited by the query limit. As $\rho_n$ increases, the curves gradually separate and approach their respective block error probability levels without query limits. A higher coding rate leads to a higher block error probability plateau and shifts the transition between the query-limited and rate-limited regimes in the joint normal approximation toward a smaller value of $\rho_n$, as predicted by \eqref{eq:joint-transition-condition}. For the considered coding rates, the joint normal approximations exhibit good overall agreement with the Monte Carlo results over a wide range of block error probabilities, although some relative deviations are observed in the low-error-probability regime. Furthermore, the lower and upper bound estimates for SGRAND remain close to each other, even at block error probabilities on the order of $10^{-5}$.
	
\begin{figure}[htbp]
		\centering
		\includegraphics[width=0.95\linewidth]{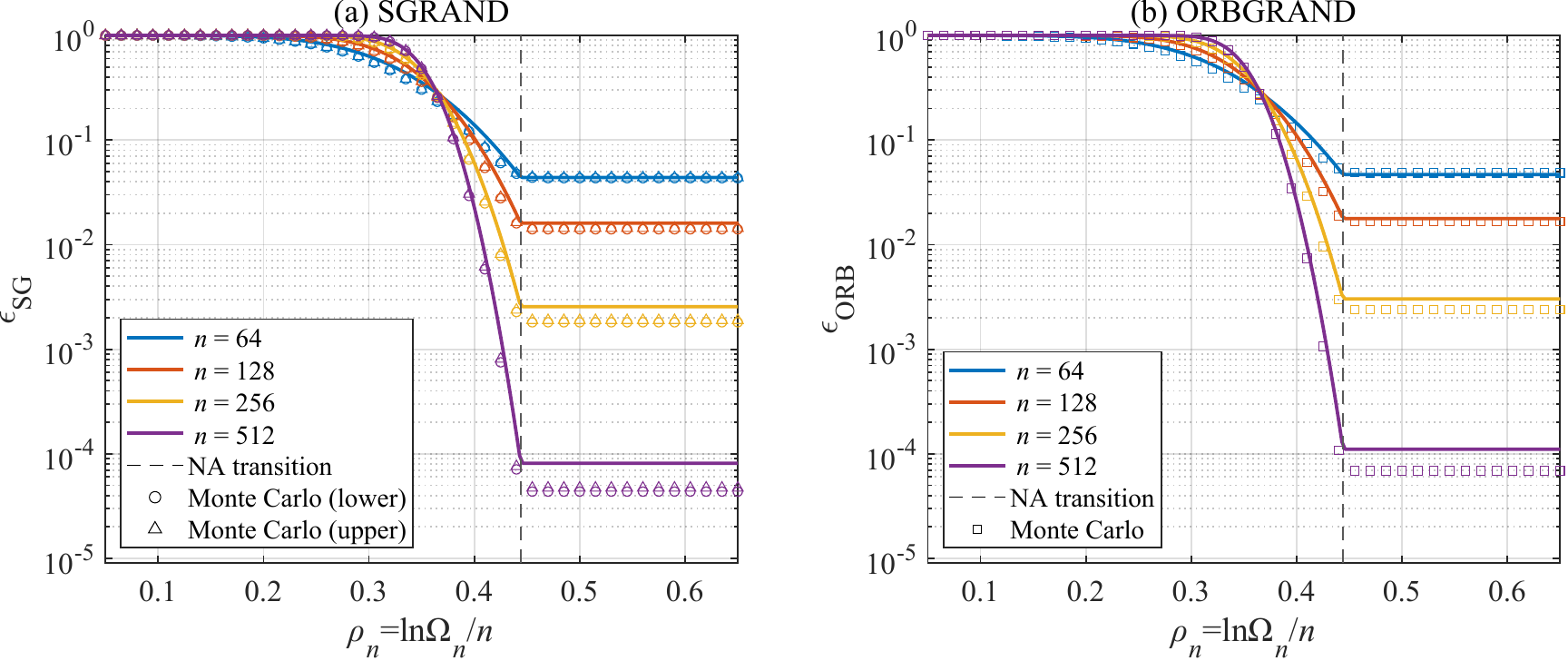}
		\caption{Block error probability versus $\rho_n$ for different blocklengths at a coding rate of $23/64$ bits per channel use and an SNR of $0$~dB.}
		\label{fig:bler-different-blocklengths}
	\end{figure}

	Fig.~\ref{fig:bler-different-blocklengths} shows the block error probability of SGRAND and ORBGRAND as a function of $\rho_n$ at an SNR of $0$~dB for a fixed coding rate of $23/64$ bits per channel use and blocklengths $n=64$, $128$, $256$, and $512$. This coding rate is chosen such that the number of information bits $K$ is an integer for all the considered blocklengths. Since the coding rate is fixed, the transition between the query-limited and rate-limited regimes in the joint normal approximation occurs at the same query complexity exponent $\rho_n=(41/64)\ln 2$ for all blocklengths, according to \eqref{eq:joint-transition-condition}. For both algorithms, the block error probability curves become steeper in the decreasing region as the blocklength increases, and the corresponding plateau levels decrease substantially. The joint normal approximations exhibit good overall agreement with the Monte Carlo results for all the considered blocklengths, although some relative deviations are observed in the low-error-probability regime, particularly for $n=512$.
	
	Furthermore, Figs.~\ref{fig:bler-different-rates} and~\ref{fig:bler-different-blocklengths} show that ORBGRAND achieves block error probabilities close to those of SGRAND under the considered settings, in both the query-limited and rate-limited regimes. This observation indicates that using the reliability ordering rather than the exact reliability values incurs only a small performance loss under the considered channel conditions, even in the presence of query limits.
	
	\subsection{Joint Achievable Regions}
	\label{subsec:numerical-joint-achievable-regions}
	
	We now investigate the finite-blocklength joint achievable regions in coding rate and query complexity for SGRAND and ORBGRAND under different target block error probabilities, blocklengths, and SNRs. According to Corollary~\ref{cor:finite-blocklength-joint-region-bounds}, the joint achievable region is approximated by the set of rate-query pairs satisfying
	\begin{align}
		R_n&\leq R_{\diamondsuit}^{\mathrm{NA}}(n,\epsilon),
		\\
		\rho_n&\geq \rho_{\diamondsuit}^{\mathrm{NA}}(n,\epsilon),
	\end{align}
	where the corresponding boundaries are given by
	\eqref{eq:third-order-rate-approximation} and
	\eqref{eq:third-order-query-exponent-approximation}, respectively, with the $O(n^{-1})$ remainder terms omitted.
	
	The numerical boundaries of the joint achievable regions are obtained by evaluating the nonasymptotic block error probability expression in Theorem~\ref{thm:exact-error-probability}. Specifically, for a given codebook size, we determine the minimum query limit satisfying the target block error probability constraint, while for a given query limit, we determine the maximum codebook size satisfying the same constraint. For SGRAND, the lower and upper bounds on the block error probability yield outer and inner boundary estimates of the joint achievable region, respectively. For ORBGRAND, the numerical boundary is obtained directly from the Monte Carlo estimates of the block error probability.
	
\begin{figure}[htbp]
		\centering
		\includegraphics[width=0.95\linewidth]{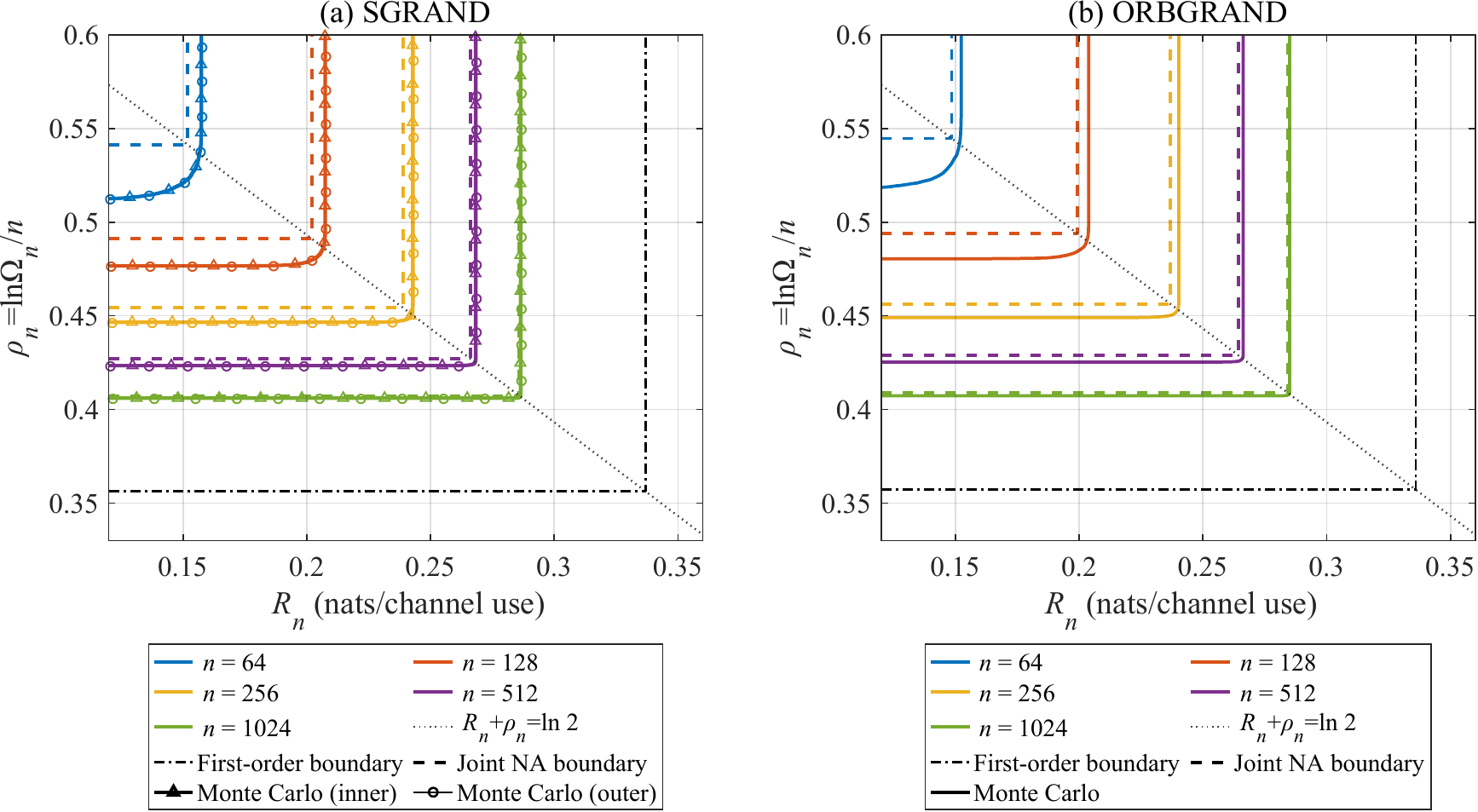}
		\caption{Joint achievable regions for different blocklengths at $\epsilon=10^{-3}$ and an SNR of $0$~dB.}
		\label{fig:joint-region-different-blocklengths}
	\end{figure}

	In the following figures, the solid lines represent the numerical boundary estimates, while the dashed lines represent the normal approximation boundaries given by \eqref{eq:third-order-rate-approximation} and \eqref{eq:third-order-query-exponent-approximation}. For SGRAND, the circles and triangles distinguish the outer and inner boundary estimates, respectively. The dotted lines represent the transition condition $R_n+\rho_n=\ln 2$ in \eqref{eq:joint-transition-condition}. In Fig.~\ref{fig:joint-region-different-blocklengths}, the dash-dotted lines further indicate the corresponding first-order boundaries.
	
	\begin{figure}[htbp]
		\centering
		\includegraphics[width=0.95\linewidth]{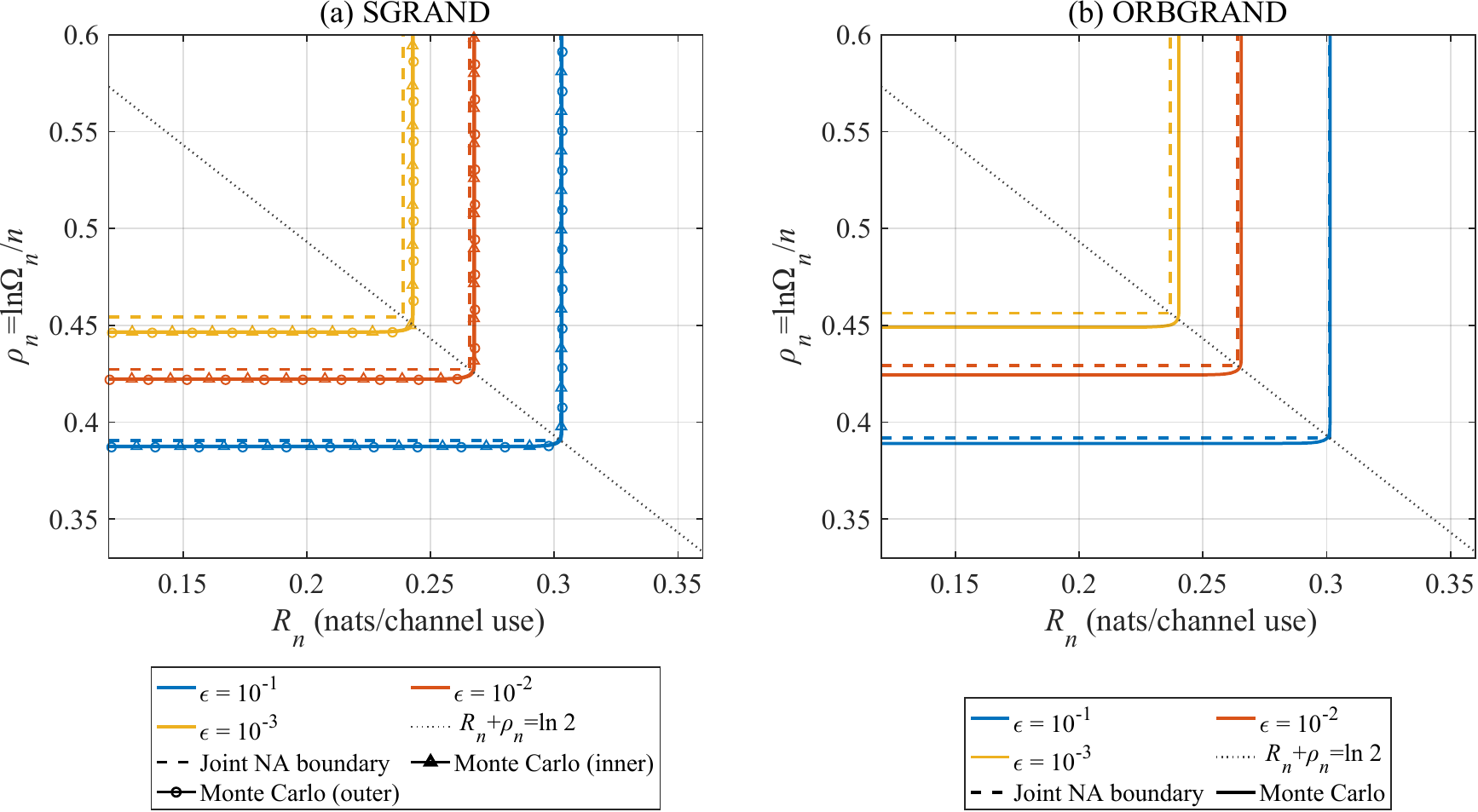}
		\caption{Joint achievable regions for different target block error probabilities at $n=256$ and an SNR of $0$~dB.}
		\label{fig:joint-region-different-error-probabilities}
	\end{figure}
	
	Fig.~\ref{fig:joint-region-different-error-probabilities} shows the joint achievable regions of SGRAND and ORBGRAND for a fixed blocklength of $n=256$ at an SNR of $0$~dB, with target block error probabilities $\epsilon=10^{-1}$, $10^{-2}$, and $10^{-3}$. For each target block error probability, the achievable region lies to the upper left of its corresponding boundary. As the target block error probability decreases, the joint achievable region shrinks, resulting in a lower maximum achievable coding rate and a higher minimum required query complexity exponent. This behavior reflects the increasingly stringent requirements on both coding rate and query complexity under more stringent reliability constraints. The normal approximation boundaries closely track the numerical boundary estimates for both algorithms. Moreover, the inner and outer boundary estimates for SGRAND remain close to each other over the considered range.
	
	Fig.~\ref{fig:joint-region-different-blocklengths} shows the joint achievable regions of SGRAND and ORBGRAND at an SNR of $0$~dB and a fixed target block error probability of $\epsilon=10^{-3}$ for blocklengths $n=64$, $128$, $256$, $512$, and $1024$. As the blocklength increases, the joint achievable region gradually expands toward the first-order joint achievable region characterized in Corollary~\ref{cor:first-order-joint-achievable-region}, allowing higher coding rates and lower query complexity exponents under the same target block error probability constraint. For both algorithms, noticeable discrepancies between the normal approximation boundaries and the numerical boundary estimates are observed at $n=64$, particularly in the query-limited regime. These discrepancies gradually diminish as the blocklength increases, and the two sets of boundaries become nearly indistinguishable at $n=1024$. This behavior is consistent with the third-order finite-blocklength characterization established in Corollary~\ref{cor:finite-blocklength-joint-region-bounds}.
	
\begin{figure}[htbp]
		\centering
		\includegraphics[width=0.95\linewidth]{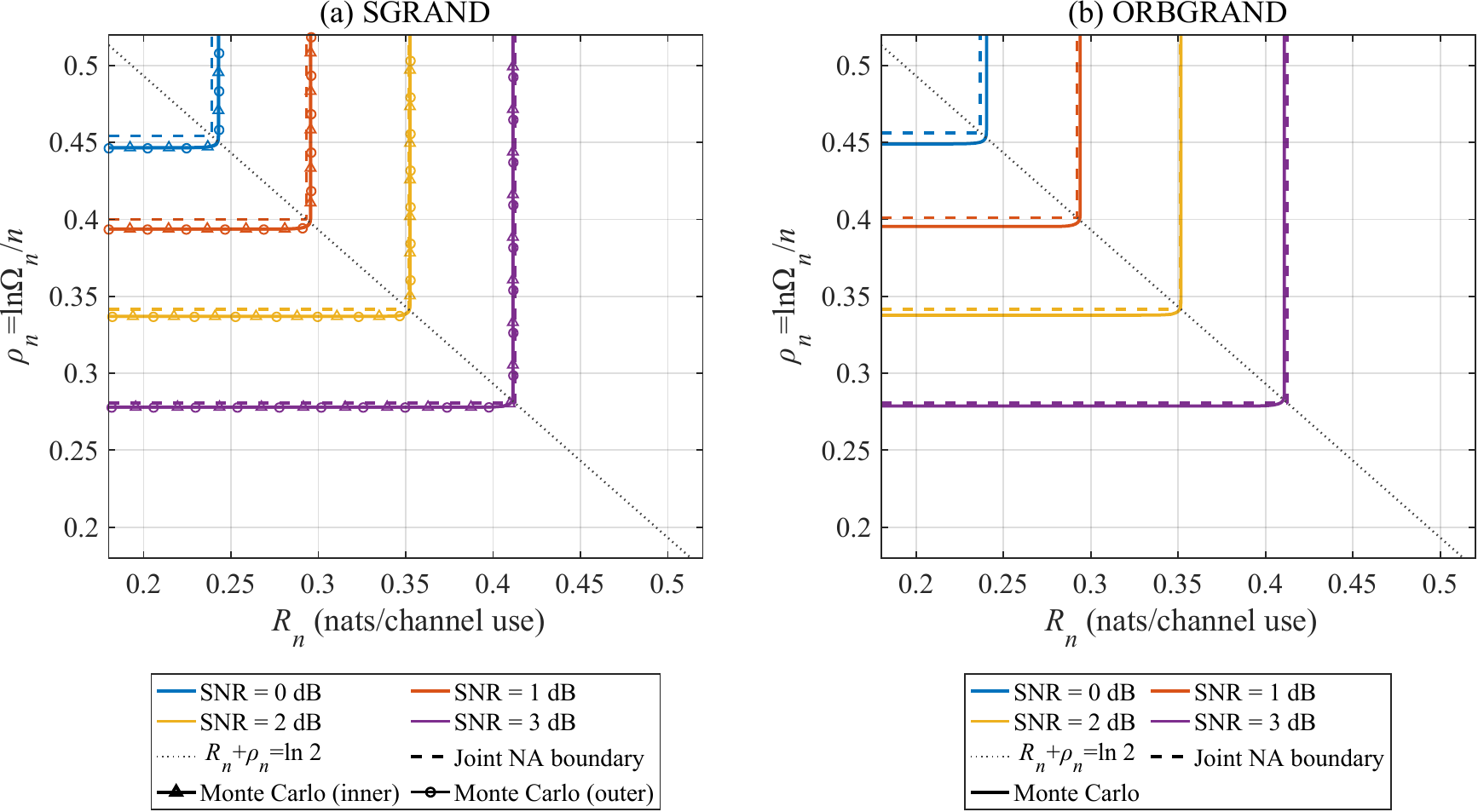}
		\caption{Joint achievable regions for different SNRs at $n=256$ and $\epsilon=10^{-3}$.}
		\label{fig:joint-region-different-snrs}
	\end{figure}

	Fig.~\ref{fig:joint-region-different-snrs} shows the joint achievable regions of SGRAND and ORBGRAND at SNRs of $0$, $1$, $2$, and $3$~dB for a fixed blocklength of $n=256$ and a target block error probability of $\epsilon=10^{-3}$. As the SNR increases, the joint achievable regions expand for both algorithms, allowing higher coding rates and lower query complexity exponents under the same target block error probability constraint. Although the locations of the region boundaries vary with the SNR, the corners of the normal approximation boundaries remain on the transition line $R_n+\rho_n=\ln 2$, as predicted by \eqref{eq:joint-transition-condition}. The normal approximation boundaries exhibit good agreement with the numerical boundary estimates across the considered SNR range, with some deviations near the corners. Furthermore, the joint achievable regions of ORBGRAND remain close to those of SGRAND across all the considered SNRs.
	
	Taken together, the numerical results demonstrate that the proposed normal approximation provides an effective characterization of the finite-blocklength joint achievable regions of SGRAND and ORBGRAND under different operating conditions. In particular, the results illustrate how the coding rate and query complexity jointly depend on the target block error probability, blocklength, and channel conditions. They also demonstrate that the normal approximation becomes increasingly accurate as the blocklength grows, providing an analytically tractable means of determining the tradeoff between coding rate and query complexity without extensive Monte Carlo simulations.

	\section{Conclusion}
	\label{sec:conclusion}
	
	In this paper, we have developed a finite-blocklength analytical framework for soft-information GRAND with abandonment, focusing on SGRAND and ORBGRAND. Under the i.i.d. uniform random-coding ensemble, we first derived an exact nonasymptotic expression for the block error probability in terms of the distribution of the true EP query position. We then established uniform Gaussian approximations for the logarithm of the true EP query position for both algorithms, leading to a unified joint normal approximation for the block error probability that characterizes the interplay between coding rate and query complexity and identifies the transition between the query-limited and rate-limited regimes. Based on this approximation, we established an ensemble-tight third-order characterization of the finite-blocklength joint achievable regions and derived the third-order asymptotic expansion of the minimum query limit required to preserve the third-order optimal coding rate. Furthermore, we established an exact relative entropy representation of the achievable rate gap between SGRAND and ORBGRAND, which also characterizes the gap between their first-order query complexity thresholds. Numerical results for the BPSK-modulated AWGN channel demonstrated the accuracy of the proposed approximations over a range of coding rates, query limits, blocklengths, and SNRs. These results provide a unified information-theoretic understanding of the relationship among coding rate, decoding reliability, and query complexity for soft-information GRAND at finite blocklengths.

	\section*{Acknowledgment}
	
	ChatGPT was used to improve the readability of the manuscript and to assist in reviewing mathematical proofs and checking numerical results. The authors independently verified all theoretical results, conducted all numerical experiments, and take full responsibility for the content of the manuscript.
	
	\section{Appendices}
	
	\subsection{Proof of Lemma~\ref{lem:competing-query-position}}
	\label{app:proof-competing-query-position}
	
	We first consider the case $M\geq 2$. As shown in the proof of Theorem~\ref{thm:exact-error-probability}, conditioned on $(\mathsf{W},\underline{\mathsf{X}},\underline{\mathsf{Y}})$, the competing-codeword query positions are independently and uniformly distributed over $\{1,\ldots,2^n\}$. Hence, by \eqref{eq:earliest-competing-query-position}, for any $k\in\{0,\ldots,2^n\}$, we have
	\begin{align}
		&\Pr[\mathsf{J}_n^{\diamondsuit}>k\mid\mathsf{W},\underline{\mathsf{X}},\underline{\mathsf{Y}}]
		\nonumber\\
		&=\prod_{w'\ne\mathsf{W}}
		\Pr[\mathsf{J}^{\diamondsuit}(w')>k\mid\mathsf{W},\underline{\mathsf{X}},\underline{\mathsf{Y}}]
		\nonumber\\
		&=\left(1-\frac{k}{2^n}\right)^{M-1}.
		\label{eq:conditional-competing-query-position-distribution}
	\end{align}
	Averaging \eqref{eq:conditional-competing-query-position-distribution} over $(\mathsf{W},\underline{\mathsf{X}},\underline{\mathsf{Y}})$ yields \eqref{eq:competing-query-position-distribution}.
	
	Comparing \eqref{eq:conditional-competing-query-position-distribution} with \eqref{eq:competing-query-position-distribution}, we conclude that $\mathsf{J}_n^{\diamondsuit}$ is independent of $(\mathsf{W},\underline{\mathsf{X}},\underline{\mathsf{Y}})$. Since $\mathsf{G}_n^{\diamondsuit}$ is a deterministic function of $(\underline{\mathsf{X}},\underline{\mathsf{Y}})$, it follows that $\mathsf{J}_n^{\diamondsuit}$ and $\mathsf{G}_n^{\diamondsuit}$ are independent.
	
	We next prove the uniform bound in \eqref{eq:competing-query-position-deviation}. Since $n(\ln 2-R_n)=\ln(2^n/M)$, we have
	\begin{align}
		\mathbb{E}\left[
		\left|\ln\mathsf{J}_n^{\diamondsuit}-n(\ln 2-R_n)\right|
		\right]
		=\mathbb{E}\left[
		\left(\ln\frac{M\mathsf{J}_n^{\diamondsuit}}{2^n}\right)^+
		\right]
		+\mathbb{E}\left[
		\left(\ln\frac{2^n}{M\mathsf{J}_n^{\diamondsuit}}\right)^+
		\right],
		\label{eq:competing-query-position-deviation-decomposition}
	\end{align}
	where $(x)^+\triangleq\max\{x,0\}$. We bound the two terms on the right-hand side of \eqref{eq:competing-query-position-deviation-decomposition} separately.
	
	By the tail-sum formula for nonnegative integer-valued random variables and \eqref{eq:competing-query-position-distribution}, we have
	\begin{align}
		\mathbb{E}[\mathsf{J}_n^{\diamondsuit}]
		&=\sum_{k=0}^{2^n-1}\Pr[\mathsf{J}_n^{\diamondsuit}>k]
		\nonumber\\
		&=\sum_{k=0}^{2^n-1}\left(1-\frac{k}{2^n}\right)^{M-1}
		\nonumber\\
		&\leq 1+\int_0^{2^n}\left(1-\frac{x}{2^n}\right)^{M-1}\mathrm{d}x
		\nonumber\\
		&=1+\frac{2^n}{M},
		\label{eq:competing-query-position-mean-bound}
	\end{align}
	where the inequality follows from the monotonicity of the integrand. Since $(\ln x)^+\leq x$ for any $x>0$, it follows from \eqref{eq:competing-query-position-mean-bound} and $M\leq 2^n$ that
	\begin{align}
		\mathbb{E}\left[
		\left(\ln\frac{M\mathsf{J}_n^{\diamondsuit}}{2^n}\right)^+
		\right]
		\leq\frac{M}{2^n}\mathbb{E}[\mathsf{J}_n^{\diamondsuit}]
		\leq 1+\frac{M}{2^n}
		\leq 2.
		\label{eq:competing-query-position-positive-deviation}
	\end{align}
	
	On the other hand, combining \eqref{eq:earliest-competing-query-position} with the union bound, we obtain, for any $t\geq0$,
	\begin{align}
		&\Pr\left[
		\mathsf{J}_n^{\diamondsuit}<\frac{2^n}{M}\exp(-t)
		\mid\mathsf{W},\underline{\mathsf{X}},\underline{\mathsf{Y}}
		\right]
		\nonumber\\
		&\leq\sum_{w'\ne\mathsf{W}}
		\Pr\left[
		\mathsf{J}^{\diamondsuit}(w')<\frac{2^n}{M}\exp(-t)
		\mid\mathsf{W},\underline{\mathsf{X}},\underline{\mathsf{Y}}
		\right]
		\nonumber\\
		&\leq\frac{M-1}{M}\exp(-t)
		\nonumber\\
		&\leq\exp(-t),
		\label{eq:competing-query-position-conditional-tail-bound}
	\end{align}
	where the second inequality follows from the conditional uniform distribution of the competing-codeword query positions. Averaging \eqref{eq:competing-query-position-conditional-tail-bound} over $(\mathsf{W},\underline{\mathsf{X}},\underline{\mathsf{Y}})$ yields
	\begin{align}
		\Pr\left[
		\mathsf{J}_n^{\diamondsuit}<\frac{2^n}{M}\exp(-t)
		\right]\leq\exp(-t).
		\label{eq:competing-query-position-tail-bound}
	\end{align}
	By the tail integral formula for nonnegative random variables and \eqref{eq:competing-query-position-tail-bound}, we have
	\begin{align}
		\mathbb{E}\left[
		\left(\ln\frac{2^n}{M\mathsf{J}_n^{\diamondsuit}}\right)^+
		\right]
		&=\int_0^\infty
		\Pr\left[
		\mathsf{J}_n^{\diamondsuit}<\frac{2^n}{M}\exp(-t)
		\right]\mathrm{d}t
		\nonumber\\
		&\leq\int_0^\infty\exp(-t)\mathrm{d}t
		\nonumber\\
		&=1.
		\label{eq:competing-query-position-negative-deviation}
	\end{align}
	
	Combining \eqref{eq:competing-query-position-deviation-decomposition}, \eqref{eq:competing-query-position-positive-deviation}, and \eqref{eq:competing-query-position-negative-deviation}, we obtain
	\begin{align}
		\mathbb{E}\left[
		\left|\ln\mathsf{J}_n^{\diamondsuit}-n(\ln 2-R_n)\right|
		\right]\leq 3.
	\end{align}
	Since the upper bound is independent of both $n$ and $M$, \eqref{eq:competing-query-position-deviation} holds uniformly for $2\leq M\leq 2^n$.
	
	Finally, consider the case $M=1$, for which $\mathsf{J}_n^{\diamondsuit}=2^n+1$ and $R_n=0$. Since $\mathsf{J}_n^{\diamondsuit}$ is deterministic, the first two properties hold trivially. Moreover,
	\begin{align}
		\mathbb{E}\left[
		\left|\ln\mathsf{J}_n^{\diamondsuit}-n(\ln 2-R_n)\right|
		\right]
		=\ln(1+2^{-n})
		\leq 2^{-n}
		\leq 3.
	\end{align}
	Thus, \eqref{eq:competing-query-position-deviation} also holds for $M=1$, completing the proof.
	
	\subsection{Proof of Lemma~\ref{lem:sg-query-position-approximation}}
	\label{app:proof-sg-query-position-approximation}
	
	We first establish a conditional concentration bound for $\mathsf{S}_n$. It follows from \eqref{eq:ep-posterior-probability} that, conditioned on $\underline{\mathsf{Y}}$, the components $\mathsf{E}_1,\ldots,\mathsf{E}_n$ are mutually independent and satisfy
	\begin{align}
		\Pr[\mathsf{E}_i=1\mid\underline{\mathsf{Y}}]
		=\frac{1}{1+\exp(\Lambda_i)}.
		\label{eq:conditional-bit-error-probability}
	\end{align}
	To simplify the proof, let
	\begin{align}
		p_{\mathrm{e}}(\lambda)&\triangleq\frac{1}{1+\exp(\lambda)},
		\label{eq:bit-error-probability-function}\\
		v_{\mathrm{e}}(\lambda)&\triangleq\lambda^2p_{\mathrm{e}}(\lambda)[1-p_{\mathrm{e}}(\lambda)].
		\label{eq:conditional-variance-function}
	\end{align}
	Using \eqref{eq:negative-log-posterior-sum} and the conditional independence of $\mathsf{E}_1,\ldots,\mathsf{E}_n$, we obtain
	\begin{align}
		\operatorname{Var}[\mathsf{S}_n\mid\underline{\mathsf{Y}}]
		=\sum_{i=1}^{n}v_{\mathrm{e}}(\Lambda_i).
		\label{eq:sg-conditional-variance}
	\end{align}
	For any $\lambda\geq 0$, we have
	\begin{align}
		0\leq v_{\mathrm{e}}(\lambda)
		\leq\lambda^2\exp(-\lambda)
		\leq4\exp(-2).
		\label{eq:conditional-variance-function-bound}
	\end{align}
	Thus, $v_{\mathrm{e}}(\lambda)$ is bounded. Moreover, since $\Lambda$ is real-valued and has a continuous distribution, we have $\Pr[\Lambda>0]=1$, and hence $v_{\mathrm{e}}(\Lambda)>0$ almost surely. It follows that
	\begin{align}
		0<\mathbb{E}[v_{\mathrm{e}}(\Lambda)]<\infty.
		\label{eq:mean-conditional-variance-positive}
	\end{align}
	
	Define the event
	\begin{align}
		\mathcal{T}_n\triangleq
		\left\{
		\sum_{i=1}^{n}v_{\mathrm{e}}(\Lambda_i)
		\geq\frac{n}{2}\mathbb{E}[v_{\mathrm{e}}(\Lambda)]
		\right\}.
		\label{eq:sg-typical-event}
	\end{align}
	Since $v_{\mathrm{e}}(\Lambda_1),\ldots,v_{\mathrm{e}}(\Lambda_n)$ are i.i.d. and bounded, Chebyshev's inequality yields
	\begin{align}
		\Pr[\mathcal{T}_n^{\mathrm{c}}]
		\leq
		\frac{4\operatorname{Var}[v_{\mathrm{e}}(\Lambda)]}
		{n(\mathbb{E}[v_{\mathrm{e}}(\Lambda)])^2}
		=O(n^{-1}).
		\label{eq:sg-atypical-event-probability}
	\end{align}
	
	We next consider the conditional third absolute central moments of the summands in \eqref{eq:negative-log-posterior-sum}. Since $\ln(1+\exp(-\Lambda_i))$ is deterministic conditioned on $\underline{\mathsf{Y}}$ and $|\mathsf{E}_i-p_{\mathrm{e}}(\Lambda_i)|\leq1$, we have
	\begin{align}
		&\mathbb{E}\left[
		|\Lambda_i\mathsf{E}_i-\Lambda_i p_{\mathrm{e}}(\Lambda_i)|^3
		\mid\underline{\mathsf{Y}}
		\right]
		\nonumber\\
		&\leq\Lambda_i^3
		\mathbb{E}\left[
		|\mathsf{E}_i-p_{\mathrm{e}}(\Lambda_i)|^2
		\mid\underline{\mathsf{Y}}
		\right]
		\nonumber\\
		&=\Lambda_i^3p_{\mathrm{e}}(\Lambda_i)[1-p_{\mathrm{e}}(\Lambda_i)]
		\nonumber\\
		&\leq\Lambda_i^3\exp(-\Lambda_i)
		\nonumber\\
		&\leq27\exp(-3).
		\label{eq:sg-conditional-third-moment-bound}
	\end{align}
	Thus, the conditional third absolute central moments are uniformly bounded. Furthermore, combining \eqref{eq:sg-conditional-variance} and \eqref{eq:sg-typical-event} yields, on $\mathcal{T}_n$,
	\begin{align}
		\operatorname{Var}[\mathsf{S}_n\mid\underline{\mathsf{Y}}]
		\geq\frac{n}{2}\mathbb{E}[v_{\mathrm{e}}(\Lambda)].
		\label{eq:sg-conditional-variance-lower-bound}
	\end{align}
	The Berry--Esseen theorem for independent but not necessarily identically distributed random variables \cite{petrov1975sums} ensures the existence of a constant $C_1>0$, independent of $n$ and $\underline{\mathsf{Y}}$, such that on $\mathcal{T}_n$,
	\begin{align}
		\sup_{t\in\mathbb{R}}
		\left|
		\Pr\left[
		\frac{\mathsf{S}_n-\mathbb{E}[\mathsf{S}_n\mid\underline{\mathsf{Y}}]}
		{\sqrt{\operatorname{Var}[\mathsf{S}_n\mid\underline{\mathsf{Y}}]}}
		\leq t
		\mid\underline{\mathsf{Y}}
		\right]
		-\Phi(t)
		\right|
		\leq\frac{C_1}{\sqrt{n}},
		\label{eq:sg-conditional-berry-esseen}
	\end{align}
	where $\Phi(\cdot)$ denotes the standard Gaussian CDF.
	
	Combining \eqref{eq:sg-conditional-berry-esseen} and \eqref{eq:sg-conditional-variance-lower-bound} with the boundedness of the standard Gaussian PDF, we obtain, on $\mathcal{T}_n$, for any $x\in\mathbb{R}$ and $a\geq0$,
	\begin{align}
		\Pr[x<\mathsf{S}_n\leq x+a\mid\underline{\mathsf{Y}}]
		&\leq
		\frac{a}{\sqrt{2\pi\operatorname{Var}[\mathsf{S}_n\mid\underline{\mathsf{Y}}]}}
		+\frac{2C_1}{\sqrt{n}}
		\nonumber\\
		&\leq
		\frac{a}{\sqrt{\pi n\mathbb{E}[v_{\mathrm{e}}(\Lambda)]}}
		+\frac{2C_1}{\sqrt{n}}.
		\label{eq:sg-conditional-concentration-intermediate}
	\end{align}
	Consequently, there exists a constant $C_2>0$, independent of $n$ and $\underline{\mathsf{Y}}$, such that on $\mathcal{T}_n$,
	\begin{align}
		\Pr[x<\mathsf{S}_n\leq x+a\mid\underline{\mathsf{Y}}]
		\leq\frac{C_2(1+a)}{\sqrt{n}},
		\label{eq:sg-conditional-concentration-bound}
	\end{align}
	uniformly for all $x\in\mathbb{R}$ and $a\geq0$.
	
	We next establish the relationship between $\mathsf{G}_n^{\mathrm{SG}}$ and $\mathsf{S}_n$. For a given channel output $\underline{y}$ and any EP $\underline{e}\in\{0,1\}^n$, define
	\begin{align}
		s_n(\underline{e},\underline{y})
		\triangleq-\ln P_{\underline{\mathsf{E}}\mid\underline{\mathsf{Y}}}(\underline{e}\mid\underline{y}).
		\label{eq:ep-negative-log-posterior-function}
	\end{align}
	Since SGRAND queries EPs in non-increasing order of their posterior probabilities, the true EP query position satisfies
	\begin{align}
		\mathsf{G}_n^{\mathrm{SG}}
		\leq
		\left|
		\left\{
		\underline{e}\in\{0,1\}^n:
		s_n(\underline{e},\underline{\mathsf{Y}})\leq\mathsf{S}_n
		\right\}
		\right|.
		\label{eq:sg-query-position-counting-bound}
	\end{align}
	For any $s\in\mathbb{R}$, the number of EPs satisfying $s_n(\underline{e},\underline{\mathsf{Y}})\leq s$ can be expressed as
	\begin{align}
		&\left|
		\left\{
		\underline{e}\in\{0,1\}^n:
		s_n(\underline{e},\underline{\mathsf{Y}})\leq s
		\right\}
		\right|
		\nonumber\\
		&=\sum_{\underline{e}\in\{0,1\}^n}
		\mathbf{1}(s_n(\underline{e},\underline{\mathsf{Y}})\leq s)
		\nonumber\\
		&=\mathbb{E}\left[
		\exp(\mathsf{S}_n)\mathbf{1}(\mathsf{S}_n\leq s)
		\mid\underline{\mathsf{Y}}
		\right],
		\label{eq:sg-ep-counting-identity}
	\end{align}
	where the last equality follows from
	$\exp(s_n(\underline{e},\underline{\mathsf{Y}}))
	P_{\underline{\mathsf{E}}\mid\underline{\mathsf{Y}}}
	(\underline{e}\mid\underline{\mathsf{Y}})=1$.
	
	Partitioning the interval $(-\infty,s]$ into disjoint intervals $(s-j-1,s-j]$, $j=0,1,\ldots$, we obtain
	\begin{align}
		&\mathbb{E}\left[
		\exp(\mathsf{S}_n)\mathbf{1}(\mathsf{S}_n\leq s)
		\mid\underline{\mathsf{Y}}
		\right]
		\nonumber\\
		&=\sum_{j=0}^{\infty}
		\mathbb{E}\left[
		\exp(\mathsf{S}_n)
		\mathbf{1}(s-j-1<\mathsf{S}_n\leq s-j)
		\mid\underline{\mathsf{Y}}
		\right]
		\nonumber\\
		&\leq\sum_{j=0}^{\infty}
		\exp(s-j)
		\Pr[s-j-1<\mathsf{S}_n\leq s-j\mid\underline{\mathsf{Y}}].
		\label{eq:sg-ep-counting-partition}
	\end{align}
	Applying \eqref{eq:sg-conditional-concentration-bound} with $a=1$, on $\mathcal{T}_n$ we have
	\begin{align}
		&\mathbb{E}\left[
		\exp(\mathsf{S}_n)\mathbf{1}(\mathsf{S}_n\leq s)
		\mid\underline{\mathsf{Y}}
		\right]
		\nonumber\\
		&\leq\frac{2C_2\exp(s)}{\sqrt{n}}
		\sum_{j=0}^{\infty}\exp(-j)
		\nonumber\\
		&=\frac{2C_2\exp(s)}
		{[1-\exp(-1)]\sqrt{n}}.
		\label{eq:sg-ep-counting-uniform-bound}
	\end{align}
	Since the above bound holds uniformly for all $s\in\mathbb{R}$, combining \eqref{eq:sg-query-position-counting-bound} and \eqref{eq:sg-ep-counting-identity} and evaluating the bound at $s=\mathsf{S}_n$ yields
	\begin{align}
		\mathsf{G}_n^{\mathrm{SG}}
		\leq\frac{C_3\exp(\mathsf{S}_n)}{\sqrt{n}}
		\label{eq:sg-query-position-upper-bound}
	\end{align}
	on $\mathcal{T}_n$, where $C_3\geq1$ is a constant independent of $n$ and $\underline{\mathsf{Y}}$. Taking logarithms on both sides of \eqref{eq:sg-query-position-upper-bound}, we obtain
	\begin{align}
		\ln\mathsf{G}_n^{\mathrm{SG}}+\frac{1}{2}\ln n
		\leq\mathsf{S}_n+\ln C_3.
		\label{eq:sg-log-query-position-upper-bound}
	\end{align}
	
	Finally, we bound the difference between the CDFs of $\ln\mathsf{G}_n^{\mathrm{SG}}+\frac{1}{2}\ln n$ and $\mathsf{S}_n$. For any $x\in\mathbb{R}$, \eqref{eq:sg-log-query-position-upper-bound} yields
	\begin{align}
		\Pr\left[
		\mathsf{S}_n\leq x,
		\ln\mathsf{G}_n^{\mathrm{SG}}+\frac{1}{2}\ln n>x
		\right]
		\leq\Pr[\mathcal{T}_n^{\mathrm{c}}]
		+\Pr[x-\ln C_3<\mathsf{S}_n\leq x,\mathcal{T}_n].
		\label{eq:sg-first-discrepancy-event-bound}
	\end{align}
	Since $\mathcal{T}_n$ is determined by $\underline{\mathsf{Y}}$, the law of total expectation and \eqref{eq:sg-conditional-concentration-bound} yield
	\begin{align}
		&\Pr[x-\ln C_3<\mathsf{S}_n\leq x,\mathcal{T}_n]
		\nonumber\\
		&=\mathbb{E}\left[
		\mathbf{1}(\mathcal{T}_n)
		\Pr[x-\ln C_3<\mathsf{S}_n\leq x\mid\underline{\mathsf{Y}}]
		\right]
		\nonumber\\
		&\leq\frac{C_2(1+\ln C_3)}{\sqrt{n}}.
		\label{eq:sg-first-discrepancy-concentration-bound}
	\end{align}
	Combining \eqref{eq:sg-atypical-event-probability}, \eqref{eq:sg-first-discrepancy-event-bound}, and \eqref{eq:sg-first-discrepancy-concentration-bound}, we obtain
	\begin{align}
		\Pr\left[
		\mathsf{S}_n\leq x,
		\ln\mathsf{G}_n^{\mathrm{SG}}+\frac{1}{2}\ln n>x
		\right]
		=O(n^{-1/2}),
		\label{eq:sg-first-discrepancy-probability}
	\end{align}
	uniformly for all $x\in\mathbb{R}$.
	
	On the other hand, for any $x\in\mathbb{R}$,
	\begin{align}
		\left\{
		\ln\mathsf{G}_n^{\mathrm{SG}}+\frac{1}{2}\ln n\leq x,
		\mathsf{S}_n>x
		\right\}
		=\left\{
		\mathsf{G}_n^{\mathrm{SG}}\leq\frac{\exp(x)}{\sqrt{n}},
		\mathsf{S}_n>x
		\right\}.
		\label{eq:sg-second-discrepancy-event}
	\end{align}
	For a given channel output, there are at most $\lfloor\exp(x)/\sqrt{n}\rfloor$ EPs whose query positions do not exceed $\exp(x)/\sqrt{n}$. Moreover, the condition $\mathsf{S}_n>x$ implies that each EP in the event in \eqref{eq:sg-second-discrepancy-event} has a posterior probability less than $\exp(-x)$. Therefore,
	\begin{align}
		&\Pr\left[
		\ln\mathsf{G}_n^{\mathrm{SG}}+\frac{1}{2}\ln n\leq x,
		\mathsf{S}_n>x
		\mid\underline{\mathsf{Y}}
		\right]
		\nonumber\\
		&\leq
		\left\lfloor\frac{\exp(x)}{\sqrt{n}}\right\rfloor
		\exp(-x)
		\nonumber\\
		&\leq\frac{1}{\sqrt{n}}.
		\label{eq:sg-second-discrepancy-conditional-bound}
	\end{align}
	Averaging \eqref{eq:sg-second-discrepancy-conditional-bound} over $\underline{\mathsf{Y}}$ yields
	\begin{align}
		\Pr\left[
		\ln\mathsf{G}_n^{\mathrm{SG}}+\frac{1}{2}\ln n\leq x,
		\mathsf{S}_n>x
		\right]
		\leq\frac{1}{\sqrt{n}}.
		\label{eq:sg-second-discrepancy-probability}
	\end{align}
	
	The two CDFs satisfy the identity
	\begin{align}
		&\Pr\left[
		\ln\mathsf{G}_n^{\mathrm{SG}}+\frac{1}{2}\ln n\leq x
		\right]-\Pr[\mathsf{S}_n\leq x]
		\nonumber\\
		&=\Pr\left[
		\ln\mathsf{G}_n^{\mathrm{SG}}+\frac{1}{2}\ln n\leq x,
		\mathsf{S}_n>x
		\right]
		-\Pr\left[
		\mathsf{S}_n\leq x,
		\ln\mathsf{G}_n^{\mathrm{SG}}+\frac{1}{2}\ln n>x
		\right].
		\label{eq:sg-cdf-difference-identity}
	\end{align}
	Combining \eqref{eq:sg-cdf-difference-identity} with the uniform bounds in \eqref{eq:sg-first-discrepancy-probability} and \eqref{eq:sg-second-discrepancy-probability} shows that there exists a constant $C>0$ independent of $n$ such that, for every positive integer $n$,
	\begin{align}
		\sup_{x\in\mathbb{R}}
		\left|
		\Pr\left[
		\ln\mathsf{G}_n^{\mathrm{SG}}+\frac{1}{2}\ln n\leq x
		\right]
		-\Pr[\mathsf{S}_n\leq x]
		\right|
		\leq\frac{C}{\sqrt{n}}.
	\end{align}
	This completes the proof.
	
	\subsection{Proof of Theorem~\ref{thm:sg-query-position-gaussian-approximation}}
	\label{app:proof-sg-query-position-gaussian-approximation}
	
	Recall from \eqref{eq:negative-log-posterior-sum} that $\mathsf{S}_n$ is the sum of $n$ i.i.d. random variables, each distributed as $\Lambda\mathsf{E}+\ln(1+\exp(-\Lambda))$. We first establish the finiteness of the third absolute central moment of these random variables.
	
	Since $\mathsf{E}\in\{0,1\}$, it follows from \eqref{eq:conditional-bit-error-probability} that
	\begin{align}
		\mathbb{E}[(\Lambda\mathsf{E})^3\mid\mathsf{Y}]
		=\frac{\Lambda^3}{1+\exp(\Lambda)}
		\leq\Lambda^3\exp(-\Lambda)
		\leq27\exp(-3).
		\label{eq:sg-third-moment-bound}
	\end{align}
	Taking the expectation over $\mathsf{Y}$ yields
	\begin{align}
		\mathbb{E}[(\Lambda\mathsf{E})^3]\leq27\exp(-3).
		\label{eq:sg-unconditional-third-moment-bound}
	\end{align}
	Moreover, since $0\leq\ln(1+\exp(-\Lambda))\leq\ln 2$, using the inequality $(a+b)^3\leq4(a^3+b^3)$ for $a,b\geq0$, we obtain
	\begin{align}
		&\mathbb{E}\left[
		(\Lambda\mathsf{E}+\ln(1+\exp(-\Lambda)))^3
		\right]
		\nonumber\\
		&\leq4\left(\mathbb{E}[(\Lambda\mathsf{E})^3]+(\ln 2)^3\right)
		\nonumber\\
		&\leq4\left(27\exp(-3)+(\ln 2)^3\right)<\infty.
		\label{eq:sg-summand-third-moment-bound}
	\end{align}
	Consequently, $H_{\mathrm{SG}}$ and $V_{\mathrm{SG}}$ are finite, and
	\begin{align}
		\mathbb{E}\left[
		\left|\Lambda\mathsf{E}+\ln(1+\exp(-\Lambda))-H_{\mathrm{SG}}\right|^3
		\right]<\infty.
		\label{eq:sg-third-central-moment-finite}
	\end{align}
	
	We next establish the strict positivity of $V_{\mathrm{SG}}$. Applying the law of total variance, we obtain
	\begin{align}
		V_{\mathrm{SG}}
		&=\operatorname{Var}[\Lambda\mathsf{E}+\ln(1+\exp(-\Lambda))]
		\nonumber\\
		&\geq\mathbb{E}\left[
		\operatorname{Var}[\Lambda\mathsf{E}+\ln(1+\exp(-\Lambda))\mid\mathsf{Y}]
		\right]
		\nonumber\\
		&=\mathbb{E}[v_{\mathrm{e}}(\Lambda)]
		\nonumber\\
		&>0,
		\label{eq:sg-dispersion-positive}
	\end{align}
	where the last inequality follows from \eqref{eq:mean-conditional-variance-positive}.
	
	Since $\mathsf{S}_n$ is a sum of i.i.d. random variables with mean $H_{\mathrm{SG}}$, strictly positive variance $V_{\mathrm{SG}}$, and finite third absolute central moment, the Berry--Esseen theorem \cite{petrov1975sums} ensures the existence of a constant $C_1>0$ independent of $n$ such that, for all $n\geq1$,
	\begin{align}
		\sup_{t\in\mathbb{R}}
		\left|
		\Pr\left[
		\frac{\mathsf{S}_n-nH_{\mathrm{SG}}}{\sqrt{nV_{\mathrm{SG}}}}
		\leq t
		\right]
		-\Phi(t)
		\right|
		\leq\frac{C_1}{\sqrt{n}}.
		\label{eq:sg-posterior-berry-esseen}
	\end{align}
	
	On the other hand, according to Lemma~\ref{lem:sg-query-position-approximation}, there exists a constant $C_2>0$ independent of $n$ such that, for all $n\geq1$ and $x\in\mathbb{R}$,
	\begin{align}
		\left|
		\Pr\left[\ln\mathsf{G}_n^{\mathrm{SG}}+\frac{1}{2}\ln n>x\right]
		-\Pr[\mathsf{S}_n>x]
		\right|
		\leq\frac{C_2}{\sqrt{n}}.
		\label{eq:sg-query-position-tail-approximation}
	\end{align}
	Setting $x=nH_{\mathrm{SG}}+\sqrt{nV_{\mathrm{SG}}}t$ in \eqref{eq:sg-query-position-tail-approximation} yields
	\begin{align}
		\left|
		\Pr\left[
		\frac{\ln\mathsf{G}_n^{\mathrm{SG}}-nH_{\mathrm{SG}}+\frac{1}{2}\ln n}
		{\sqrt{nV_{\mathrm{SG}}}}>t
		\right]
		-\Pr\left[
		\frac{\mathsf{S}_n-nH_{\mathrm{SG}}}{\sqrt{nV_{\mathrm{SG}}}}>t
		\right]
		\right|
		\leq\frac{C_2}{\sqrt{n}},
		\qquad t\in\mathbb{R}.
		\label{eq:sg-normalized-query-position-approximation}
	\end{align}
	Combining \eqref{eq:sg-posterior-berry-esseen} and \eqref{eq:sg-normalized-query-position-approximation} through the triangle inequality yields
	\begin{align}
		\sup_{t\in\mathbb{R}}
		\left|
		\Pr\left[
		\frac{\ln\mathsf{G}_n^{\mathrm{SG}}-nH_{\mathrm{SG}}+\frac{1}{2}\ln n}
		{\sqrt{nV_{\mathrm{SG}}}}
		\leq t
		\right]
		-\Phi(t)
		\right|
		\leq\frac{C_1+C_2}{\sqrt{n}}.
		\label{eq:sg-query-position-gaussian-cdf-bound}
	\end{align}
	Using $Q(t)=1-\Phi(t)$ and setting $C=C_1+C_2$, we obtain \eqref{eq:sg-query-position-gaussian-approximation}. This completes the proof.
	
	\subsection{Proof of Lemma~\ref{lem:orb-query-position-bounds}}
	\label{app:proof-orb-query-position-bounds}
	
	Since ORBGRAND queries EPs in non-decreasing order of their logistic weights, we obtain
	\begin{align}
		\mathsf{G}_n^{\mathrm{ORB}}
		&\geq\left|\left\{
		\underline{e}\in\{0,1\}^n:
		\omega_{\mathrm{ORB}}(\underline{e},\underline{\mathsf{Y}})
		<\omega_{\mathrm{ORB}}(\underline{\mathsf{E}},\underline{\mathsf{Y}})
		\right\}\right|+1,
		\label{eq:orb-query-position-counting-lower-bound}\\
		\mathsf{G}_n^{\mathrm{ORB}}
		&\leq\left|\left\{
		\underline{e}\in\{0,1\}^n:
		\omega_{\mathrm{ORB}}(\underline{e},\underline{\mathsf{Y}})
		\leq\omega_{\mathrm{ORB}}(\underline{\mathsf{E}},\underline{\mathsf{Y}})
		\right\}\right|.
		\label{eq:orb-query-position-counting-upper-bound}
	\end{align}
	Since the logistic weights are integer-valued, the strict inequality in \eqref{eq:orb-query-position-counting-lower-bound} is equivalent to
	\begin{align}
		\omega_{\mathrm{ORB}}(\underline{e},\underline{\mathsf{Y}})
		\leq\omega_{\mathrm{ORB}}(\underline{\mathsf{E}},\underline{\mathsf{Y}})-1.
	\end{align}
	Moreover, recall from \eqref{eq:orb-true-ep-logistic-weight} that
	\begin{align}
		\omega_{\mathrm{ORB}}(\underline{\mathsf{E}},\underline{\mathsf{Y}})
		=n^2D_{\mathrm{ORB}}(\underline{\mathsf{X}},\underline{\mathsf{Y}}).
	\end{align}
	Applying the counting identity in \eqref{eq:orb-ep-counting-identity} to \eqref{eq:orb-query-position-counting-lower-bound} and \eqref{eq:orb-query-position-counting-upper-bound}, we obtain, almost surely,
	\begin{align}
		\mathsf{G}_n^{\mathrm{ORB}}
		&\geq2^nF_{\zeta_n}(n^2D_{\mathrm{ORB}}(\underline{\mathsf{X}},\underline{\mathsf{Y}})-1)+1,\\
		\mathsf{G}_n^{\mathrm{ORB}}
		&\leq2^nF_{\zeta_n}(n^2D_{\mathrm{ORB}}(\underline{\mathsf{X}},\underline{\mathsf{Y}})).
	\end{align}
	This completes the proof.
	
	\subsection{Proof of Theorem~\ref{thm:orb-query-position-gaussian-approximation}}
	\label{app:proof-orb-query-position-gaussian-approximation}
	
	For notational convenience, let
	\begin{align}
		\mathsf{D}_n\triangleq D_{\mathrm{ORB}}(\underline{\mathsf{X}},\underline{\mathsf{Y}}).
		\label{eq:orb-shortened-decoding-metric}
	\end{align}
	According to Lemma~\ref{lem:orb-query-position-bounds}, the true EP query position of ORBGRAND almost surely satisfies
	\begin{align}
		2^nF_{\zeta_n}(n^2\mathsf{D}_n-1)+1
		\leq\mathsf{G}_n^{\mathrm{ORB}}
		\leq2^nF_{\zeta_n}(n^2\mathsf{D}_n).
		\label{eq:orb-query-position-bounds-proof}
	\end{align}
	
	We first establish the relationship between the logarithm of the true EP query position and that of its upper bound. Following \cite{li2026finite}, fix a compact interval $\mathcal{D}=[\tau_1,\tau_2]$ satisfying
	\begin{align}
		0<\tau_1<\mu<\tau_2<\frac{1}{4}.
		\label{eq:orb-compact-interval}
	\end{align}
	Since $\mu$ lies in the interior of $\mathcal{D}$, there exists a constant $\delta>0$ independent of $n$ such that
	\begin{align}
		[\mu-2\delta,\mu+2\delta]\subseteq\mathcal{D}.
		\label{eq:orb-compact-neighborhood}
	\end{align}
	Define the event
	\begin{align}
		\mathcal{A}_n\triangleq\{|\mathsf{D}_n-\mu|\leq\delta\}.
		\label{eq:orb-typical-event}
	\end{align}
	According to the uniform Gaussian approximation for the decoding metric of the transmitted codeword established in \cite[Theorem~2]{li2026finite}, there exists a constant $C_{\mathrm{BE}}>0$ independent of $n$ such that, for all $n\geq2$,
	\begin{align}
		\sup_{t\in\mathbb{R}}
		\left|
		\Pr\left[
		\frac{\sqrt{n}(\mathsf{D}_n-\mu)}{\sigma_{\mathrm{ORB}}}\geq t
		\right]
		-Q(t)
		\right|
		\leq\frac{C_{\mathrm{BE}}}{\sqrt{n}}.
		\label{eq:orb-decoding-metric-gaussian-approximation}
	\end{align}
	Consequently,
	\begin{align}
		\Pr[\mathcal{A}_n^{\mathrm{c}}]
		&=\Pr[|\mathsf{D}_n-\mu|>\delta]
		\nonumber\\
		&\leq2Q\left(\frac{\delta\sqrt{n}}{\sigma_{\mathrm{ORB}}}\right)
		+\frac{2C_{\mathrm{BE}}}{\sqrt{n}}
		\nonumber\\
		&=O(n^{-1/2}).
		\label{eq:orb-atypical-event-probability}
	\end{align}
	
	On the other hand, the uniform strong large-deviation expansion established in \cite[Theorem~3]{li2026finite} gives, for any $d\in\mathcal{D}$,
	\begin{align}
		F_{\zeta_n}(n^2d)
		=\frac{A(d)}{\sqrt{n}}\exp(-nI(d))(1+\varrho_n(d)),
		\label{eq:orb-query-strong-large-deviation}
	\end{align}
	where
	\begin{align}
		A(d)=\sqrt{\frac{1+\exp(\theta_d)}
			{4\pi K''(\theta_d)\theta_d^2}},
		\label{eq:orb-strong-large-deviation-prefactor}
	\end{align}
	$\theta_d<0$ is the unique solution to $K'(\theta_d)=d$, and the remainder satisfies
	\begin{align}
		\lim_{n\to\infty}\sup_{d\in\mathcal{D}}|\varrho_n(d)|=0.
		\label{eq:orb-strong-large-deviation-remainder}
	\end{align}
	Since $A(d)$ is continuous and strictly positive on $\mathcal{D}$, taking logarithms on both sides of \eqref{eq:orb-query-strong-large-deviation} yields
	\begin{align}
		\ln F_{\zeta_n}(n^2d)
		=-nI(d)-\frac{1}{2}\ln n+O(1),
		\label{eq:orb-log-strong-large-deviation}
	\end{align}
	where the remainder $O(1)$ is uniform over $d\in\mathcal{D}$.
	
	On the event $\mathcal{A}_n$, both $\mathsf{D}_n$ and $\mathsf{D}_n-n^{-2}$ belong to $\mathcal{D}$ for all sufficiently large $n$. Applying \eqref{eq:orb-log-strong-large-deviation}, we obtain
	\begin{align}
		\ln F_{\zeta_n}(n^2\mathsf{D}_n)
		-\ln F_{\zeta_n}(n^2\mathsf{D}_n-1)
		=n[I(\mathsf{D}_n-n^{-2})-I(\mathsf{D}_n)]+O(1).
		\label{eq:orb-log-cdf-difference}
	\end{align}
	Since $I'(d)$ is continuous and bounded on $\mathcal{D}$, the mean value theorem yields
	\begin{align}
		n|I(\mathsf{D}_n-n^{-2})-I(\mathsf{D}_n)|
		\leq\frac{1}{n}\sup_{d\in\mathcal{D}}|I'(d)|
		=O(n^{-1}).
		\label{eq:orb-rate-function-difference}
	\end{align}
	Combining \eqref{eq:orb-query-position-bounds-proof}, \eqref{eq:orb-log-cdf-difference}, and \eqref{eq:orb-rate-function-difference}, we conclude that there exists a constant $C_0>0$ independent of $n$ such that, for all sufficiently large $n$, on $\mathcal{A}_n$,
	\begin{align}
		0\leq n\ln 2+\ln F_{\zeta_n}(n^2\mathsf{D}_n)
		-\ln\mathsf{G}_n^{\mathrm{ORB}}
		\leq C_0.
		\label{eq:orb-log-query-position-difference}
	\end{align}
	
	We next establish the uniform Gaussian approximation for $\ln\mathsf{G}_n^{\mathrm{ORB}}$. Following the deterministic transformation introduced in \cite[Eq.~(78)]{li2026finite}, let
	\begin{align}
		f_n(t)
		\triangleq
		\frac{
			nI(\mu)+\frac{1}{2}\ln n+
			\ln F_{\zeta_n}\left(n^2\left(\mu+\frac{\sigma_{\mathrm{ORB}}t}{\sqrt{n}}\right)\right)
		}{
			\sqrt{nV_{\mathrm{ORB}}}
		},
		\label{eq:orb-query-transformation}
	\end{align}
	where $\ln 0\triangleq-\infty$. Furthermore, let
	\begin{align}
		\mathsf{T}_n\triangleq
		\frac{\sqrt{n}(\mathsf{D}_n-\mu)}{\sigma_{\mathrm{ORB}}}.
		\label{eq:orb-standardized-decoding-metric}
	\end{align}
	Substituting $\mathsf{T}_n$ into \eqref{eq:orb-query-transformation} and using $H_{\mathrm{ORB}}=\ln 2-I(\mu)$, we obtain
	\begin{align}
		f_n(\mathsf{T}_n)
		&=\frac{nI(\mu)+\frac{1}{2}\ln n+
			\ln F_{\zeta_n}(n^2\mathsf{D}_n)}
		{\sqrt{nV_{\mathrm{ORB}}}}
		\nonumber\\
		&=\frac{n\ln 2+\ln F_{\zeta_n}(n^2\mathsf{D}_n)
			-nH_{\mathrm{ORB}}+\frac{1}{2}\ln n}
		{\sqrt{nV_{\mathrm{ORB}}}}.
		\label{eq:orb-transformed-decoding-metric}
	\end{align}
	It follows from \eqref{eq:orb-log-query-position-difference} that, for all sufficiently large $n$, on $\mathcal{A}_n$,
	\begin{align}
		f_n(\mathsf{T}_n)-\frac{C_1}{\sqrt{n}}
		\leq
		\frac{\ln\mathsf{G}_n^{\mathrm{ORB}}-nH_{\mathrm{ORB}}+\frac{1}{2}\ln n}
		{\sqrt{nV_{\mathrm{ORB}}}}
		\leq f_n(\mathsf{T}_n),
		\label{eq:orb-normalized-query-position-bounds}
	\end{align}
	where $C_1=C_0/\sqrt{V_{\mathrm{ORB}}}$.
	
	According to the uniform Gaussian approximation for the transformed decoding metric established in \cite[Lemma~6]{li2026finite}, there exists a constant $C_2>0$ independent of $n$ such that, for all sufficiently large $n$,
	\begin{align}
		\sup_{t\in\mathbb{R}}
		\left|\Pr[f_n(\mathsf{T}_n)\geq t]-Q(t)\right|
		\leq\frac{C_2}{\sqrt{n}}.
		\label{eq:orb-transformed-metric-gaussian-approximation}
	\end{align}
	For any $\eta>0$, we replace $t$ with $t+\eta$ in \eqref{eq:orb-transformed-metric-gaussian-approximation}. Letting $\eta\downarrow0$ and using the continuity of $Q(\cdot)$, we obtain
	\begin{align}
		\sup_{t\in\mathbb{R}}
		\left|\Pr[f_n(\mathsf{T}_n)>t]-Q(t)\right|
		\leq\frac{C_2}{\sqrt{n}}.
		\label{eq:orb-transformed-metric-tail-approximation}
	\end{align}
	
	Note that the upper bound in \eqref{eq:orb-normalized-query-position-bounds} holds almost surely, independently of whether $\mathcal{A}_n$ occurs, as follows from \eqref{eq:orb-query-position-bounds-proof} and \eqref{eq:orb-transformed-decoding-metric}. Therefore, for all sufficiently large $n$ and any $t\in\mathbb{R}$,
	\begin{align}
		&\Pr\left[f_n(\mathsf{T}_n)>t+\frac{C_1}{\sqrt{n}}\right]
		-\Pr[\mathcal{A}_n^{\mathrm{c}}]
		\nonumber\\
		&\leq
		\Pr\left[
		\frac{\ln\mathsf{G}_n^{\mathrm{ORB}}-nH_{\mathrm{ORB}}+\frac{1}{2}\ln n}
		{\sqrt{nV_{\mathrm{ORB}}}}>t
		\right]
		\nonumber\\
		&\leq\Pr[f_n(\mathsf{T}_n)>t].
		\label{eq:orb-query-position-tail-bounds}
	\end{align}
	Furthermore, the boundedness of the standard Gaussian PDF implies that
	\begin{align}
		\left|Q\left(t+\frac{C_1}{\sqrt{n}}\right)-Q(t)\right|
		\leq\frac{C_1}{\sqrt{2\pi n}},
		\qquad t\in\mathbb{R}.
		\label{eq:orb-gaussian-tail-shift-bound}
	\end{align}
	
	Combining \eqref{eq:orb-atypical-event-probability}, \eqref{eq:orb-transformed-metric-tail-approximation}, \eqref{eq:orb-query-position-tail-bounds}, and \eqref{eq:orb-gaussian-tail-shift-bound}, we conclude that there exists a constant $C>0$ independent of $n$ such that, for all sufficiently large $n$,
	\begin{align}
		\sup_{t\in\mathbb{R}}
		\left|
		\Pr\left[
		\frac{\ln\mathsf{G}_n^{\mathrm{ORB}}-nH_{\mathrm{ORB}}+\frac{1}{2}\ln n}
		{\sqrt{nV_{\mathrm{ORB}}}}>t
		\right]
		-Q(t)
		\right|
		\leq\frac{C}{\sqrt{n}}.
		\label{eq:orb-query-position-gaussian-bound}
	\end{align}
	Since both probability terms in the absolute value in \eqref{eq:orb-query-position-gaussian-bound} lie in $[0,1]$, the left-hand side of \eqref{eq:orb-query-position-gaussian-bound} is bounded by $1$. Therefore, increasing $C$ if necessary to account for the finitely many smaller blocklengths, we obtain \eqref{eq:orb-query-position-gaussian-approximation} for all $n\geq1$. This completes the proof.
	
	\subsection{Proof of Theorem~\ref{thm:joint-normal-approximation}}
	\label{app:proof-joint-normal-approximation}
	
	We first establish an upper bound on the probability that the true EP query position coincides with the earliest competing-codeword query position. For notational convenience, let
	\begin{align}
		\mathsf{A}_n^{\diamondsuit}\triangleq
		\frac{\ln\mathsf{G}_n^{\diamondsuit}-nH_{\diamondsuit}+\frac{1}{2}\ln n}
		{\sqrt{nV_{\diamondsuit}}}.
		\label{eq:joint-standardized-query-position}
	\end{align}
	According to \eqref{eq:unified-query-position-gaussian-approximation}, there exists a constant $C_1>0$ independent of $n$, $M$, and $\Omega_n$ such that, for all $n\geq1$,
	\begin{align}
		\sup_{t\in\mathbb{R}}
		\left|\Pr[\mathsf{A}_n^{\diamondsuit}>t]-Q(t)\right|
		\leq\frac{C_1}{\sqrt{n}}.
		\label{eq:joint-query-position-gaussian-approximation}
	\end{align}
	
	For any $t\in\mathbb{R}$ and $\eta>0$, we have
	\begin{align}
		\Pr[\mathsf{A}_n^{\diamondsuit}=t]
		&\leq\Pr[t-\eta<\mathsf{A}_n^{\diamondsuit}\leq t]
		\nonumber\\
		&=\Pr[\mathsf{A}_n^{\diamondsuit}>t-\eta]
		-\Pr[\mathsf{A}_n^{\diamondsuit}>t]
		\nonumber\\
		&\leq Q(t-\eta)-Q(t)+\frac{2C_1}{\sqrt{n}},
		\label{eq:joint-point-probability-bound}
	\end{align}
	where the last inequality follows from \eqref{eq:joint-query-position-gaussian-approximation}. Letting $\eta\downarrow0$ and using the continuity of $Q(\cdot)$, we obtain
	\begin{align}
		\sup_{t\in\mathbb{R}}
		\Pr[\mathsf{A}_n^{\diamondsuit}=t]
		\leq\frac{2C_1}{\sqrt{n}}.
		\label{eq:joint-standardized-point-probability-bound}
	\end{align}
	Since $\mathsf{A}_n^{\diamondsuit}$ is a strictly increasing function of $\mathsf{G}_n^{\diamondsuit}$, it follows that
	\begin{align}
		\sup_{g\in\{1,\ldots,2^n\}}
		\Pr[\mathsf{G}_n^{\diamondsuit}=g]
		\leq\frac{2C_1}{\sqrt{n}}.
		\label{eq:joint-query-position-point-probability-bound}
	\end{align}
	
	According to Lemma~\ref{lem:competing-query-position}, $\mathsf{G}_n^{\diamondsuit}$ and $\mathsf{J}_n^{\diamondsuit}$ are independent. Therefore,
	\begin{align}
		\Pr[\mathsf{G}_n^{\diamondsuit}=\mathsf{J}_n^{\diamondsuit}]
		&=\sum_{g=1}^{2^n}
		\Pr[\mathsf{G}_n^{\diamondsuit}=g]
		\Pr[\mathsf{J}_n^{\diamondsuit}=g]
		\nonumber\\
		&\leq
		\sup_{g\in\{1,\ldots,2^n\}}
		\Pr[\mathsf{G}_n^{\diamondsuit}=g]
		\nonumber\\
		&\leq\frac{2C_1}{\sqrt{n}}.
		\label{eq:joint-query-position-tie-probability}
	\end{align}
	Combining \eqref{eq:error-probability-decomposition} and \eqref{eq:joint-query-position-tie-probability}, we obtain
	\begin{align}
		0
		\leq\epsilon_{\diamondsuit}(n,M,\Omega_n)
		-\Pr[\mathsf{G}_n^{\diamondsuit}>\min\{\Omega_n,\mathsf{J}_n^{\diamondsuit}\}]
		\leq\frac{2C_1}{\sqrt{n}}.
		\label{eq:joint-error-probability-approximation}
	\end{align}
	
	We next characterize the probability $\Pr[\mathsf{G}_n^{\diamondsuit}>\min\{\Omega_n,\mathsf{J}_n^{\diamondsuit}\}]$ using the uniform Gaussian approximation in \eqref{eq:joint-query-position-gaussian-approximation}. Since the natural logarithm is strictly increasing, we have
	\begin{align}
		&\Pr[\mathsf{G}_n^{\diamondsuit}>\min\{\Omega_n,\mathsf{J}_n^{\diamondsuit}\}]
		\nonumber\\
		&=\Pr[\ln\mathsf{G}_n^{\diamondsuit}>\min\{\ln \Omega_n,\ln\mathsf{J}_n^{\diamondsuit}\}]
		\nonumber\\
		&=\Pr\left[
		\mathsf{A}_n^{\diamondsuit}>
		\frac{\min\{\ln \Omega_n,\ln\mathsf{J}_n^{\diamondsuit}\}-nH_{\diamondsuit}+\frac{1}{2}\ln n}
		{\sqrt{nV_{\diamondsuit}}}
		\right].
		\label{eq:joint-random-threshold-probability}
	\end{align}
	Since $\mathsf{A}_n^{\diamondsuit}$ is independent of $\mathsf{J}_n^{\diamondsuit}$, conditioning on $\mathsf{J}_n^{\diamondsuit}$ and applying \eqref{eq:joint-query-position-gaussian-approximation} yield
	\begin{align}
		\left|
		\Pr[\mathsf{G}_n^{\diamondsuit}>\min\{\Omega_n,\mathsf{J}_n^{\diamondsuit}\}]
		-\mathbb{E}\left[
		Q\left(
		\frac{\min\{\ln \Omega_n,\ln\mathsf{J}_n^{\diamondsuit}\}-nH_{\diamondsuit}+\frac{1}{2}\ln n}
		{\sqrt{nV_{\diamondsuit}}}
		\right)
		\right]
		\right|
		\leq\frac{C_1}{\sqrt{n}}.
		\label{eq:joint-random-threshold-gaussian-approximation}
	\end{align}
	
	We further replace the random threshold involving $\ln\mathsf{J}_n^{\diamondsuit}$ with a deterministic threshold involving $n(\ln 2-R_n)$. For any $a,b,c\in\mathbb{R}$, we have
	\begin{align}
		|\min\{a,b\}-\min\{a,c\}|\leq|b-c|.
		\label{eq:joint-minimum-lipschitz-bound}
	\end{align}
	Moreover, since $|Q'(t)|\leq1/\sqrt{2\pi}$ for all $t\in\mathbb{R}$, the mean value theorem gives
	\begin{align}
		|Q(a)-Q(b)|\leq\frac{|a-b|}{\sqrt{2\pi}}.
		\label{eq:joint-gaussian-tail-lipschitz-bound}
	\end{align}
	Combining \eqref{eq:joint-minimum-lipschitz-bound} and \eqref{eq:joint-gaussian-tail-lipschitz-bound}, we obtain
	\begin{align}
		&\left|
		\mathbb{E}\left[
		Q\left(
		\frac{\min\{\ln \Omega_n,\ln\mathsf{J}_n^{\diamondsuit}\}-nH_{\diamondsuit}+\frac{1}{2}\ln n}
		{\sqrt{nV_{\diamondsuit}}}
		\right)
		\right]
		-Q\left(
		\frac{\min\{\ln \Omega_n,n(\ln 2-R_n)\}-nH_{\diamondsuit}+\frac{1}{2}\ln n}
		{\sqrt{nV_{\diamondsuit}}}
		\right)
		\right|
		\nonumber\\
		&\leq
		\frac{
			\mathbb{E}\left[
			\left|\ln\mathsf{J}_n^{\diamondsuit}-n(\ln 2-R_n)\right|
			\right]}
		{\sqrt{2\pi nV_{\diamondsuit}}}
		\nonumber\\
		&\leq\frac{3}{\sqrt{2\pi nV_{\diamondsuit}}},
		\label{eq:joint-deterministic-threshold-approximation}
	\end{align}
	where the last inequality follows from \eqref{eq:competing-query-position-deviation}.
	
	Recalling that $\rho_n=(\ln \Omega_n)/n$ and $H_{\diamondsuit}=\ln 2-I_{\diamondsuit}$, we have
	\begin{align}
		&\min\{\ln \Omega_n,n(\ln 2-R_n)\}-nH_{\diamondsuit}
		\nonumber\\
		&=n\min\{\rho_n-H_{\diamondsuit},\ln 2-R_n-H_{\diamondsuit}\}
		\nonumber\\
		&=n\min\{I_{\diamondsuit}-R_n,\rho_n-H_{\diamondsuit}\}.
		\label{eq:joint-threshold-simplification}
	\end{align}
	Consequently,
	\begin{align}
		\frac{\min\{\ln \Omega_n,n(\ln 2-R_n)\}-nH_{\diamondsuit}+\frac{1}{2}\ln n}
		{\sqrt{nV_{\diamondsuit}}}
		=\frac{\min\{I_{\diamondsuit}-R_n,\rho_n-H_{\diamondsuit}\}+\frac{\ln n}{2n}}
		{\sqrt{V_{\diamondsuit}/n}}.
		\label{eq:joint-normalized-deterministic-threshold}
	\end{align}
	
	Combining \eqref{eq:joint-error-probability-approximation}, \eqref{eq:joint-random-threshold-gaussian-approximation}, \eqref{eq:joint-deterministic-threshold-approximation}, and \eqref{eq:joint-normalized-deterministic-threshold}, we obtain
	\begin{align}
		&\left|
		\epsilon_{\diamondsuit}(n,M,\Omega_n)
		-Q\left(
		\frac{\min\{I_{\diamondsuit}-R_n,\rho_n-H_{\diamondsuit}\}+\frac{\ln n}{2n}}
		{\sqrt{V_{\diamondsuit}/n}}
		\right)
		\right|
		\nonumber\\
		&\leq\frac{3C_1}{\sqrt{n}}
		+\frac{3}{\sqrt{2\pi nV_{\diamondsuit}}}
		\nonumber\\
		&=\frac{C}{\sqrt{n}},
		\label{eq:joint-normal-approximation-proof}
	\end{align}
	where $C=3C_1+3/\sqrt{2\pi V_{\diamondsuit}}$ is independent of $n$, $M$, and $\Omega_n$. This completes the proof.
	
	\subsection{Proof of Corollary~\ref{cor:first-order-joint-achievable-region}}
	\label{app:proof-first-order-joint-achievable-region}
	
	\textit{Achievability:}
	Consider any rate pair $(R,\rho)$ satisfying $0<R<I_{\diamondsuit}$ and $H_{\diamondsuit}<\rho<\ln 2$. Choose the sequences of codebook sizes and query limits as
	\begin{align}
		M_n&=\left\lfloor\exp(nR)\right\rfloor,\\
		\Omega_n&=\left\lfloor\exp(n\rho)\right\rfloor.
	\end{align}
	These choices satisfy $1\leq M_n,\Omega_n\leq2^n$ for all $n\geq1$. The corresponding coding rate and query complexity exponent satisfy
	\begin{align}
		\lim_{n\to\infty}R_n&=R,\\
		\lim_{n\to\infty}\rho_n&=\rho.
	\end{align}
	Thus, the rate constraints in \eqref{eq:first-order-achievable-rate} and \eqref{eq:first-order-achievable-query-exponent} are satisfied. Moreover, we have
	\begin{align}
		\lim_{n\to\infty}\min\{I_{\diamondsuit}-R_n,\rho_n-H_{\diamondsuit}\}
		=
		\min\{I_{\diamondsuit}-R,\rho-H_{\diamondsuit}\}>0.
	\end{align}
	According to the joint normal approximation in Theorem~\ref{thm:joint-normal-approximation}, it follows that
	\begin{align}
		\lim_{n\to\infty}\epsilon_{\diamondsuit}(n,M_n,\Omega_n)=0.
	\end{align}
	Hence, every rate pair satisfying $0<R<I_{\diamondsuit}$ and $H_{\diamondsuit}<\rho<\ln 2$ is $\epsilon$-achievable for any $\epsilon\in[0,1)$. Taking the closure yields
	\begin{align}
		\left\{
		(R,\rho):
		0\leq R\leq I_{\diamondsuit},\
		H_{\diamondsuit}\leq\rho\leq\ln 2
		\right\}
		\subseteq
		\mathcal{R}_{\diamondsuit}^{(1)}(\epsilon).
		\label{eq:first-order-joint-region-inner-bound}
	\end{align}
	
	\textit{Converse:}
	Suppose that a rate pair $(R,\rho)\in[0,\ln 2]^2$ is $\epsilon$-achievable for some $\epsilon\in[0,1)$. According to Definition~\ref{def:first-order-joint-achievable-region}, there exist sequences of codebook sizes $\{M_n\}$ and query limits $\{\Omega_n\}$ satisfying the rate constraints in \eqref{eq:first-order-achievable-rate} and \eqref{eq:first-order-achievable-query-exponent}, as well as
	\begin{align}
		\limsup_{n\to\infty}\epsilon_{\diamondsuit}(n,M_n,\Omega_n)\leq\epsilon.
		\label{eq:first-order-converse-error-constraint}
	\end{align}
	
	Suppose, for contradiction, that $R>I_{\diamondsuit}$ or $\rho<H_{\diamondsuit}$. The rate constraints then imply that there exists a constant $\delta>0$ such that
	\begin{align}
		\min\{I_{\diamondsuit}-R_n,\rho_n-H_{\diamondsuit}\}\leq-\delta
	\end{align}
	for all sufficiently large $n$. Using the joint normal approximation in Theorem~\ref{thm:joint-normal-approximation} and the monotonicity of $Q(\cdot)$, we obtain
	\begin{align}
		\epsilon_{\diamondsuit}(n,M_n,\Omega_n)
		\geq
		Q\left(
		\frac{-\delta+\frac{\ln n}{2n}}
		{\sqrt{V_{\diamondsuit}/n}}
		\right)
		-\frac{C}{\sqrt{n}},
	\end{align}
	where $C>0$ is independent of $n$, $M_n$, and $\Omega_n$. Since the right-hand side converges to one as $n\to\infty$, we have
	\begin{align}
		\lim_{n\to\infty}\epsilon_{\diamondsuit}(n,M_n,\Omega_n)=1,
	\end{align}
	which contradicts \eqref{eq:first-order-converse-error-constraint} for $\epsilon<1$.
	
	Therefore, every $\epsilon$-achievable first-order rate pair must satisfy $R\leq I_{\diamondsuit}$ and $\rho\geq H_{\diamondsuit}$. Since the set of such rate pairs in $[0,\ln 2]^2$ is closed, we obtain
	\begin{align}
		\mathcal{R}_{\diamondsuit}^{(1)}(\epsilon)
		\subseteq
		\left\{
		(R,\rho):
		0\leq R\leq I_{\diamondsuit},\
		H_{\diamondsuit}\leq\rho\leq\ln 2
		\right\}.
		\label{eq:first-order-joint-region-outer-bound}
	\end{align}
	Combining \eqref{eq:first-order-joint-region-inner-bound} and \eqref{eq:first-order-joint-region-outer-bound} completes the proof.
	
	\subsection{Proof of Corollary~\ref{cor:finite-blocklength-joint-region-bounds}}
	\label{app:proof-finite-blocklength-joint-region-bounds}
	
	According to Theorem~\ref{thm:joint-normal-approximation}, there exists a constant $C_0>0$ independent of $n$, $M$, and $\Omega_n$ such that
	\begin{align}
		\left|
		\epsilon_{\diamondsuit}(n,M,\Omega_n)-Q(z_n)
		\right|
		\leq\frac{C_0}{\sqrt{n}},
		\label{eq:finite-blocklength-region-proof-normal-approximation}
	\end{align}
	where
	\begin{align}
		z_n
		=
		\frac{\min\{I_{\diamondsuit}-R_n,\rho_n-H_{\diamondsuit}\}+(\ln n)/(2n)}
		{\sqrt{V_{\diamondsuit}/n}}.
		\label{eq:finite-blocklength-region-proof-normalized-gap}
	\end{align}
	
	Since $\epsilon\in(0,1)$ is fixed, both $\epsilon-C_0/\sqrt{n}$ and $\epsilon+C_0/\sqrt{n}$ belong to a compact subinterval of $(0,1)$ for all sufficiently large $n$. Moreover, $Q^{-1}(\cdot)$ is continuously differentiable on $(0,1)$ with
	\begin{align}
		\frac{\mathrm{d}}{\mathrm{d}x}Q^{-1}(x)
		=
		-\frac{1}{\phi(Q^{-1}(x))},
	\end{align}
	where $\phi(\cdot)$ denotes the standard Gaussian PDF. Consequently, $Q^{-1}(\cdot)$ is Lipschitz continuous on the considered compact subinterval. There exists a constant $C_1>0$ independent of $n$, $M$, and $\Omega_n$ such that
	\begin{align}
		\left|
		Q^{-1}\left(\epsilon\pm\frac{C_0}{\sqrt{n}}\right)
		-Q^{-1}(\epsilon)
		\right|
		\leq\frac{C_1}{\sqrt{n}}
		\label{eq:inverse-gaussian-tail-perturbation}
	\end{align}
	for all sufficiently large $n$. Set $C=C_1\sqrt{V_{\diamondsuit}}$.
	
	\textit{Achievability:}
	Suppose that the coding rate and query complexity exponent satisfy \eqref{eq:third-order-achievable-rate-sufficient} and \eqref{eq:third-order-achievable-query-sufficient}, respectively. According to the definitions of $R_{\diamondsuit}^{\mathrm{NA}}(n,\epsilon)$ and $\rho_{\diamondsuit}^{\mathrm{NA}}(n,\epsilon)$ in \eqref{eq:third-order-rate-approximation} and \eqref{eq:third-order-query-exponent-approximation}, we have
	\begin{align}
		I_{\diamondsuit}-R_n
		&\geq
		\sqrt{\frac{V_{\diamondsuit}}{n}}Q^{-1}(\epsilon)
		-\frac{\ln n}{2n}
		+\frac{C}{n},\\
		\rho_n-H_{\diamondsuit}
		&\geq
		\sqrt{\frac{V_{\diamondsuit}}{n}}Q^{-1}(\epsilon)
		-\frac{\ln n}{2n}
		+\frac{C}{n}.
	\end{align}
	Consequently,
	\begin{align}
		\min\{I_{\diamondsuit}-R_n,\rho_n-H_{\diamondsuit}\}
		\geq
		\sqrt{\frac{V_{\diamondsuit}}{n}}Q^{-1}(\epsilon)
		-\frac{\ln n}{2n}
		+\frac{C}{n}.
		\label{eq:finite-blocklength-achievability-gap}
	\end{align}
	Substituting \eqref{eq:finite-blocklength-achievability-gap} into \eqref{eq:finite-blocklength-region-proof-normalized-gap} and using \eqref{eq:inverse-gaussian-tail-perturbation}, we obtain
	\begin{align}
		z_n
		&\geq
		Q^{-1}(\epsilon)+\frac{C_1}{\sqrt{n}}
		\nonumber\\
		&\geq
		Q^{-1}\left(\epsilon-\frac{C_0}{\sqrt{n}}\right).
		\label{eq:finite-blocklength-achievability-normalized-gap}
	\end{align}
	Since $Q(\cdot)$ is monotonically decreasing, combining \eqref{eq:finite-blocklength-region-proof-normal-approximation} and \eqref{eq:finite-blocklength-achievability-normalized-gap} yields
	\begin{align}
		\epsilon_{\diamondsuit}(n,M,\Omega_n)
		&\leq
		Q(z_n)+\frac{C_0}{\sqrt{n}}
		\nonumber\\
		&\leq
		Q\left(
		Q^{-1}\left(\epsilon-\frac{C_0}{\sqrt{n}}\right)
		\right)
		+\frac{C_0}{\sqrt{n}}
		\nonumber\\
		&=\epsilon.
		\label{eq:finite-blocklength-achievability-error-constraint}
	\end{align}
	Therefore, $(R_n,\rho_n)\in\mathcal{R}_{\diamondsuit}(n,\epsilon)$.
	
	\textit{Converse:}
	Suppose that $(R_n,\rho_n)\in\mathcal{R}_{\diamondsuit}(n,\epsilon)$. According to Definition~\ref{def:finite-blocklength-joint-achievable-region}, we have
	\begin{align}
		\epsilon_{\diamondsuit}(n,M,\Omega_n)\leq\epsilon.
		\label{eq:finite-blocklength-converse-error-constraint}
	\end{align}
	Combining \eqref{eq:finite-blocklength-region-proof-normal-approximation} and \eqref{eq:finite-blocklength-converse-error-constraint}, we obtain
	\begin{align}
		Q(z_n)\leq\epsilon+\frac{C_0}{\sqrt{n}}.
	\end{align}
	The monotonicity of $Q^{-1}(\cdot)$ and \eqref{eq:inverse-gaussian-tail-perturbation} imply that
	\begin{align}
		z_n
		&\geq
		Q^{-1}\left(\epsilon+\frac{C_0}{\sqrt{n}}\right)
		\nonumber\\
		&\geq
		Q^{-1}(\epsilon)-\frac{C_1}{\sqrt{n}}.
		\label{eq:finite-blocklength-converse-normalized-gap}
	\end{align}
	Substituting \eqref{eq:finite-blocklength-region-proof-normalized-gap} into \eqref{eq:finite-blocklength-converse-normalized-gap} yields
	\begin{align}
		\min\{I_{\diamondsuit}-R_n,\rho_n-H_{\diamondsuit}\}
		\geq
		\sqrt{\frac{V_{\diamondsuit}}{n}}Q^{-1}(\epsilon)
		-\frac{\ln n}{2n}
		-\frac{C}{n}.
		\label{eq:finite-blocklength-converse-gap}
	\end{align}
	It follows that
	\begin{align}
		I_{\diamondsuit}-R_n
		&\geq
		\sqrt{\frac{V_{\diamondsuit}}{n}}Q^{-1}(\epsilon)
		-\frac{\ln n}{2n}
		-\frac{C}{n},\\
		\rho_n-H_{\diamondsuit}
		&\geq
		\sqrt{\frac{V_{\diamondsuit}}{n}}Q^{-1}(\epsilon)
		-\frac{\ln n}{2n}
		-\frac{C}{n}.
	\end{align}
	Rearranging these two inequalities, we obtain
	\begin{align}
		R_n&\leq R_{\diamondsuit}^{\mathrm{NA}}(n,\epsilon)+\frac{C}{n},\\
		\rho_n&\geq\rho_{\diamondsuit}^{\mathrm{NA}}(n,\epsilon)-\frac{C}{n},
	\end{align}
	which completes the proof.
	
	\subsection{Proof of Corollary~\ref{cor:third-order-query-limit}}
	\label{app:proof-third-order-query-limit}
	
	Let $C>0$ be the constant in Corollary~\ref{cor:finite-blocklength-joint-region-bounds}. For all sufficiently large $n$, choose the codebook size as
	\begin{align}
		M_n
		=
		\left\lfloor
		\exp\left(
		nR_{\diamondsuit}^{\mathrm{NA}}(n,\epsilon)-C
		\right)
		\right\rfloor.
		\label{eq:third-order-query-limit-codebook-size}
	\end{align}
	Since $R_{\diamondsuit}^{\mathrm{NA}}(n,\epsilon)\to I_{\diamondsuit}$ and $0<I_{\diamondsuit}<\ln 2$, we have $1\leq M_n\leq 2^n$ for all sufficiently large $n$. Moreover, the corresponding coding rate satisfies
	\begin{align}
		R_n
		=\frac{\ln M_n}{n}
		\leq R_{\diamondsuit}^{\mathrm{NA}}(n,\epsilon)-\frac{C}{n}.
		\label{eq:third-order-query-limit-rate-bound}
	\end{align}
	Since $nR_{\diamondsuit}^{\mathrm{NA}}(n,\epsilon)-C\to\infty$, the effect of integer rounding in \eqref{eq:third-order-query-limit-codebook-size} is asymptotically negligible, yielding
	\begin{align}
		\frac{\ln M_n}{n}
		=
		R_{\diamondsuit}^{\mathrm{NA}}(n,\epsilon)-\frac{C}{n}+o(n^{-1}).
		\label{eq:third-order-query-limit-rate-expansion}
	\end{align}
	Combining \eqref{eq:third-order-rate-approximation}, \eqref{eq:maximum-coding-rate-third-order-expansion}, and \eqref{eq:third-order-query-limit-rate-expansion}, we obtain
	\begin{align}
		\frac{\ln M_n}{n}
		=
		R_{\diamondsuit}^{\star}(n,\epsilon)+O(n^{-1}),
	\end{align}
	which establishes \eqref{eq:third-order-rate-preservation}.
	
	Next, choose the query limit as
	\begin{align}
		\Omega_n
		=
		\left\lceil
		\exp\left(
		n\rho_{\diamondsuit}^{\mathrm{NA}}(n,\epsilon)+C
		\right)
		\right\rceil.
		\label{eq:third-order-query-limit-construction}
	\end{align}
	Since $\rho_{\diamondsuit}^{\mathrm{NA}}(n,\epsilon)\to H_{\diamondsuit}$ and $0<H_{\diamondsuit}<\ln 2$, we have $1\leq \Omega_n\leq 2^n$ for all sufficiently large $n$. The corresponding query complexity exponent satisfies
	\begin{align}
		\rho_n
		=\frac{\ln \Omega_n}{n}
		\geq\rho_{\diamondsuit}^{\mathrm{NA}}(n,\epsilon)+\frac{C}{n}.
		\label{eq:third-order-query-limit-exponent-bound}
	\end{align}
	According to the achievability part of Corollary~\ref{cor:finite-blocklength-joint-region-bounds}, \eqref{eq:third-order-query-limit-rate-bound} and \eqref{eq:third-order-query-limit-exponent-bound} imply that
	\begin{align}
		\epsilon_{\diamondsuit}(n,M_n,\Omega_n)\leq\epsilon.
	\end{align}
	Consequently, the feasible set in \eqref{eq:minimum-query-limit} is nonempty, and the minimum query limit $\Omega_{\diamondsuit}^{\star}(n,M_n,\epsilon)$ exists for all sufficiently large $n$ and satisfies
	\begin{align}
		\Omega_{\diamondsuit}^{\star}(n,M_n,\epsilon)\leq \Omega_n.
	\end{align}
	Since $n\rho_{\diamondsuit}^{\mathrm{NA}}(n,\epsilon)+C\to\infty$, taking logarithms and using \eqref{eq:third-order-query-limit-construction} yields
	\begin{align}
		\ln \Omega_{\diamondsuit}^{\star}(n,M_n,\epsilon)
		\leq n\rho_{\diamondsuit}^{\mathrm{NA}}(n,\epsilon)+C+o(1).
		\label{eq:third-order-query-limit-upper-bound}
	\end{align}
	
	On the other hand, by the definition of the minimum query limit, we have
	\begin{align}
		\epsilon_{\diamondsuit}
		\left(n,M_n,\Omega_{\diamondsuit}^{\star}(n,M_n,\epsilon)\right)
		\leq\epsilon.
	\end{align}
	The converse part of Corollary~\ref{cor:finite-blocklength-joint-region-bounds} therefore implies that
	\begin{align}
		\frac{\ln \Omega_{\diamondsuit}^{\star}(n,M_n,\epsilon)}{n}
		\geq\rho_{\diamondsuit}^{\mathrm{NA}}(n,\epsilon)-\frac{C}{n},
	\end{align}
	or equivalently,
	\begin{align}
		\ln \Omega_{\diamondsuit}^{\star}(n,M_n,\epsilon)
		\geq n\rho_{\diamondsuit}^{\mathrm{NA}}(n,\epsilon)-C.
		\label{eq:third-order-query-limit-lower-bound}
	\end{align}
	Combining \eqref{eq:third-order-query-limit-upper-bound} and \eqref{eq:third-order-query-limit-lower-bound}, we obtain
	\begin{align}
		\ln \Omega_{\diamondsuit}^{\star}(n,M_n,\epsilon)
		=
		n\rho_{\diamondsuit}^{\mathrm{NA}}(n,\epsilon)+O(1).
	\end{align}
	Substituting \eqref{eq:third-order-query-exponent-approximation} into the above expression yields
	\begin{align}
		\ln \Omega_{\diamondsuit}^{\star}(n,M_n,\epsilon)
		=
		nH_{\diamondsuit}
		+\sqrt{nV_{\diamondsuit}}Q^{-1}(\epsilon)
		-\frac{\ln n}{2}
		+O(1),
	\end{align}
	which completes the proof.
	
	\subsection{Proof of Proposition~\ref{prop:rate-query-complexity-gap}}
	\label{app:proof-rate-query-complexity-gap}
	
	Using \eqref{eq:sg-entropy}, \eqref{eq:sg-conditional-error-probability}, and the law of total expectation, we obtain
	\begin{align}
		H_{\mathrm{SG}}
		&=\mathbb{E}\left[
		\Lambda p_{\mathrm{SG}}(\Lambda)+\ln(1+\exp(-\Lambda))
		\right]
		\nonumber\\
		&=-\mathbb{E}\left[
		p_{\mathrm{SG}}(\Lambda)\ln p_{\mathrm{SG}}(\Lambda)
		+[1-p_{\mathrm{SG}}(\Lambda)]\ln[1-p_{\mathrm{SG}}(\Lambda)]
		\right].
		\label{eq:sg-query-threshold-entropy}
	\end{align}
	
	Combining \eqref{eq:orb-entropy}, \eqref{eq:orb-achievable-rate}, and \eqref{eq:orb-cumulant-generating-function}, we obtain
	\begin{align}
		H_{\mathrm{ORB}}
		&=\ln 2+K(\theta_\mu)-\theta_\mu\mu
		\nonumber\\
		&=\int_0^1\ln(1+\exp(\theta_\mu t))\,\mathrm{d}t-\theta_\mu\mu
		\nonumber\\
		&=\mathbb{E}\left[
		\ln(1+\exp(\theta_\mu\Psi(\Lambda)))
		-\theta_\mu\Psi(\Lambda)p_{\mathrm{SG}}(\Lambda)
		\right]
		\nonumber\\
		&=-\mathbb{E}\left[
		p_{\mathrm{SG}}(\Lambda)\ln p_{\mathrm{ORB}}(\Lambda)
		+[1-p_{\mathrm{SG}}(\Lambda)]\ln[1-p_{\mathrm{ORB}}(\Lambda)]
		\right],
		\label{eq:orb-query-threshold-cross-entropy}
	\end{align}
	where the third equality follows from $\Psi(\Lambda)\sim\operatorname{Unif}[0,1]$, \eqref{eq:orb-asymptotic-mean}, and \eqref{eq:sg-conditional-error-probability}, and the last equality follows from \eqref{eq:orb-auxiliary-error-probability}.
	
	Subtracting \eqref{eq:sg-query-threshold-entropy} from \eqref{eq:orb-query-threshold-cross-entropy} and using $I_{\diamondsuit}+H_{\diamondsuit}=\ln 2$, we obtain
	\begin{align}
		&I_{\mathrm{SG}}-I_{\mathrm{ORB}}
		=H_{\mathrm{ORB}}-H_{\mathrm{SG}}
		\nonumber\\
		&=\mathbb{E}\left[
		D_{\mathrm{KL}}\left(
		\operatorname{Bern}(p_{\mathrm{SG}}(\Lambda))
		\middle\|
		\operatorname{Bern}(p_{\mathrm{ORB}}(\Lambda))
		\right)
		\right]
		\geq 0,
	\end{align}
	where the inequality follows from the nonnegativity of relative entropy.
	
	Moreover, equality holds if and only if $p_{\mathrm{SG}}(\Lambda)=p_{\mathrm{ORB}}(\Lambda)$ almost surely, or equivalently, $\Lambda=-\theta_\mu\Psi(\Lambda)$ almost surely, by \eqref{eq:sg-conditional-error-probability} and \eqref{eq:orb-auxiliary-error-probability}. This completes the proof.

	\bibliographystyle{IEEEtran}
	\bibliography{ref.bib}

\end{document}